\documentclass[12pt]{article}
\usepackage{authblk}
\usepackage{geometry}
\usepackage{amsthm}
\usepackage{mathrsfs}
\usepackage{customcommands}
\usepackage{bm}
\usepackage{Chrisstyle}

\renewcommand\afterProceedingsSpace{\vskip6pt}
\renewcommand\beforeTitleSpace{\vspace*{10mm}}
\renewcommand\afterAuthorSpace{\vspace*{5mm}}

\usepackage{comment}
\usepackage{enumitem}
\usepackage{amsmath}
\usepackage{amssymb}
\usepackage{amsfonts}
\usepackage{braket}
\usepackage[normalem]{ulem}
\usepackage{mathtools}
\usepackage{tensor} 
\usepackage{thmtools} 
\usepackage{thm-restate} 
\usepackage{tikz-cd}
\usetikzlibrary{arrows.meta,calc,positioning,fit,decorations.pathreplacing}
\usepackage{placeins}
\usepackage{float}
\usepackage{xcolor}

\usepackage{pgfplots}
\pgfplotsset{compat=1.18}
\definecolor{blue-grey-steel}{RGB}{115, 147, 179}
\usepackage{xfrac}
\usepackage{array}
\usepackage{longtable}

\newcommand{\mO}{\mathcal{O}}

\DeclareMathOperator{\tr}{tr}

\newcommand{\A}{\mathcal{A}}

\newcommand{\G}{\mathcal{G}}
\newcommand{\V}{\mathcal{V}}
\newcommand{\hA}{\widehat{\mathcal{A}}}

\newcommand{\h}{\mathcal{H}}
\newcommand{\hH}{\widehat{\mathcal{H}}}

\newcommand{\p}{\hat{p}}
\newcommand{\q}{\hat{q}}

\newcommand{\R}{\mathbb{R}}

\newcommand{\oA}{\hat{x}}

\newtheorem{theorem}{Theorem}[section]
\newtheorem{lemma}[theorem]{Lemma}

\newtheorem{proposition}[theorem]{Proposition}
\theoremstyle{definition}

\title{How to take the continuum limit \\ of a gravity algebra}

\author{Chris Akers,}
\author{Mudassir Moosa,}
\author{and Johannes Reinking}

\affiliation{Department of Physics and\\ Center for Theory of Quantum Matter\\
University of Colorado\\ Boulder, CO 80309}

\emailAdd{chris.akers@colorado.edu}
\emailAdd{mudassir.moosa@colorado.edu}
\emailAdd{johannes.reinking@colorado.edu}

\abstract{
Many finite-dimensional models of holography describe a subregion by an algebra with a non-trivial center. Far from being incidental, this center contains an area operator that plays a crucial physical role, for example in the connection between quantum error correction and holographic entanglement entropy. These models can be viewed as regulated descriptions of gravity, so one would like to recover the continuum algebra as the regulator is removed. Yet in continuum semiclassical gravity, subregion algebras are generally factors (often Type $\mathrm{II}$ crossed-product factors), whose centers are trivial. 
This raises a puzzle, because refining the regulator can increase the number of possible area eigenvalues toward a continuum.
Hence the center seems to become richer, only to disappear in the limit.

We explain how this can happen by constructing an explicit sequence of finite-dimensional algebras with non-trivial centers whose inductive limit is a Type $\mathrm{II}_\infty$ crossed-product factor. The key ingredient is a choice of embedding maps that shift the ``area'' degree of freedom by the modular energy of newly resolved matter degrees of freedom. As a result, operators that are central at one cutoff survive at finer resolutions, but cease to be central. The embeddings also identify a combination of area and modular energy that has a well-defined continuum limit, and yield a family of traces that becomes the canonical Type $\mathrm{II}$ trace in the limit. 
This gives rise to entropies that are cutoff independent, composed of an ``area'' term and a ``matter entropy'' term that each change with cutoff, while their sum does not.
}

\begin{document}
\maketitle
\section{Introduction}

A vital feature of many finite-dimensional models of holography is that the algebra of a subregion has a non-trivial center.
In Harlow's formulation of holographic quantum error correction \cite{Harlow:2016vwg}, the center contains an \emph{area operator}, and its presence plays an important role in the connection between quantum error correction and the Ryu--Takayanagi formula \cite{Ryu:2006bv,Faulkner:2013ana,Engelhardt:2014gca}. 
This algebraic structure has also played an important role in results concerning fixed-area states \cite{Akers:2018fow,Dong:2018seb}, refinements of subregion duality \cite{Akers:2023fqr}, and quantum magic \cite{Cao:2023mzo}, as well as in holographic toy models such as tensor networks \cite{Donnelly:2016qqt,Dong:2023kyr,Akers:2024ixq,Akers:2024wab}. 
Interestingly, a rather different picture has emerged for continuum semiclassical gravity. In a number of settings, the algebra of observables associated with a gravitational subregion is a Type $\mathrm{II}$ von Neumann (vN) \emph{factor} \cite{Witten:2021unn,Penington:2023dql,Chandrasekaran:2022cip,Jensen:2023yxy}, meaning it has \emph{no non-trivial center}. 
We would like to view these finite-dimensional models as regulated descriptions of continuum gravity. But refining the regulator tends to \emph{increase} the number of possible area eigenvalues, toward a continuum. 
Hence the center seems to become \emph{richer}, only to disappear in the limit. 
How can this happen, and what becomes of the area operator?
Answering this question concretely and rigorously is the main objective of this paper.

There is already a physical explanation for why a central area operator should fail to survive in continuum gravity. Chandrasekaran, Penington, and Witten \cite{Chandrasekaran:2022eqq} argue that a sharply localized area operator would generate relative boosts that produce singular matter configurations, while smoothing the boost to make it well-defined destroys its centrality. This explains why the center should be absent in the continuum, but leaves open a different question: how does the center disappear \emph{in taking the continuum limit} of the finite-dimensional algebras? Our aim is to answer this question constructively. We specify explicit embeddings between successive cutoffs and follow the central operators through the limit, showing precisely how they cease to be central and how the crossed-product factor emerges.

Let us first recall the finite-dimensional picture more precisely. Harlow \cite{Harlow:2016vwg} considered a setting in which a cutoff allows one to associate a finite-dimensional Hilbert space to the gravitational theory (see also \cite{Dong:2018seb,Akers:2018fow,Akers:2023fqr}). There is a direct-sum decomposition
$\mathcal H=\bigoplus_\alpha(\mathcal H_{A_\alpha}\otimes\mathcal H_{A'_\alpha})$
for which the algebra of a subregion takes the form
\begin{equation}\label{eq:finite_alg}
    \mathcal A
    =\bigoplus_\alpha\bigl(B(\mathcal H_{A_\alpha})\otimes\mathbf 1_{A'_\alpha}\bigr),
\end{equation}
and its commutant is
$\mathcal A'=\bigoplus_\alpha\bigl(\mathbf 1_{A_\alpha}\otimes B(\mathcal H_{A'_\alpha})\bigr)$.
When there is more than one sector $\alpha$, this algebra has a non-trivial center: its elements are proportional to the identity in each sector, but can differ between sectors. The area operator associated with the surface bounding the subregion belongs to this center, in Harlow's construction, naturally reflecting that the area can be measured from either side. Thus the failure of \eqref{eq:finite_alg} to be a factor is a feature of the regulated description, not an accident.

The continuum picture is interestingly different. In familiar continuum QFT examples, local algebras are typically Type $\mathrm{III}_1$ vN factors \cite{arakiTypeNeumannAlgebra1964,casiniLecturesEntanglementQuantum2023}, which have no trace and hence no density matrices in the usual sense.\footnote{See Appendix \ref{app:vNA} for a review of von Neumann algebras and their types.} 
But in semiclassical gravity, where quantum fields are coupled to fluctuations of the metric in an expansion in Newton's constant $G_N$ \cite{Leutheusser:2021frk,Leutheusser:2021qhd,Leutheusser:2022bgi,Chandrasekaran:2022eqq,Jensen:2023yxy,Furuya:2023fei,Lashkari:2024lkt,deBoer:2025rxx,Penington:2025hrc}, the relevant algebra is often instead a Type $\mathrm{II}$ \emph{crossed-product} factor. Crucially, Type $\mathrm{II}$ algebras admit a trace, and therefore density matrices and associated notions of entropy. This has led to striking results in black hole thermodynamics, including the identification of generalized gravitational entropy with Type $\mathrm{II}$ entropy \cite{Chandrasekaran:2022eqq,Chandrasekaran:2022cip,Jensen:2023yxy}, and new derivations of the generalized second law \cite{Chandrasekaran:2022eqq,Faulkner:2024gst}.

For reference, let us spell out the crossed-product algebra we have in mind; we will explain its structure more fully in Section~\ref{sec:continuum_area}. Suppose $\mathcal A\subset B(\mathcal H_\Omega)$ is a Type $\mathrm{III}_1$ factor and $\ket\Omega\in\mathcal H_\Omega$ is cyclic and separating. Let $\Delta_\Omega=e^{-L}$ be its modular operator, where $L$ is the full modular Hamiltonian associated with $\ket\Omega$; we will often suppress the dependence on $\Omega$ and write $\Delta=e^{-L}$. On the extended Hilbert space $\widehat{\mathcal H}=\mathcal H_\Omega\otimes L^2(\mathbb R)$, with position and momentum operators $\hat q$ and $\hat p$ on $L^2(\mathbb R)$, the crossed-product can be represented as
\begin{align}\label{eq:cp_alg}
    \mathcal A_{\rtimes}
    =\left\{e^{-iL\hat p}a\,e^{iL\hat p},\ e^{it\hat q}
      \ \Big|\ a\in\mathcal A,\ t\in\mathbb R\right\}''\, .
\end{align}
For $\mathcal{A}$ a Type $\mathrm{III}_1$ factor, this is a Type $\mathrm{II}_\infty$ factor, with a faithful normal semifinite trace unique up to normalization \cite{takesakiDualityCrossedProducts1973,daeleContinuousCrossedProducts1978}. Such algebras are appropriate, for example, for gravitational subregions infinite in extent, including black hole exteriors \cite{Witten:2021unn,Chandrasekaran:2022eqq}; for certain finite regions, Type $\mathrm{II}_1$ factors are instead appropriate \cite{Chandrasekaran:2022cip,Jensen:2023yxy}.

We therefore have two descriptions that both play important roles in gravity: the regulated algebra \eqref{eq:finite_alg}, whose non-trivial center contains the area operator, and the continuum algebra \eqref{eq:cp_alg}, which is a factor. We want to understand explicitly how the first can approach the second. There is also a second puzzle: the finite algebras admit many inequivalent traces, corresponding to different weights for their central sectors, whereas the limiting Type $\mathrm{II}$ factor has a unique trace up to normalization. How is that trace selected? These are the questions we address in this paper.

Our approach is to construct the continuum algebra as an \emph{inductive limit} of finite-dimensional systems. We consider Hilbert spaces $\mathcal H_N$ and algebras $\mathcal A_N\subseteq B(\mathcal H_N)$, which we think of as describing successively finer resolutions. Crucially, specifying the algebras at each resolution is not enough: we must also choose \emph{embedding maps} \cite{vanLuijk:2023nep,Chemissany:2025vye}
\begin{align}
    \iota_N &: \mathcal H_N\longrightarrow\mathcal H_{N+1},\\
    \gamma_N &: \mathcal A_N\longrightarrow\mathcal A_{N+1},
\end{align}
which identify states and operators at one resolution with their representatives at the next. Subject to appropriate compatibility conditions, $a_N$ and $\gamma_N(a_N)$ represent the same limiting operator $[a_N]$, and the limiting algebra is generated by these equivalence classes. We review the details in Section~\ref{sec:review}.

Our main result is an explicit choice of embeddings for which algebras of the regulated-gravity form \eqref{eq:finite_alg} have precisely \eqref{eq:cp_alg} as their inductive limit. The key is a ``twisting'' of the embeddings that mixes an area-like degree of freedom with the modular energy of newly resolved matter degrees of freedom. As new matter degrees of freedom are added, an operator that measured area at the coarser cutoff is represented at the finer cutoff by an operator involving the modular energy of those new degrees of freedom. It remains central in the image of the old algebra, but need not commute with the new operators available at the finer resolution. Thus the central operator has not disappeared; rather, it has \emph{ceased to be central}. This is the mechanism by which the non-trivial finite-level centers give way to a factor.

These embedding maps have a natural physical interpretation. As the UV regulator is removed, additional matter degrees of freedom are resolved and their modular energy is counted explicitly. Part of what was previously treated as a regulated area-like contribution is then counted as matter modular energy. The embeddings implement this redistribution, with the modular-energy-dependent shifts of the two terms canceling. Writing $\hat x$ for the area-like coordinate and $K_N=\sum_{j=1}^N K_{(j)}$ for the total modular energy of the resolved matter degrees of freedom, we identify the combination
\begin{align}
    \hat q_N:=\hat x+K_N \, .
\end{align}
In the limiting representation, the bounded functions $e^{it\hat q_N}$ converge to $e^{it\hat q}$. This nicely matches the old idea that in gravity, an area term (with appropriate background subtraction) and a bulk modular Hamiltonian combine into a regulator-independent quantity (see e.g. \cite{Bousso:2015mna, Jafferis:2015del}).

\begin{figure}[!htbp]
    \centering
    \begin{tikzpicture}[x=0.96cm,y=0.96cm,>=Stealth,font=\small]
    \definecolor{coarsearea}{RGB}{45,99,169}
    \definecolor{finearea}{RGB}{187,53,52}

    \node[font=\small\bfseries] at (2.5,4.12) {Coarser cutoff $\delta_N$};
    \node[font=\small\bfseries] at (8.7,4.12) {Finer cutoff $\delta_{N+1}$};

    \draw[line width=5.2mm,coarsearea!80] (2.5,0.18)--(2.5,3.12);

    \draw[thick] (0,0.15) rectangle (5,3.15);
    \foreach \x in {0.5,1.3,2.1,2.9,3.7,4.5}{
        \foreach \y in {0.5,1.2,1.9,2.6}{\fill (\x,\y) circle (0.049);}
    }

    \draw[thick] (6.2,0.15) rectangle (11.2,3.15);
    \foreach \x in {6.7,6.9,...,10.7}{
        \foreach \y in {0.35,0.65,...,2.75}{\fill (\x,\y) circle (0.028);}
    }

    \draw[coarsearea,very thick] (8.43,0.17)--(8.43,3.13);
    \draw[coarsearea,very thick] (8.97,0.17)--(8.97,3.13);
    \draw[finearea,line width=2.5mm] (8.7,0.17)--(8.7,3.13);

    \draw[->,thick] (5.33,1.65)--(5.87,1.65);
    \node[font=\scriptsize,align=center] at (5.60,2.10) {refine};

    \node[text=coarsearea,font=\scriptsize,align=center] at (2.5,-0.26)
        {old, coarse area operator};
    \node[text=finearea,font=\scriptsize,align=center] at (8.7,-0.34)
        {red: new area operator};

    \node[font=\scriptsize,align=center,fill=white,inner sep=1.8pt] (modes)
        at (9.95,3.51) {newly resolved modes};
    \draw[->,finearea!85!black,thin] (modes.south) to[out=-110,in=60] (8.90,2.58);

    \node[text=coarsearea,font=\scriptsize] at (10.1,-0.72)
        {blue: extent of old operator};

    \node[font=\footnotesize] at (5.6,-1.36)
        {$q=x_N+K_N=x_{N+1}+K_{N+1}$};
\end{tikzpicture}
    \caption{Cartoon illustrating the idea behind the cutoff-dependent area operator. At the coarser cutoff (left), the blue strip represents an area-like contribution that includes the effects of unresolved short-distance modes. At the finer cutoff (right), the red line represents the new area operator, while the newly resolved modes between it and the blue lines are counted explicitly through their modular energy. The division between the two contributions changes, but the combined quantity $q=x+K$ is preserved. We explain this picture in more detail in Section~\ref{sec:physical-picture}.}
    \label{fig:cutoff-shift-intro}
\end{figure}
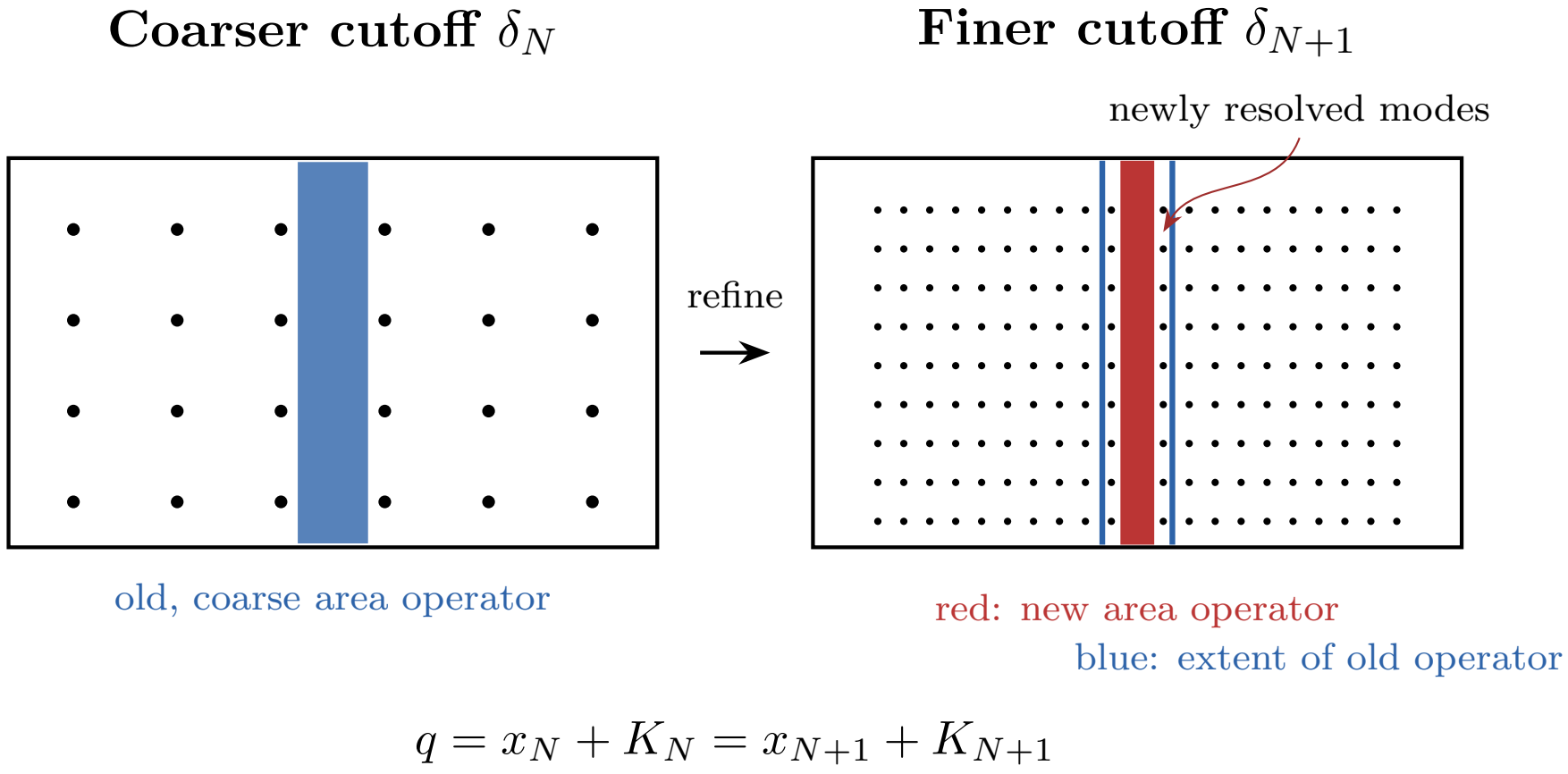

Figure~\ref{fig:cutoff-shift-intro} illustrates the physical picture. At a coarser cutoff, the area-like operator effectively includes contributions from short-distance modes that have not yet been resolved. At a finer cutoff, these modes contribute explicitly to the modular energy, while the area-like term changes to compensate.

This illustrates a more general lesson for how we can understand the limit, given a set of embeddings: look for quantities that are exactly compatible ($N$-independent) under refinement, or whose finite-level representatives converge to a well-defined limiting object. Besides $\hat q_N$, an important example is the trace. At each finite level, different weights for the central sectors give different traces. For a trace to pass consistently to the limit, however, it must respect the embeddings. We identify compatible choices and show that they give the canonical Type $\mathrm{II}$ trace in the limit. Since the limiting algebra is a factor, any compatible family that induces a faithful normal semifinite trace on it must agree with this one up to normalization. The compatible traces in turn give compatible density matrices. In the construction of Section~\ref{sec:continuum_area}, the density matrix of a state at one cutoff embeds to its density matrix at the next, and the resulting entropy takes the form of a generalized entropy: the expectation value of the area-like operator plus the entropy of the matter and area degrees of freedom (Section~\ref{sec:continuum-entropy}). Each of these two terms depends on the cutoff, but their sum does not. 
This realizes the kind of UV cancellation underlying generalized entropy in the Susskind--Uglum picture \cite{SusskindUglum:1994}: the increase in matter entropy as we change the cutoff is exactly offset by a decrease in the regulated area-like contribution. 

An important related precursor is the work of Soni \cite{Soni:2023approx}, who developed a Type $\mathrm{I}$ approximation to the gravitational crossed-product for algebras with non-trivial centers. That work gives a concrete change of dressing from an area variable to a boundary-energy variable, together with a renormalized trace, and relates its invariance to coarse-graining. 
Our work is complementary and addresses a different question. In Soni's work, the comparison with the Type $\mathrm{II}$ crossed-product relies on semiclassical assumptions, including an almost-continuous area spectrum and Type $\mathrm{I}$ approximations to the bulk algebra, and the focus is not on embedding maps between successive finite-dimensional algebras or on whether their limit is a factor. Here we give such embeddings explicitly and identify their exact inductive limit with the crossed-product. This allows us to track how central operators lose their centrality and how finite-level traces become the canonical Type $\mathrm{II}$ trace.

It is worth emphasizing that the novelty is not simply that a Type $\mathrm{II}_\infty$ factor can arise as a limit of finite-dimensional algebras: this is already a general property of hyperfinite factors.\footnote{The hyperfinite Type $\mathrm{III}_1$ factor is unique up to isomorphism \cite{haagerupConnesBicentralizerProblem1987}, and its modular crossed-product is an injective Type $\mathrm{II}_\infty$ factor \cite{takesakiDualityCrossedProducts1973}, hence the unique hyperfinite Type $\mathrm{II}_\infty$ factor \cite{connesClassificationInjectiveFactors1976}. In particular, it can be generated by an increasing family of finite-dimensional subalgebras, including full matrix algebras with non-unital inclusions.} 
What is new is that our finite algebras have the specific structure \eqref{eq:finite_alg} of regulated gravity, and our explicit embeddings show how the non-trivial center disappears while recovering the crossed-product operators and trace.

We present the material as follows.
In Section \ref{sec:review} we review inductive limits.
In Section~\ref{sec:continuum_area}, we warm up by giving a construction where the area-like coordinate is continuous at all $N$, making the essential ideas easier to see. 
Then, in Section~\ref{sec:fully_finite}, we give the fully finite-dimensional construction and prove that it has the same Type $\mathrm{II}_\infty$ crossed-product limit. Section~\ref{sec:discussion} discusses implications and directions for future work.

\section{Review: Inductive limits}\label{sec:review}

\subsection{Inductive limits}
\label{sec:indlimit}
Inductive limits are a way to define a ``limiting'' Hilbert space $\mathcal{H}$ and ``limiting'' von Neumann algebra $\mathcal{A}$ from infinite sequences.
See Appendix \ref{app:vNA} for a review of von Neumann algebras, and Appendix \ref{app:notation} for a table of notation.
Defining an inductive limit requires the following ingredients:
\begin{enumerate}
    \item A sequence of Hilbert spaces 
    $$    \mathcal{H}_1,~\mathcal{H}_2,~\dots,~\mathcal{H}_N,~\dots.
    $$
    \item A sequence of von Neumann algebras
    $$
    \mathcal{A}_1,~\mathcal{A}_2,~\dots,~\mathcal{A}_N,~\dots,
    $$
    where $\mathcal{A}_N \subseteq B(\mathcal{H}_N)$.
    \item A sequence of state embedding maps
    $$
        \iota_1,~\iota_2,~\dots,~\iota_N,~\dots,
    $$
    where $\iota_N: \mathcal{H}_N \to \mathcal{H}_{N+1}$ is an isometry.
    \item A sequence of operator embedding maps
    $$
        \gamma_1,~\gamma_2,~\dots,~\gamma_N,~\dots,
    $$
    where $\gamma_N: \mathcal{A}_N \to \mathcal{A}_{N+1}$ is a $*$-homomorphism that is compatible with $\iota_N$ in the sense that for any $a \in \mathcal{A}_N$ and $\ket{\psi} \in \mathcal{H}_N$, 
    $$
        \gamma_N(a) \iota_N \ket{\psi} = \iota_N (a \ket{\psi}).
    $$
    We do not require $\gamma_N$ to be unital. When it is not, the limiting representative of the identity $\mathbf{1}_N$ is a projection rather than the identity; this will happen in Section~\ref{sec:fully_finite}.
    We also do not require it to be normal,\footnote{A map between von Neumann algebras is normal if it is continuous in the ultraweak topology.} though all of the operator embedding maps we will introduce will be normal.
    Note that this compatibility automatically implies $\ker \gamma_N = \{0\}$ because if $\gamma_N(a)=0$ then $\iota_N a \ket{\psi} = \gamma_N(a) \iota_N \ket{\psi} = 0$ which implies $a = 0$. Furthermore, compatibility ensures that operator norm is preserved exactly, $\lVert\gamma_N(a)\rVert = \lVert a\rVert$, because $\lVert\gamma_N(a)\rVert \ge \lVert \iota_N^\dagger \gamma_N(a) \iota_N \rVert = \lVert a \rVert$ while all $*$-homomorphisms are contractive, meaning $\lVert \gamma_N(a)\rVert \le \lVert a \rVert$.
\end{enumerate}
With these, we define state embeddings for $M > N$
\begin{equation}
\begin{split}
    \iota_{NM}:&~~ \mathcal{H}_N \to \mathcal{H}_M~, 
    \\&~~ \ket{\psi_N} \mapsto \iota_{M-1} \circ \dots \circ \iota_N \ket{\psi_N}~,
\end{split}
\end{equation}
and for operators
\begin{equation}
\begin{split}
    \gamma_{NM}:&~~ \mathcal{A}_N \to \mathcal{A}_M~, 
    \\&~~ a \mapsto \gamma_{M-1} \circ \dots \circ \gamma_N(a)~.
\end{split}
\end{equation}
We take $\iota_{NN}$ and $\gamma_{NN}$ to be the identity maps.
We define an equivalence relation between states by saying two states $\ket{\phi_N} \in\mathcal{H}_N$ and $\ket{\psi_M}\in\mathcal{H}_M$ are equivalent if $\iota_{NL}\ket{\phi_N}=\iota_{ML}\ket{\psi_M}$ for some $L\geq M,N$. Since the $\iota_N$ are injective, for $M\geq N$ this is the same as $\ket{\psi_M}=\iota_{NM}\ket{\phi_N}$.
Let $[\ket{\phi_N}]$ denote the equivalence class, and define a vector space $\mathcal{V}$ that includes all equivalence classes, endowed with the definitions (for $M \geq N$ and $c\in\mathbb{C}$)
\begin{equation}
\begin{split}
    c\, [\ket{\phi_N}] &:= [c\ket{\phi_N}], \\
    [\ket{\phi_N}] + [\ket{\psi_M}] &:= [\iota_{NM}\ket{ \phi_N} + \ket{\psi_M}].
\end{split}
\end{equation}
We promote $\mathcal{V}$ to a Hilbert space by defining an inner product and completing $\mathcal{V}$ with respect to that norm.
The inner product is
\begin{align}
\braket{[\ket{\psi_M}],[\ket{\phi_N}]} := \braket{\psi_M|\iota_{NM}|\phi_N},
\end{align}
which does not depend on which representatives we choose because the $\iota_N$ are isometries.
Completing this Hilbert space with respect to the norm induced by this inner product gives us the inductive limit Hilbert space:
\begin{align}
\mathcal{H} := \overline{\{[\ket{\phi_N}] \mid \ket{\phi_N} \in\mathcal{H}_N,N\ge1\}}.
\end{align}
We might alternatively write this as
\begin{equation}
    \mathcal{H} = \overline{\bigcup_{N\ge1} [\mathcal{H}_N]}.
\end{equation}
Note that not every equivalence class in $\mathcal{H}$ will have a representative in every $\mathcal{H}_N$. But once it has a representative in some $\mathcal{H}_N$, then it has a representative in every $\mathcal{H}_M$ for $M \ge N$.

The algebra $\mathcal{A}$ is defined analogously. 
Define an equivalence relation between operators by saying two operators $a_N\in\mathcal{A}_N$ and $b_M\in\mathcal{A}_M$ are equivalent if $\gamma_{NL}(a_N) = \gamma_{ML}(b_M)$ for some $L\geq M,N$. 
Let $[a_N]$ denote the equivalence class, and define a space of operators that includes all of these equivalence classes.
Define the action of these $[a_N]$ on states in $\mathcal{H}$ to be
\begin{align}
[a_N][\ket{\phi_M}] := [\gamma_{NK}(a_N)\iota_{MK}\ket{\phi_M}],\quad K\ge \max(M,N),
\end{align}
which is independent of representatives and the choice $K$. Since $*$-homomorphisms are contractive, $[a_N]$ extends to a bounded operator on $\mathcal{H}$. 
The inductive limit algebra is then
\begin{align}
\mathcal{A} := \{[a_N] \mid a_N\in\mathcal{A}_N,N\ge1\}^{\prime\prime}.
\end{align}
We might alternatively write this as
\begin{align}
    \mathcal A=\left(\bigcup_{N\geq1}[\mathcal A_N]\right)^{\prime\prime}.
\end{align}

\subsection{Example: Type $\rm II$ and $\rm III$ factors from inductive limits}
\label{sec:Araki-Woods}
Let's use an inductive limit to construct Type $\rm II$ and $\rm III$ factors from sequences of finite Hilbert spaces and algebras. This is the familiar Araki--Woods construction \cite{powersRepresentationsUniformlyHyperfinite1967,arakiClassificationFactors1968,Witten:2018zxz}. It differs from our eventual goal of obtaining \eqref{eq:cp_alg} from a sequence of \eqref{eq:finite_alg} in two ways: each finite algebra here is already a factor, and the limiting algebra is not itself a crossed-product. Nevertheless, this example illustrates how the type of an algebra can change in an inductive limit.

We start with a sequence of Hilbert spaces $\{\mathcal{Q}_N\}_{N\geq1}$, where $\mathcal{Q}_N$ consists of $N$ pairs of qubits,
\begin{align}
    \mathcal{Q}_N
    :=\bigotimes_{j=1}^N\left(\mathcal{Q}_\ell^{(j)}\otimes\mathcal{Q}_r^{(j)}\right)
    =(\mathbb{C}^2\otimes\mathbb{C}^2)^{\otimes N} \, .
    \label{eq-def-Hn}
\end{align}
We consider the algebra $\mathcal{A}_\ell^N$ of operators acting on the left qubit of each pair,
\begin{align}
    \mathcal{A}_\ell^N
    :=\bigotimes_{j=1}^N\left(B(\mathcal{Q}_\ell^{(j)})\otimes\mathbf{1}_r^{(j)}\right)
    =(B(\mathbb{C}^2)\otimes\mathbf{1}_2)^{\otimes N} \, .
    \label{eq-def-An}
\end{align}
Its commutant is $\mathcal{A}_r^N=(\mathbf{1}_2\otimes B(\mathbb{C}^2))^{\otimes N}$, the algebra acting on the right qubits. In particular, $\mathcal{A}_\ell^N$ is a Type $\rm I$ factor for every finite $N$.

Next we define the embedding maps. For the $j$-th qubit pair, choose the normalized entangled state
\begin{align}
    \ket{\phi_j}
    =\frac{e^{-\lambda_j/2}\ket{00}+e^{\lambda_j/2}\ket{11}}{\sqrt{2\cosh\lambda_j}},
    \qquad \lambda_j\in\R \, .
    \label{eq:phi_N}
\end{align}
The parameters $\lambda_j$ determine the relative Schmidt weights and are allowed to depend on $j$. Equivalently, the reduced state on the left qubit is
$\rho_j=e^{-\lambda_j Z_{(j)}}/(2\cosh\lambda_j)$, so we define the normalized modular Hamiltonian of the $j$-th left qubit by
$K_{(j)}=-\log\rho_j=\lambda_j Z_{(j)}+\log(2\cosh\lambda_j)\,\mathbf{1}$. We define
\begin{align}
    \iota_N^{(1)}\ket{\psi_N}&:=
        \ket{\psi_N}\otimes\ket{\phi_{N+1}} \, ,\\
    \gamma_N^{(1)}(a_N)&:=
        a_N\otimes\left(\mathbf{1}_2\otimes\mathbf{1}_2\right) \, .
\end{align}
The first map is isometric because $\ket{\phi_{N+1}}$ is normalized. The second adds the identity on the new qubit pair, and is compatible with the first:
\begin{align}
    \gamma_N^{(1)}(a_N)\iota_N^{(1)}\ket{\psi_N}
    =\iota_N^{(1)}\left(a_N\ket{\psi_N}\right) \, .
\end{align}
Thus these maps define inductive limits of both the Hilbert spaces and the algebras. We denote the resulting Hilbert space by $\mathcal{H}_\Omega$, with reference vector $\ket{\Omega}:=[\ket{\phi_1}]_1$. We will use a subscript $1$ on equivalence classes defined by these Araki--Woods embeddings, to distinguish them from the full embeddings in the next section.

Let's first look at the limiting Hilbert space $\mathcal{H}_\Omega$.
As discussed in Section \ref{sec:indlimit}, its states are
equivalence classes $[\ket{\psi_N}]_1$ and their completion.
Recall that two states belong to the same equivalence class
if they are related by the embedding maps $\iota_N^{(1)}$.
In our case, these maps simply append an entangled qubit
pair. Thus, for any $M>N$, the equivalence class
$[\ket{\psi_N}]_1$ contains the representative
\begin{align}
    \iota_{M-1}^{(1)}\circ\cdots\circ\iota_N^{(1)}\ket{\psi_N}
    =\ket{\psi_N}\otimes\ket{\phi_{N+1}}
    \otimes\cdots\otimes\ket{\phi_M} \, .
\end{align}
Since we can take $M$ arbitrarily large, we can think
of the equivalence class as the state $\ket{\psi_N}$
followed by an infinite tail of reference qubit pairs:
\begin{align}
    [\ket{\psi_N}]_1
    \quad\longleftrightarrow\quad
    \ket{\psi_N}\otimes\ket{\phi_{N+1}}\otimes
    \ket{\phi_{N+2}}\otimes\cdots \, .
\end{align}
The right hand side is a convenient notation for the inductive limit.
In particular, it emphasizes that
inner products are the same using any representative of a given equivalence class.

\begin{figure}[tbp]
    \centering
    \begin{tikzpicture}[x=1cm,y=1cm,>=Stealth,font=\small]
        \fill[blue!6,rounded corners=4pt] (0.65,-0.53) rectangle (4.18,1.67);
        \draw[blue!65!black,thick,rounded corners=4pt] (0.65,-0.53) rectangle (4.18,1.67);
        \foreach \x in {1.22,2.35,3.48}{
            \fill (\x,0) circle (0.09);
            \fill (\x,1.14) circle (0.09);
        }
        \node[blue!65!black] at (2.42,-0.88) {$\ket{\psi_N}$: arbitrary state of the first $N$ pairs};
        \node[anchor=east,font=\footnotesize] at (0.5,1.14) {right};
        \node[anchor=east,font=\footnotesize] at (0.5,0) {left};
        \foreach \x/\lbl in {5.15/{N+1},6.48/{N+2},7.81/{N+3}}{
            \draw[densely dashed,black!60,thick] (\x,0.06)--(\x,1.08);
            \fill (\x,0) circle (0.09);
            \fill (\x,1.14) circle (0.09);
            \node[font=\footnotesize] at (\x,-0.46) {$\ket{\phi_{\lbl}}$};
        }
        \node at (8.9,0.58) {$\cdots$};
        \draw[decorate,decoration={brace,mirror,amplitude=4pt},thick,blue!60!black]
             (4.68,-1.13)--(8.95,-1.13);
        \node[blue!60!black,font=\footnotesize] at (6.83,-1.57) {reference tail fixed by $\iota_N^{(1)}$};
    \end{tikzpicture}
    \caption{The Araki--Woods inductive limit as an infinite chain of qubit pairs. A vector
    $[\ket{\psi_N}]_1$ can be represented by an arbitrary state on the first $N$ pairs,
    followed by the reference pairs $\ket{\phi_{N+1}},\ket{\phi_{N+2}},\ldots$.
    Such finite modifications span a dense subspace of $\mathcal H_\Omega$.}
    \label{fig:aw-reference-tail}
\end{figure}
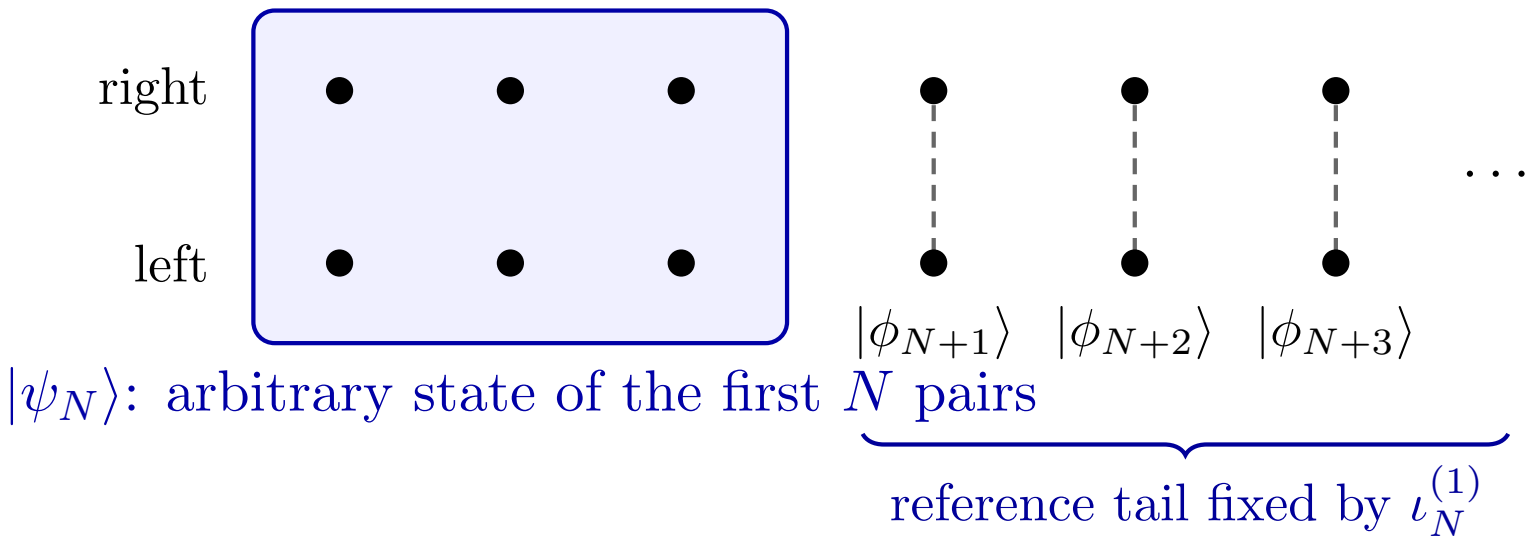

In this picture, states of the form $[\ket{\psi_N}]_1$ are represented by states that differ from the
reference chain on only finitely many qubit pairs.
General states in the completion need not have this
simple form, but they can be approximated arbitrarily
well by such states. Figure~\ref{fig:aw-reference-tail} illustrates the resulting infinite-chain picture.

The limiting algebra is similarly obtained from the
finite left-qubit algebras:
\begin{align}
    \mathcal{A}_\ell
    =\left\{[a_N]_1\mid a_N\in\mathcal{A}_\ell^N,\
    N\geq1\right\}^{\prime\prime}
    \subset B(\mathcal{H}_\Omega) \, .
    \label{eq:Aell}
\end{align}
To understand the equivalence classes $[a_N]_1$, recall
that our operator embedding maps simply append the
identity on each new qubit pair. Thus, for any $M>N$,
the same operator is represented at level $M$ by
\begin{align}
    \gamma_{M-1}^{(1)}\circ\cdots\circ\gamma_N^{(1)}(a_N)
    =a_N\otimes\mathbf{1}_{N+1}\otimes\cdots
    \otimes\mathbf{1}_M \, .
\end{align}
Just as for the states, we can therefore think of
$[a_N]_1$ as an operator acting non-trivially only on
the first $N$ left qubits, with the identity on all
subsequent pairs. Its action on the limiting Hilbert
space follows directly from the compatibility of
the state and operator embedding maps.

Taking the double commutant also includes operator
limits that need not act on only finitely many qubits.
Exactly which operators appear when taking the double commutant depends on the reference state, and in fact, the type of $\mathcal{A}_\ell$ depends on the choice of $\{\lambda_j\}$. If $\lambda_j=0$ for every $j$, each qubit pair is maximally entangled and the limiting algebra is the hyperfinite Type $\rm II_1$ factor. For a suitable (fairly general) sequence we instead obtain a Type $\rm III_1$ factor. For example, one can alternate two nonzero values $r,s$ for which $r/s$ is irrational \cite{arakiClassificationFactors1968,Witten:2018zxz}. This gives us a familiar example of how an inductive limit of finite Type $\rm I$ factors can produce an algebra of a different type.

There is also a useful lesson for what follows. We could have described this construction by starting directly from the infinite reference chain and its finite left-qubit operators. However, writing the embedding maps explicitly shows which choices went into the limit. In particular, here the operator map simply adds the identity and the state map adds an entangled pair. In the next section we will use more interesting embedding maps, and that freedom will be essential for obtaining the crossed-product algebra \eqref{eq:cp_alg} from finite algebras of the form \eqref{eq:finite_alg}.

\section{Inductive limit with continuous area operator}
\label{sec:continuum_area}

Our ultimate goal is to obtain the crossed-product algebra \eqref{eq:cp_alg} as the inductive limit of algebras of the form \eqref{eq:finite_alg}.
In this section we will warm up by letting $\alpha$ take a \emph{continuum} of values, promoting the direct sum to a direct integral, obtaining that crossed-product algebra from a sequence of algebras of the form
\begin{equation}\label{eq:warmup_finite_alg}
    \mathcal{A}_N = \int^\oplus_{\mathbb{R}} B(\mathcal{Q}_{\ell,N}) \otimes \mathbf{1}_r~ d\mu(\alpha),
\end{equation}
where $\mathcal{Q}_{\ell,N}$ is the Hilbert space of $N$ ``left'' qubits and $\mathbf{1}_r$ is the identity on $N$ ``right'' qubits, as defined below.
This is not ultimately what we are interested in because here each $\mathcal{A}_N$ will act on an infinite dimensional Hilbert space.
Still, it is close enough to convey many of the important lessons.
For example, each $\mathcal{A}_N$ has a non-trivial center, but the limiting algebra will be a factor, and we will see how that arises.

Note that we give all technical exposition first, in Subsections \ref{sec:continuous_area_setup} through \ref{sec:continuous_area_center}. The physical interpretation can be found in Subsection \ref{sec:physical-picture}.

\subsection{Setup}\label{sec:continuous_area_setup}
First note that we can forgo a discussion in terms of direct integrals in favor of simple tensor products, using the standard direct-integral identifications \cite{takesakiTheoryOperatorAlgebras1979}:
\begin{align}
     \int^\oplus_{\mathbb{R}} \mathcal{H} \, dx  &\cong \mathcal{H} \otimes L^2(\mathbb{R}),\label{eq:dir_int_as_tp_hilb}
     \\
    \int^\oplus_{\mathbb{R}} \mathcal{A} \, dx &\cong \mathcal{A} ~ \bar{\otimes}~ \{ e^{i t \hat{x}} | t \in \mathbb{R}\}''. \label{eq:dir_int_as_tp_alg}
\end{align}
The meaning of $\bar{\otimes}$ is that the algebra is given by the weak closure of the tensor product algebra (equivalently, given by the double commutant of the tensor product algebra).
The double commutant in \eqref{eq:dir_int_as_tp_alg} is taken inside the set of all operators on the $L^2(\mathbb{R})$. 
The meaning of \eqref{eq:dir_int_as_tp_hilb} is that there is a canonical unitary isomorphism $\mathcal{H} \otimes L^2(\mathbb{R}) \cong \int^\oplus_{\mathbb{R}} \mathcal{H} \, dx$, which maps $\ket{i} \otimes \ket{\psi} \in \mathcal{H} \otimes L^2(\mathbb{R})$ to $\int \psi(x)\ket{i,x} dx \in \int_{\mathbb{R}}^\oplus \mathcal{H} \, dx$ and vice-versa.  
The equivalence of algebras \eqref{eq:dir_int_as_tp_alg} follows, once we recognize that the direct integral algebra $\int^\oplus_{\mathbb{R}} \mathcal{A} \, dx$ is defined to consist only of operators that act strictly pointwise in $x$, so we do not get all operators on $L^2(\mathbb{R})$ but instead only those which do not shift $x$, which is the algebra of operators $f(\hat{x})$ where $f$ is a bounded function.
We could have emphasized the algebra contains all bounded functions of $\hat{x}$, writing the right hand side of \eqref{eq:dir_int_as_tp_alg} as $\mathcal{A} \bar{\otimes} L^\infty(\mathbb{R})$, but we chose this equivalent presentation with exponentials because of the cleaner parallel to how the crossed-product is often written, as in \eqref{eq:cp_alg}.
Note these functions of $\hat{x}$ are non-trivial and central, so the algebra \eqref{eq:dir_int_as_tp_alg} is not a factor.

The sequence of Hilbert spaces will be
\begin{equation}\label{eq:HN_l2r}
    \mathcal{H}_N := \mathcal{Q}_N\otimes L^2(\mathbb{R})_x,
\end{equation}
where $\mathcal{Q}_N=\bigotimes_{j=1}^N(\mathcal{Q}_\ell^{(j)}\otimes\mathcal{Q}_r^{(j)})$ is the Hilbert space of the $N$ qubit pairs introduced in Section~\ref{sec:Araki-Woods}.
What's new is that now our $\mathcal{H}_N$ come with an $L^2(\mathbb{R})_x$, where the subscript $x$ emphasizes that $\hat{x}$ is the position operator on it.
This will help distinguish it from $L^2(\mathbb{R})_q$ later on.

The sequence of algebras will be
\begin{equation}\label{eq:AN_l2r}
\begin{split}
    \mathcal{A}_N :=&\, \mathcal{A}_\ell^N \bar{\otimes} \{ e^{i t \hat{x}} | t \in \mathbb{R}\}'' 
    \\=&\, \{a, e^{i t \hat{x}} | a \in\mathcal{A}_\ell^N,\, t \in \mathbb{R}\}'' ,
\end{split}
\end{equation}
where $\A_\ell^N$ is the left-qubit algebra defined in \eqref{eq-def-An}.
Note that while the second line of \eqref{eq:AN_l2r} resembles \eqref{eq:cp_alg}, there are important differences.
Foremost, $\hat{x}$ should not be confused with $\hat{q}$.
Here $\hat{x}$ is central, analogous to the area operator in \eqref{eq:finite_alg}.
This is different from $\hat{q}$.
We will return to their relationship below.

To describe the embedding maps, we will use the embedding maps from Section \ref{sec:Araki-Woods}, which act on $\mathcal{Q}_N$ and $B(\mathcal{Q}_N)$, and which we recall here for convenience (with superscript $(1)$, as in Section~\ref{sec:Araki-Woods}):
\begin{equation}
\begin{split}
    \iota_N^{(1)} \ket{\psi}:=& \ket{\psi}\otimes \ket{\phi_{N+1}}, \\
    \gamma_N^{(1)}(a):=& a \otimes\left(\mathbf{1}_2\otimes\mathbf{1}_2\right),
\end{split}
\end{equation}
where $\ket{\phi_N}$ is the state defined in \eqref{eq:phi_N}. From here on we will be mostly interested in sequences for which the Araki--Woods embeddings define a Type III$_1$ algebra in the inductive limit.
We define embedding maps $\iota_N: \mathcal{H}_N \to \mathcal{H}_{N+1}$ and $\gamma_N: \mathcal{A}_N \to \mathcal{A}_{N+1}$,
\begin{equation}\label{eq:maps_l2r}
\begin{split}
    \iota_N \ket{\psi}:=& e^{i \hat{p} K_{(N+1)}} \left(\iota_N^{(1)} \ket{\psi}\right), \\
    \gamma_N(a):=& e^{i \hat{p} K_{(N+1)}}\gamma_N^{(1)}(a) e^{-i \hat{p} K_{(N+1)}},
\end{split}
\end{equation}
where $\hat{p}$ is conjugate to $\hat{x}$, satisfying $[\hat{x},\hat{p}] = i$, and $K_{(N+1)}$ is the modular Hamiltonian of the $(N+1)$th $\ell$ qubit in the state $\ket{\phi_{N+1}}$. Explicitly, writing $\rho_{(N+1)}=\tr_r\ket{\phi_{N+1}}\bra{\phi_{N+1}}$, we have
\begin{align}
    K_{(N+1)}=-\log\rho_{(N+1)}
    =\lambda_{N+1}Z_{(N+1)}+\log(2\cosh\lambda_{N+1})\,\mathbf{1} \, .
\end{align}
We use this normalized modular Hamiltonian so that $\tr e^{-K_{(j)}}=1$, as we will need for the trace discussion below. Here $K_{(j)}$ is a one-sided (left) modular Hamiltonian, not the full modular Hamiltonian $L$: the latter acts on both left and right qubits and generates their relative modular flow.
The $\iota_N^{(1)}$ and $\gamma_N^{(1)}$ are understood to act trivially on the $L^2(\mathbb{R})$ factor.

At this point, it is not obvious why these are the right embedding maps. In the next two subsections we will justify this at a technical level, by showing they indeed give us the inductive limit we want. We wait until Subsection \ref{sec:physical-picture} to explain the physical interpretation of these embedding maps. The one sentence explanation is that they embed each qubit operator naturally, as $a \mapsto a \otimes \mathbf{1}_{N+1}$, while embedding the area operator as $\hat{x} \mapsto \hat{x} + K_{(N+1)}$, which embodies the idea that as the physical cutoff is taken away, the area operator resolves into a sum of area operator and the modular energy of newly resolved degrees of freedom.

\subsection{The limiting Hilbert space}

Let's now understand what the embedding maps do to states. Unlike the Araki--Woods construction in Section \ref{sec:Araki-Woods}, the maps \eqref{eq:maps_l2r} do more than append an entangled qubit pair: they also translate the $x$ register by an amount depending on the state of the new left qubit. To see this, let $\ket{\chi_N}\in\mathcal{Q}_N$ denote a state of the first $N$ qubit pairs, and write
\begin{align}
    K_{(j)}\ket{b}=\kappa_b^{(j)}\ket{b},\qquad
    \ket{\phi_j}=\sum_{b=0}^1\sqrt{p_{j,b}}\ket{bb},
\end{align}
where $p_{j,0}=e^{-\lambda_j}/(2\cosh\lambda_j)$ and $p_{j,1}=e^{\lambda_j}/(2\cosh\lambda_j)$. Since $e^{i\p\kappa}\ket{x}=\ket{x-\kappa}$, the embedding of a state with a definite $x$ value takes the form
\begin{align}
    \iota_N\bigl(\ket{\chi_N}\otimes\ket{x}\bigr)
    =\sum_{b=0}^1\sqrt{p_{N+1,b}}\,
       \ket{\chi_N}\otimes\ket{bb}
       \otimes\ket{x-\kappa_b^{(N+1)}} \, .
    \label{eq:continuum-embed-x}
\end{align}
Here $\ket{x}$ is a generalized position eigenstate; the same formula applies to normalizable wavefunctions by linearity. When the two shifts differ, the new qubit pair generally becomes entangled with the $x$ register. As we add more pairs, the $x$ coordinate picks up more modular-energy-dependent shifts. 
As $N \to \infty$, $x$ becomes infinitely shifted, with infinitely large fluctuations. 
For this reason, $x$ is not a convenient quantum number with which to describe the inductive limit.

\begin{figure}[tbp]
    \centering
    \begin{tikzpicture}[>=Stealth,font=\small,scale=0.9,transform shape]
        \node[draw,rounded corners=4pt,fill=blue!5,minimum width=3.05cm,minimum height=1.35cm,align=center] (old) at (0,0)
            {$\ket{\chi_N}\otimes\ket{x}$\\old modular energy $\kappa$};
        \node[draw,rounded corners=4pt,fill=red!5,minimum width=4.15cm,minimum height=1.2cm,align=center] (zero) at (6.2,1.3)
            {new pair $\ket{00}$\\$x\mapsto x-\kappa_0^{(N+1)}$, $\kappa\mapsto\kappa+\kappa_0^{(N+1)}$};
        \node[draw,rounded corners=4pt,fill=red!5,minimum width=4.15cm,minimum height=1.2cm,align=center] (one) at (6.2,-1.3)
            {new pair $\ket{11}$\\$x\mapsto x-\kappa_1^{(N+1)}$, $\kappa\mapsto\kappa+\kappa_1^{(N+1)}$};
        \draw[->,thick] (old.east) -- node[above,sloped,font=\footnotesize] {$\sqrt{p_{N+1,0}}$} (zero.west);
        \draw[->,thick] (old.east) -- node[below,sloped,font=\footnotesize] {$\sqrt{p_{N+1,1}}$} (one.west);
        \node[draw,rounded corners=3pt,fill=blue!6,align=center,minimum width=9.6cm,inner sep=6pt] at (3.05,-2.95)
           {$q=x+\kappa=(x-\kappa_b^{(N+1)})+(\kappa+\kappa_b^{(N+1)})$ for both $b=0,1$};
    \end{tikzpicture}
    \caption{Why $q$ is a good quantum number in the continuum-area construction.
    The embedding creates two branches with different shifts in $x$, correlated with the modular energy of the new qubit.
    In either branch, the combination $q=x+K_N$ has the same eigenvalue as before the embedding.}
    \label{fig:good-q-embedding}
\end{figure}
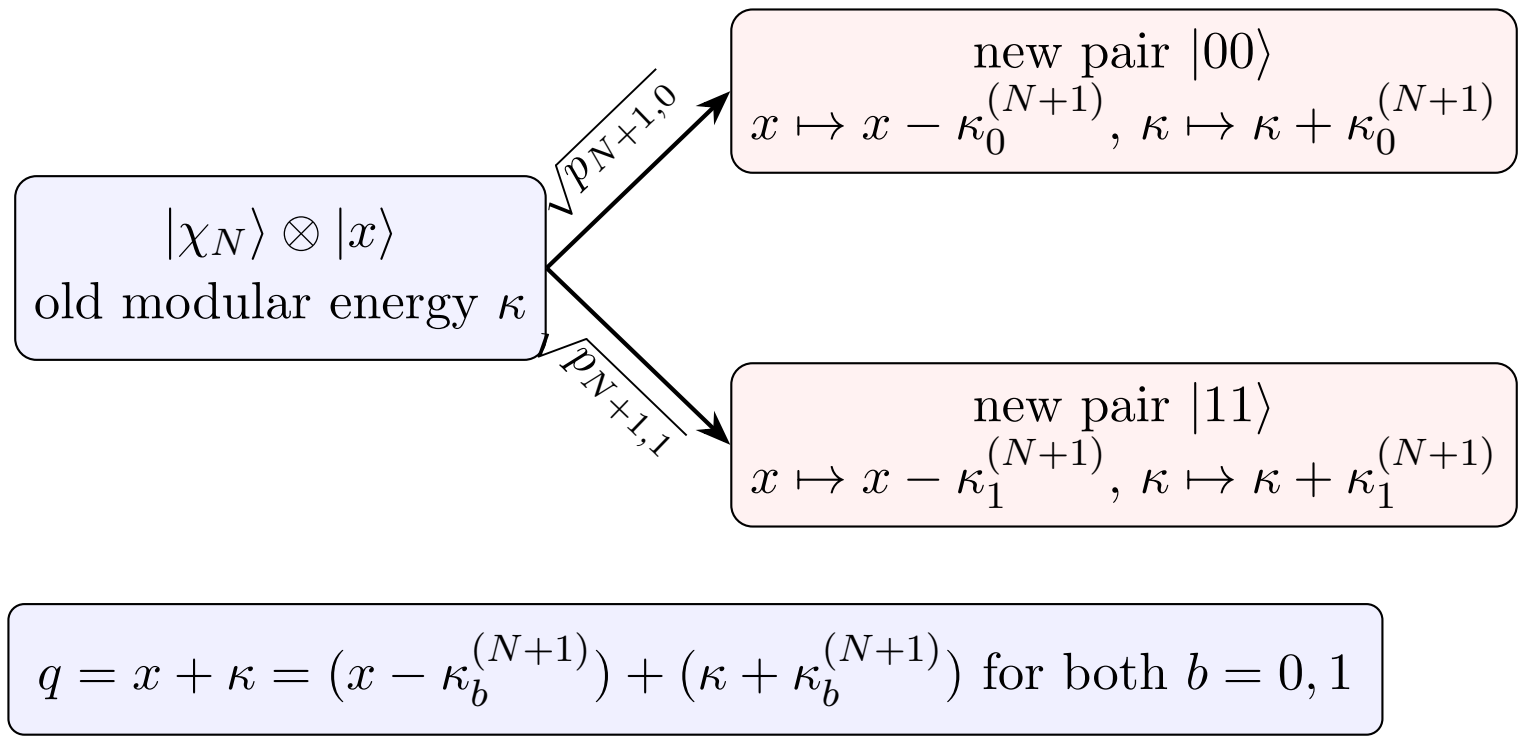

The useful observation is that there is another quantum number which \emph{is} preserved by these shifts. Define
\begin{align}
    K_N:=\sum_{j=1}^N K_{(j)},\qquad
    \q_N:=e^{i\p K_N}\hat{x}e^{-i\p K_N}\,=\,\hat{x}+K_N \, .
    \label{eq:q_def_continuum}
\end{align}
Suppose the original left qubits have modular energy $\kappa_{\{n\}}$, so that a state with area coordinate $x$ has $q=x+\kappa_{\{n\}}$. When the next qubit has modular energy $\kappa_b^{(N+1)}$, equation \eqref{eq:continuum-embed-x} shifts $x$ to $x-\kappa_b^{(N+1)}$, while the modular energy increases by $\kappa_b^{(N+1)}$. These changes cancel, leaving $q$ unchanged. Equivalently, the operator embeddings satisfy
\begin{align}
    \gamma_N(e^{it\q_N})=e^{it\q_{N+1}},\qquad t\in\R \, .
\end{align}
Here $K_N$ acts only on the left qubits; the full modular Hamiltonian $L$ will instead be obtained from the relative modular flow of the left and right qubits below. This is the precise form of the statement that $\q_N$ is preserved. Figure~\ref{fig:good-q-embedding} shows the compensating shifts in the two new-qubit branches.

This suggests using $q$ rather than $x$ to label the states. More explicitly, let $\ket{\{n\},\{n'\}}$ denote a computational-basis state of the first $N$ qubit pairs, and write $K_N\ket{\{n\}}=\kappa_{\{n\}}\ket{\{n\}}$. We introduce the notation
\begin{align}
    \ket{\{n\},\{n'\};q}_N
    :=\ket{\{n\},\{n'\}}\otimes
      \ket{x=q-\kappa_{\{n\}}} \, .
\end{align}
This is simply a change of labels: the $x$ coordinate depends on the left-qubit configuration, but $q$ does not change under the embedding. Indeed, \eqref{eq:continuum-embed-x} becomes
\begin{align}
    \iota_N\ket{\{n\},\{n'\};q}_N
    =\sum_{b=0}^1\sqrt{p_{N+1,b}}\,
      \ket{\{n\}b,\{n'\}b;q}_{N+1} \, .
    \label{eq:continuum-embed-q}
\end{align}
In these coordinates, the state embeddings have exactly the form of the ordinary Araki--Woods embeddings on the qubits, while leaving $q$ unchanged. This suggests that the limiting Hilbert space should be the Araki--Woods Hilbert space $\mathcal{H}_\Omega$ of Section \ref{sec:Araki-Woods}, tensored with $L^2(\R)_q$.

We can make this precise. Let $\jmath_N:\mathcal{Q}_N\to\mathcal{H}_\Omega$ be the natural map $\ket{\chi_N}\mapsto[\ket{\chi_N}]_1$ from the Araki--Woods construction. Define a map from our finite Hilbert spaces into $\mathcal{H}_\Omega\otimes L^2(\R)_q$ by
\begin{align}
    F_N
    :=(\jmath_N\otimes\mathbf{1})e^{-i\p K_N} \, .
    \label{eq:continuum-FN}
\end{align}
We have identified the two copies of $L^2(\R)$ when writing this formula, calling the coordinate in the target space $q$. The unitary $e^{-i\p K_N}$ implements precisely the change from $x$ to $q$: in the generalized basis above,
\begin{align}
    F_N\ket{\{n\},\{n'\};q}_N
    =[\ket{\{n\},\{n'\}}]_1\otimes\ket{q} \, .
\end{align}
Since $\jmath_N$ is isometric, $F_N$ is isometric as well. Moreover, using \eqref{eq:maps_l2r} and $K_{N+1}=K_N+K_{(N+1)}$, we find
\begin{align}
    F_{N+1}\circ\iota_N=F_N \, .
    \label{eq:continuum-FN-compatible}
\end{align}
Thus the $F_N$ define a single isometric map $F$ on equivalence classes, which extends to the completed inductive-limit Hilbert space.

\begin{theorem}\label{thm:continuum-H}
    The map $F$ is a unitary isomorphism from the inductive-limit Hilbert space $\mathcal{H}$ to $\mathcal{H}_\Omega\otimes L^2(\R)_q$. Thus, under this identification,
    \begin{align}
        \mathcal{H}=\mathcal{H}_\Omega\otimes L^2(\R)_q \, .
        \label{eq:limiting_H_continuum}
    \end{align}
\end{theorem}
\begin{proof}
    Since $F$ is isometric, it is enough to show that its image is dense. For every $N$, the image of $F_N$ is $[\mathcal{Q}_N]_1\otimes L^2(\R)_q$, because $e^{-i\p K_N}$ is unitary. The union of these spaces is dense in $\mathcal{H}_\Omega\otimes L^2(\R)_q$ by the definition of the Araki--Woods inductive limit. Hence $F$ is surjective, and therefore unitary.
\end{proof}

This result explains the usefulness of the new coordinate. The embedding maps generally entangle the original $x$ register with the qubits, but the combination $q=x+K_N$ remains well behaved.

\subsection{The limiting algebra}

Let's now use the same change of coordinates to identify the limiting algebra. Recall that at each level
\begin{align}
    \mathcal{A}_N
    =\left\{a_N,\ e^{it\hat{x}}\ \middle|\
       a_N\in\mathcal{A}_\ell^N,\ t\in\R\right\}'' \, .
\end{align}
Since $\q_N=\hat{x}+K_N$ and $K_N\in\mathcal{A}_\ell^N$, the same algebra is generated by the local left-qubit operators and $e^{it\q_N}$. In other words, we can replace $\hat{x}$ by the good coordinate $\q_N$ without changing the finite algebra.

Under the identification $F$ of Theorem \ref{thm:continuum-H}, the limiting representatives of these generators are particularly simple:
\begin{align}
    F[a_N]F^{-1}
    &=e^{-i\p K_N}\,[a_N]_1\,
      e^{i\p K_N} \, ,
      \label{eq:continuum-local-generator}\\
    F[e^{it\q_N}]F^{-1}
    &=e^{it\q} \, .
      \label{eq:continuum-q-generator}
\end{align}
Here $[a_N]_1$ is the Araki--Woods equivalence class, while $[a_N]$ on the left denotes the equivalence class of the full embedding maps. In the first line $K_N$ acts on the first $N$ left qubits. 

To recognize the first expression as a generator of the crossed-product, we need the \emph{full} modular Hamiltonian on $\mathcal{H}_\Omega$. We can define it using the finite qubit pairs. Let
\begin{align}
    L_N=\sum_{j=1}^N\lambda_j\bigl(Z_{\ell}^{(j)}-Z_r^{(j)}\bigr) \, .
\end{align}
Since $(Z_{\ell}^{(j)}-Z_r^{(j)})\ket{\phi_j}=0$, the unitaries $e^{itL_N}$ are compatible with the Araki--Woods embeddings. They therefore define a strongly continuous unitary group on $\mathcal{H}_\Omega$ by
\begin{align}
    e^{itL}[\ket{\chi_N}]_1
    =[e^{itL_N}\ket{\chi_N}]_1 \, .
    \label{eq:continuum-full-modular}
\end{align}
We denote its self-adjoint generator by $L$, the full modular Hamiltonian associated with the reference state $\ket\Omega$. For every local left-qubit operator $a_N$, its action agrees with the modular flow generated by the one-sided $K_N$:
\begin{align}
    e^{itL}[a_N]_1e^{-itL}
    =e^{itK_N}[a_N]_1e^{-itK_N} \, .
\end{align}
Here the additive identity term in $K_N=-\log(\rho_1\otimes\cdots\otimes\rho_N)$ cancels in the conjugation. Thus the first generator in \eqref{eq:continuum-local-generator} can be written as
\begin{align}
    F[a_N]F^{-1}
    =e^{-iL\p}[a_N]_1e^{iL\p} \, .
    \label{eq:continuum-dressed-generator}
\end{align}
The advantage of this expression is that it uses a well-defined operator on the limiting Hilbert space, rather than an infinite sum of left-qubit modular Hamiltonians.

\begin{figure}[tbp]
    \centering
    \begin{tikzpicture}[>=Stealth,font=\small,scale=0.92,transform shape]
        \draw[rounded corners=4pt,fill=blue!5,draw=blue!60!black] (0,1.3) rectangle (11.5,3.55);
        \node[anchor=west,text=blue!65!black,font=\small\bfseries] at (0.3,3.23) {Dressed left-qubit operator};
        \node[draw,rounded corners=3pt,fill=white] (d1) at (2.1,2.19) {$(\{m\},q)$};
        \node[draw,rounded corners=3pt,fill=white] (d2) at (8.95,2.19) {$(\{n\},q+\kappa_{\{n\}}-\kappa_{\{m\}})$};
        \draw[->,thick,blue!65!black] (d1.east)--node[above,font=\scriptsize] {$e^{-iL\hat p}[\ket{\{n\}}\bra{\{m\}}]_1e^{iL\hat p}$} (d2.west);
        \draw[rounded corners=4pt,fill=red!4,draw=red!60!black] (0,-1.55) rectangle (11.5,0.75);
        \node[anchor=west,text=red!60!black,font=\small\bfseries] at (0.3,0.42) {Function of the $q$-coordinate};
        \node[draw,rounded corners=3pt,fill=white] (p1) at (2.1,-0.5) {$(\{n\},q)$};
        \node[draw,rounded corners=3pt,fill=white] (p2) at (8.9,-0.5) {$e^{itq}(\{n\},q)$};
        \draw[->,thick,red!65!black] (p1.east)--node[above,font=\footnotesize] {$e^{it\hat q}$} (p2.west);
        \node[font=\footnotesize,align=center] at (5.8,-2.05)
            {Together, these two families generate $\mathcal A_\rtimes$.};
    \end{tikzpicture}
    \caption{The two kinds of crossed-product generators, and how they act on the quantum numbers $(\{m\},q)$.
    A dressed left-qubit operator can change both the qubit label
    and the $q$-coordinate by their modular-energy difference. By contrast, $e^{it\hat q}$
    multiplies each $q$-sector by a phase without shifting its coordinate.}
    \label{fig:crossed-generators}
\end{figure}
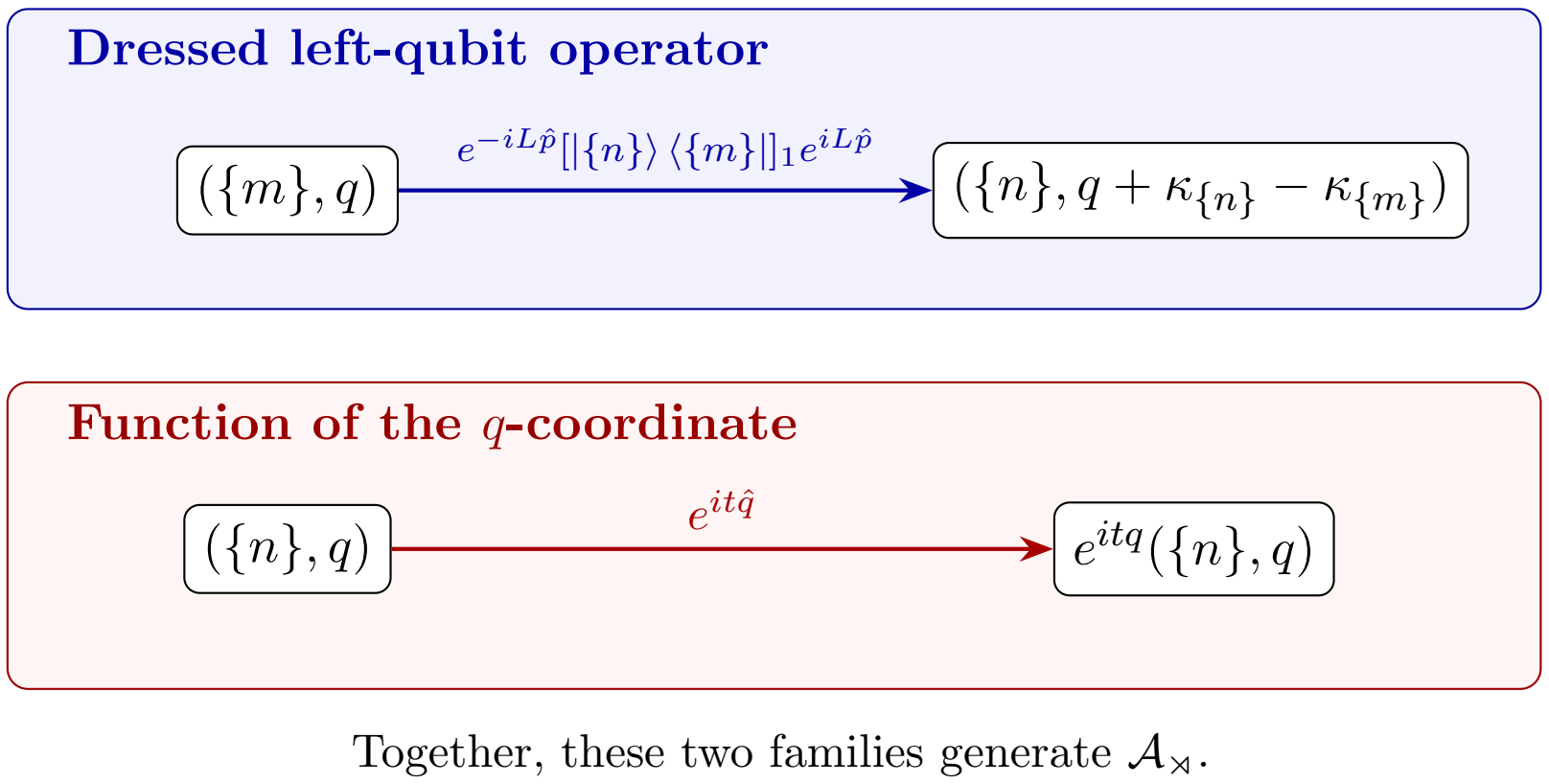

Recall that the Araki--Woods algebra is $\mathcal{A}_\ell=\big(\bigcup_{N\geq1}[\mathcal{A}_\ell^N]_1\big)''$. On $\mathcal{H}_\Omega\otimes L^2(\R)_q$, the corresponding crossed-product algebra is \cite{takesakiDualityCrossedProducts1973}
\begin{align}
    \mathcal{A}_\rtimes
    =\left\{
        e^{-iL\p}a e^{iL\p},\ e^{it\q}
        \ \middle|\ a\in\mathcal{A}_\ell,\ t\in\R
      \right\}'' \, .
\end{align}
Figure~\ref{fig:crossed-generators} illustrates these two kinds of generators: modularly dressed local operators and functions of the $q$-coordinate.

We can now identify the inductive-limit algebra directly.

\begin{theorem}\label{thm:continuum-A}
    Under the identification of Theorem \ref{thm:continuum-H}, the inductive-limit algebra is the crossed-product algebra of $\mathcal{A}_\ell$:
    \begin{align}
        \mathcal{A}=\mathcal{A}_\rtimes \, .
        \label{eq:continuum_alg_second_draft}
    \end{align}
\end{theorem}
\begin{proof}
    Each finite algebra $\mathcal{A}_N$ is generated by its local left-qubit operators $a_N$ and the operators $e^{it\q_N}$. By \eqref{eq:continuum-q-generator} and \eqref{eq:continuum-dressed-generator}, their limiting representatives are $e^{it\q}$ and $e^{-iL\p}[a_N]_1e^{iL\p}$. Both belong to $\mathcal{A}_\rtimes$. Moreover, the representation of each $\mathcal{A}_N$ on the limiting Hilbert space is normal: writing $\mathcal{H}_\Omega\cong[\mathcal{Q}_N]_1\otimes\mathcal{H}_\Omega^{(>N)}$, where the second factor carries the Araki--Woods tail, the map $a\mapsto F[a]F^{-1}$ on $\mathcal{A}_N$ is $a\mapsto W_N(a\otimes\mathbf{1})W_N^\dagger$ with $W_N=e^{-i\p K_N}$, an amplification followed by a unitary conjugation. It therefore maps the von Neumann algebra generated by a set of operators into the von Neumann algebra generated by their images, so $\mathcal{A}\subseteq\mathcal{A}_\rtimes$.

    Conversely, $e^{it\q}$ is the representative of $e^{it\q_N}$ for any $N$, and every dressed local left-qubit operator is the representative of some $a_N\in\mathcal{A}_\ell^N$. Since the local left-qubit algebras generate $\mathcal{A}_\ell$ as a von Neumann algebra, these operators generate all of $\mathcal{A}_\rtimes$. Thus $\mathcal{A}_\rtimes\subseteq\mathcal{A}$, proving the equality.
\end{proof}

\subsection{The center}\label{sec:continuous_area_center}
Each of the algebras $\mathcal{A}_N$ has a non-trivial center, given by bounded functions $f(\hat{x})$.
In contrast, when the Araki--Woods algebra $\mathcal{A}_\ell$ is Type III$_1$, the limiting algebra $\mathcal{A}$ is a Type II$_\infty$ factor, and has no non-trivial center.
We can now see how this happens.

\begin{figure}[H]
    \centering
    \begin{tikzpicture}[>=Stealth,font=\small,scale=0.92,transform shape]
        \draw[thick,rounded corners=4pt,fill=blue!4] (0,0) rectangle (3.1,3.0);
        \node[font=\bfseries] at (1.55,2.65) {$\mathcal A_N$};
        \node[draw,rounded corners=3pt,fill=white,align=center] (cn) at (1.55,1.34) {$c_N=e^{it\hat x}$\\$c_N\in\mathcal Z(\mathcal A_N)$};
        \draw[->,thick] (3.25,1.51)--node[above,font=\footnotesize] {$\gamma_N$}(4.5,1.51);
        \draw[thick,rounded corners=4pt,fill=red!3] (4.7,0) rectangle (12.8,3.0);
        \node[font=\bfseries] at (8.8,2.65) {$\mathcal A_{N+1}$};
        \draw[rounded corners=4pt,draw=blue!65!black,fill=blue!5] (5.05,0.47) rectangle (9.15,2.34);
        \node[font=\footnotesize,blue!65!black] at (7.1,2.03) {$\gamma_N(\mathcal A_N)$};
        \node[draw,rounded corners=3pt,fill=white,align=center] (embedded) at (7.1,1.1)
             {$\gamma_N(c_N)$\\$=e^{it(\hat x+K_{(N+1)})}$};
        \node[draw,rounded corners=3pt,fill=white,align=center] (newb) at (11.05,1.48)
             {new left operator\\$b=\ket0\!\bra1$};
        \draw[red!70!black,thick,dashed] (9.17,1.1)--(9.60,1.1);
        \node[red!70!black,font=\scriptsize,align=center] at (11.05,0.48)
             {$[\gamma_N(c_N),b]\neq0$\\for generic $t$};
    \end{tikzpicture}
    \caption{How finite-level central elements lose centrality.
    The image of $c_N=e^{it\hat x}$ still commutes with all elements of
    $\gamma_N(\mathcal A_N)$, but need not commute with operators acting on the newly introduced left qubit.
    The limit can therefore be a factor even though every finite algebra has a nontrivial center.}
    \label{fig:center-embedding}
\end{figure}
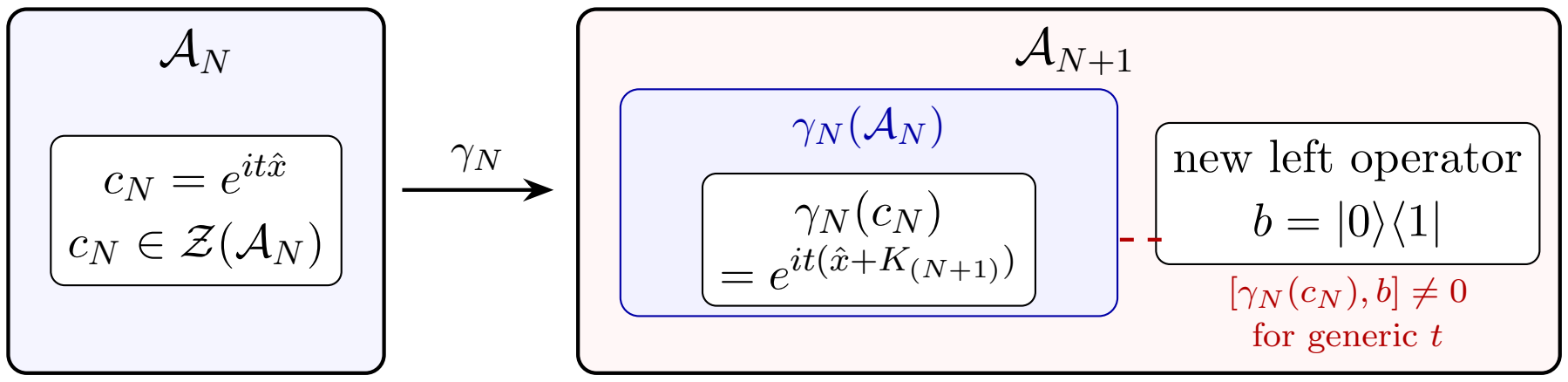

Consider a central operator $f(\hat{x})$ at some finite $N$. When pushed to $N+1$, it becomes
\begin{align}
    \gamma_N(f(\hat{x}))=f(\hat{x}+K_{(N+1)})\, .
\end{align}
This operator is still central in the embedded subalgebra $\gamma_N(\mathcal{A}_N)$, as it must be, but it need not commute with the additional operators in $\mathcal{A}_{N+1}$.
For example, let $b=\ket{0}\bra{1}$ act on the newly added left qubit. Writing $K_{(N+1)}\ket{b'}=\kappa_{b'}^{(N+1)}\ket{b'}$, we find
\begin{align}
    \bigl[\gamma_N(e^{it\hat{x}}),b\bigr]
    =e^{it\hat{x}}
      \bigl(e^{it\kappa_0^{(N+1)}}-e^{it\kappa_1^{(N+1)}}\bigr)b\, ,
\end{align}
which is nonzero for generic $t$ whenever $\lambda_{N+1}\ne0$. Figure~\ref{fig:center-embedding} summarizes the distinction between centrality in the embedded subalgebra and in the full enlarged algebra.

\FloatBarrier

Thus, although bounded functions of the finite-level area coordinate define operators in the inductive limit, their images are generally no longer central. There is no single cutoff-independent operator $\hat{x}$; it is the combination $\hat{q}_N=\hat{x}+K_N$ that is compatible with the embeddings.

\subsection{The physical picture}
\label{sec:physical-picture}

In semiclassical gravity we can ascribe to subregions a crossed-product algebra \eqref{eq:cp_alg}, where $\hat{q}$ can be given a physical interpretation \cite{Witten:2021unn, Chandrasekaran:2022cip, Chandrasekaran:2022eqq, Jensen:2023yxy}.
Consider the left exterior of a large two-sided AdS black hole of area $A$, dual to two CFTs with Hamiltonians $H_L$ and $H_R$, entangled in the thermofield double state at inverse temperature $\beta$.
The JLMS formula \cite{Jafferis:2015del} gives, in the semiclassical description,
\begin{align}\label{eq:JLMS}
    \beta H_L^\prime+\braket{S}=&\frac{A}{4G}+K_L,\\
    \beta H_R^\prime+\braket{S}=&\frac{A}{4G}+K_R,
\end{align}
where $H_L^\prime=H_L-\braket{H_L}$ and $K_L$ is the bulk modular Hamiltonian associated to the left exterior (and similarly for $R$).
We can therefore identify
\begin{align}\label{eq:qOperator}
    \hat{q}=\beta H_L^\prime
    =\beta H_R^\prime+K_L-K_R
    =\frac{A}{4G}+K_L-\braket{S}\, .
\end{align}
This is the $\hat{q}$ that appears in the crossed-product algebra \eqref{eq:cp_alg} for the left exterior.

Comparing \eqref{eq:qOperator} to the finite-level definition \eqref{eq:q_def_continuum}, and matching $K_L$ with the modular Hamiltonian $K_N$ of the left qubits, suggests the interpretation
\begin{align}
    \hat{x}\ \longleftrightarrow\ \frac{A}{4G}-\braket{S}\, .
\end{align}
Thus $x$ is a background-subtracted, regulator-dependent area-like coordinate. At a fixed cutoff, the subtraction is a constant, but it should not be treated as the same constant when the cutoff changes.

There are two related sources of large contributions in \eqref{eq:qOperator}. In the semiclassical limit, $A/4G$ contains a large background contribution, removed by the reference entropy $\braket{S}$ in the combination displayed above. In addition, the splitting between the geometric term and the bulk modular Hamiltonian is sensitive to the UV regulator. In gravity, the corresponding UV dependence must be treated together with the renormalization of the geometric term. 
This interplay between a cutoff-dependent geometric contribution and matter entanglement is familiar from the Susskind--Uglum picture of black hole entropy \cite{SusskindUglum:1994}; our model implements an analogous redistribution algebraically. Our toy model captures the simpler algebraic statement that the combined quantity $q$, rather than $x$ or the modular energy separately, is preserved as the regulator is removed.

This suggests a physical interpretation of the embedding maps \eqref{eq:maps_l2r}. Think of $N\to N+1$ as reducing a UV cutoff $\delta_N$, so that an additional qubit pair represents newly resolved matter degrees of freedom, which have appeared as the lattice scale shrank. 
The embedding maps satisfy
\begin{align}
    \iota_N(\hat{x}\ket{\psi_N})
    =(\hat{x}+K_{(N+1)})\iota_N\ket{\psi_N}\, .
    \label{eq:x-embedding-physical}
\end{align}
Let $\braket{\hat{x}}_N$ denote the expectation value in a normalized state $\ket{\psi_N}$, and $\braket{\hat{x}}_{N+1}$ the expectation value in $\iota_N\ket{\psi_N}$. Since the added qubit pair begins in the state $\ket{\phi_{N+1}}$, we find
\begin{align}
    \braket{\hat{x}}_{N+1}
    &=\braket{\hat{x}}_N
      -\braket{\phi_{N+1}|K_{(N+1)}|\phi_{N+1}}\\
    &=\braket{\hat{x}}_N-S(\rho_{(N+1)})\, .
    \label{eq:x-entropy-shift}
\end{align}
Here we used $K_{(N+1)}=-\log\rho_{(N+1)}$, so that its expectation value is the entropy of the new left-qubit state. For states with finite second moments, the same calculation gives
\begin{align}
    \operatorname{Var}_{N+1}(\hat{x})
    =\operatorname{Var}_N(\hat{x})
     +\operatorname{Var}_{\phi_{N+1}}(K_{(N+1)})\, .
\end{align}
Thus $x$ acquires a negative shift and additional fluctuations as more modes are resolved, while $q=x+K_N$ remains unchanged.

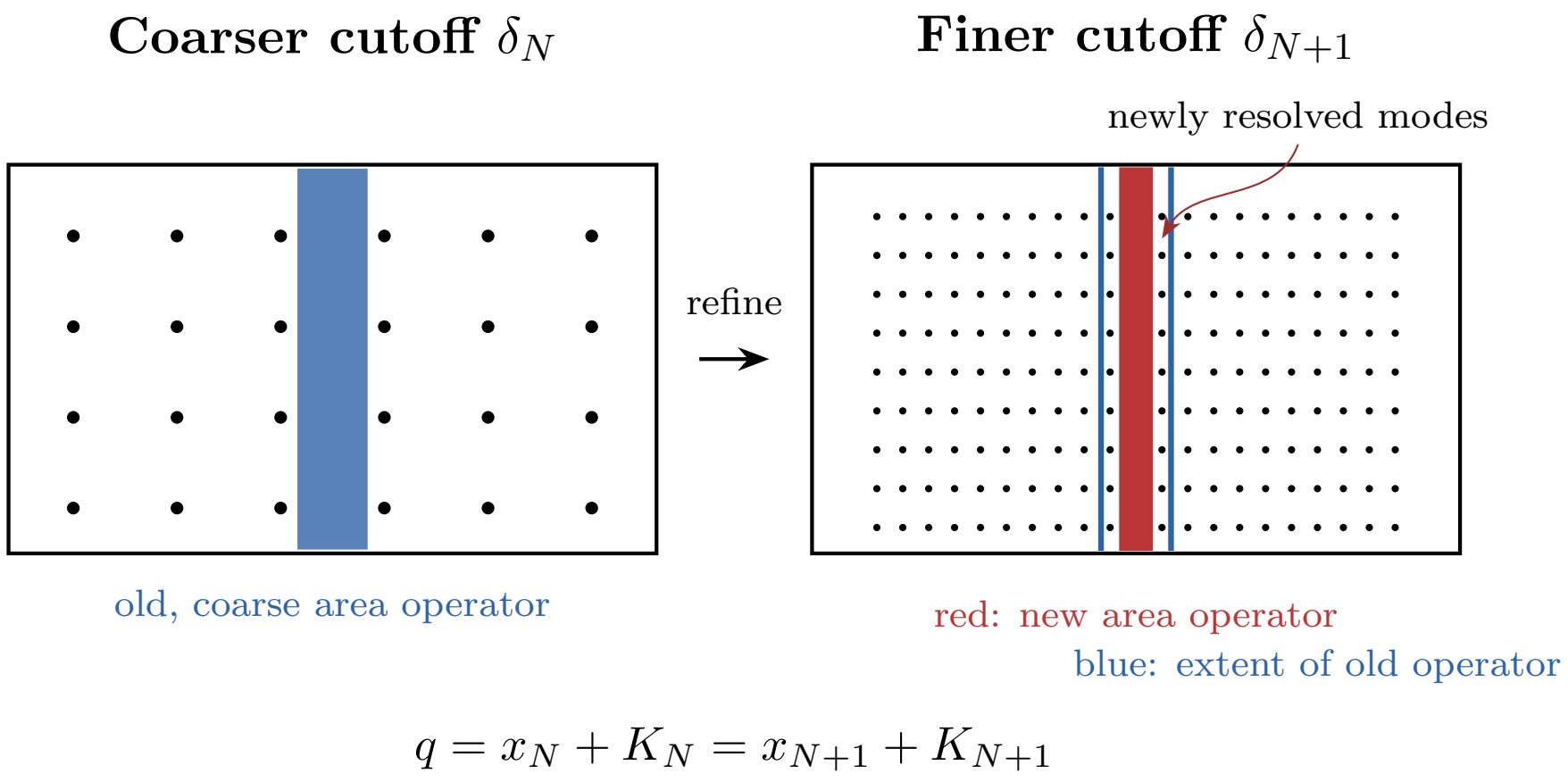
\begin{figure}[H]
    \centering
    \begin{tikzpicture}[x=0.96cm,y=0.96cm,>=Stealth,font=\small]
    \definecolor{coarsearea}{RGB}{45,99,169}
    \definecolor{finearea}{RGB}{187,53,52}

    \node[font=\small\bfseries] at (2.5,4.12) {Coarser cutoff $\delta_N$};
    \node[font=\small\bfseries] at (8.7,4.12) {Finer cutoff $\delta_{N+1}$};

    \draw[line width=5.2mm,coarsearea!80] (2.5,0.18)--(2.5,3.12);

    \draw[thick] (0,0.15) rectangle (5,3.15);
    \foreach \x in {0.5,1.3,2.1,2.9,3.7,4.5}{
        \foreach \y in {0.5,1.2,1.9,2.6}{\fill (\x,\y) circle (0.049);}
    }

    \draw[thick] (6.2,0.15) rectangle (11.2,3.15);
    \foreach \x in {6.7,6.9,...,10.7}{
        \foreach \y in {0.35,0.65,...,2.75}{\fill (\x,\y) circle (0.028);}
    }

    \draw[coarsearea,very thick] (8.43,0.17)--(8.43,3.13);
    \draw[coarsearea,very thick] (8.97,0.17)--(8.97,3.13);
    \draw[finearea,line width=2.5mm] (8.7,0.17)--(8.7,3.13);

    \draw[->,thick] (5.33,1.65)--(5.87,1.65);
    \node[font=\scriptsize,align=center] at (5.60,2.10) {refine};

    \node[text=coarsearea,font=\scriptsize,align=center] at (2.5,-0.26)
        {old, coarse area operator};
    \node[text=finearea,font=\scriptsize,align=center] at (8.7,-0.34)
        {red: new area operator};

    \node[font=\scriptsize,align=center,fill=white,inner sep=1.8pt] (modes)
        at (9.95,3.51) {newly resolved modes};
    \draw[->,finearea!85!black,thin] (modes.south) to[out=-110,in=60] (8.90,2.58);

    \node[text=coarsearea,font=\scriptsize] at (10.1,-0.72)
        {blue: extent of old operator};

    \node[font=\footnotesize] at (5.6,-1.36)
        {$q=x_N+K_N=x_{N+1}+K_{N+1}$};
\end{tikzpicture}
    \caption{Schematic physical interpretation of the change of UV cutoff.
    At the coarse cutoff (left), the blue strip represents the regulated area operator.
    At the finer cutoff (right), the thinner red line is the new area operator; the two blue lines
    mark the extent of the old one. The new lattice sites between the red line and the blue lines
    represent modes whose modular-energy contribution was included in the coarse area term,
    but is now resolved explicitly. Their contribution is transferred to the modular Hamiltonian,
    so the combined quantity $q=x_N+K_N$ is preserved. The spatial widths are schematic.}
    \label{fig:cutoff-shift}
\end{figure}

In gravitational terms, the new modular-energy contribution is attributed to degrees of freedom that were not resolved at the coarser cutoff. The regulated area-like term must change accordingly, so that the combined generator $\hat{q}$ continues to describe the same observable. 
Said differently: What's happening is at level $N$, the area-like operator is defined to include the modular-energy contribution of the short-distance modes that appear explicitly at $N+1$.
Figure~\ref{fig:cutoff-shift} illustrates this interpretation.

\FloatBarrier

The picture is consistent with the familiar idea that the separation of geometric and matter contributions depends on the UV regulator, while the properly combined gravitational quantity remains well defined \cite{Faulkner:2013ana,Soni:2023approx}. It is in this sense that the non-trivial embedding maps can be viewed as a model of removing the cutoff.

\subsection{The trace}
\label{sec:continuum-trace}

There is one more feature of this inductive limit worth understanding.
Each finite algebra $\mathcal A_N$ has infinitely many inequivalent traces,
whereas the limiting algebra $\mathcal A=\mathcal A_\rtimes$ is a Type
$\mathrm{II}_\infty$ factor and therefore has a unique faithful normal
semifinite trace, up to an overall positive constant.
Which of the finite traces becomes the trace on the limit?
We will see that the embedding maps pick out a particular answer:
among traces defined by the same weight at every level, only one is
independent of $N$, up to normalization.

We use the term \emph{trace} for a map
$\tau:\mathcal M_+\to[0,\infty]$ on the positive elements of a von
Neumann algebra, satisfying:
\begin{align*}
    &\text{Additivity: \(\tau(a+b)=\tau(a)+\tau(b)\) for positive \(a,b\),}
    \\& \text{Positive homogeneity: \(\tau(ca)=c\tau(a)\) for \(c\geq0\),}
    \\& \text{Cyclicity: $\tau(b^*b)=\tau(bb^*)$ for every $b$.}
\end{align*}
Such a trace is \emph{faithful} if $\tau(a)=0$ for a positive $a$ implies
$a=0$, and \emph{normal} if it preserves increasing suprema of positive
operators. It is \emph{semifinite} if every nonzero positive $a$
dominates some nonzero positive $b\leq a$ with $\tau(b)<\infty$. Equivalently, it's semifinite if the set of finite trace operators is ultraweakly dense.
Thus a faithful normal semifinite trace behaves like an ordinary matrix
trace where finite values are available, but it may assign infinite
trace to some positive operators, including the identity in a Type
$\mathrm{II}_\infty$ factor \cite{Sorce:2023fdx}.

\paragraph{Traces at finite $N$.}
Recall that
\begin{align}
    \mathcal A_N
    &=\mathcal A_\ell^N\,\bar\otimes\,L^\infty(\R)_x
      \cong L^\infty\bigl(\R,B(\mathcal Q_{\ell,N})\bigr),
\end{align}
where $\mathcal Q_{\ell,N}=\bigotimes_{j=1}^N\mathcal Q_\ell^{(j)}$,
and the right qubits are understood to carry the identity.
Thus an element $\hat a\in\mathcal A_N$ can be regarded as an
essentially bounded measurable family of matrices $a(x)$ acting on the
$N$ left qubits. The center consists of multiplication operators
$f(\hat x)$.
\begin{proposition}[Finite-level traces]
\label{prop:finite-traces-continuum}
Every faithful normal semifinite trace on $\mathcal A_N$ has the form
\begin{align}
    \tau_N^f(\hat a)
    :=\int_{\R}dx\,f(x)\,
      \operatorname{Tr}_{\mathcal Q_{\ell,N}}a(x),
    \qquad \hat a\in(\mathcal A_N)_+,
    \label{eq:finite-trace-general}
\end{align}
for a measurable weight $f$ with $0<f(x)<\infty$ almost everywhere, and $\operatorname{Tr}_{\mathcal Q_{\ell,N}}$ denotes the standard matrix trace over ${\mathcal Q_{\ell,N}}$. 
Conversely, each such weight defines a faithful normal semifinite trace.
The integral is allowed to be infinite for some positive operators.
\end{proposition}
\begin{proof}
At a fixed $x$, the only trace on the full matrix algebra
$B(\mathcal Q_{\ell,N})$ is a multiple of the ordinary matrix trace.
Since the center of $\mathcal A_N$ is $L^\infty(\R)_x$, a normal trace
allows this multiple to depend measurably on $x$. Normality means that
the resulting central measure has a density $f(x)$ with respect to
Lebesgue measure. Faithfulness and semifiniteness give
$0<f(x)<\infty$ almost everywhere. Conversely, the displayed
integral has all the stated properties, since $f(\hat x)$ is central. See also \cite{takesakiTheoryOperatorAlgebras1979} for the general direct-integral framework.
\end{proof}

In particular, different choices of $f$ give different finite-level
traces. We now ask for one \emph{fixed} weight $f$, used at every $N$,
to be compatible with the embeddings. 
(This is a natural restriction but one that means we are not considering the most general families of traces. In principle we could define a family of traces $\tau_N$ each using some $f_N$ that depends on $N$. We expect that the same qualitative conclusions would hold, and we leave that possibility for future exploration.)
More precisely, we require
\begin{align}
    \tau_{N+1}^f\bigl(\gamma_N(\hat a)\bigr)
    =\tau_N^f(\hat a),
    \qquad \hat a\in(\mathcal A_N)_+,
    \label{eq:trace-compatibility}
\end{align}
with equality understood also when both sides are infinite.
This is important for $\tau^f$ to define a trace in the inductive limit, because the two operators in this equation are representatives of the same operator $[\hat{a}]$. 
In terms of the matrix-valued function $a(x)$, a single embedding gives
\begin{align}
    \tau_{N+1}^f\bigl(\gamma_N(\hat a)\bigr)
    =\int_{\R}dx\,
      \bigl[f(x-\kappa_0^{(N+1)})
           +f(x-\kappa_1^{(N+1)})\bigr]
      \operatorname{Tr}_{\mathcal Q_{\ell,N}}a(x).
    \label{eq:trace-weight-recursion}
\end{align}
Thus compatibility is equivalent to the functional equation
$f(x)=f(x-\kappa_0^{(N+1)})+f(x-\kappa_1^{(N+1)})$
almost everywhere, for every $N$.

\begin{proposition}[$N$-independence of the exponential trace]
\label{prop:N-indep_tr}
The traces
\begin{align}
    \tau_N(\hat a)
    :=\int_{\R}dx\,e^x\,
       \operatorname{Tr}_{\mathcal Q_{\ell,N}}a(x),
    \label{eq:finite-trace-exponential}
\end{align}
are compatible with all the embeddings. Thus, for $M>N$ and
$\hat a\in(\mathcal A_N)_+$,
\begin{align}
    \tau_M\bigl(\gamma_{NM}(\hat a)\bigr)
    =\tau_N(\hat a).
    \label{eq:trace-equiv-N}
\end{align}
\end{proposition}
\begin{proof}
Write $K_{(N+1)}=-\log\rho_{(N+1)}$, and let its eigenvalues on
the newly added left qubit be $\kappa_b^{(N+1)}$, $b=0,1$.
The operator embedding is conjugation by
$U=e^{i\hat pK_{(N+1)}}$ after appending the identity on the new
qubit pair. Since $U^\dagger\hat x U=\hat x-K_{(N+1)}$, the fiberwise
trace gives
\begin{align}
    \tau_{N+1}\bigl(\gamma_N(\hat a)\bigr)
    &=\sum_{b=0}^1\int_{\R}dx\,
         e^{x-\kappa_b^{(N+1)}}
         \operatorname{Tr}_{\mathcal Q_{\ell,N}}a(x)\\
    &=\left(\sum_{b=0}^1e^{-\kappa_b^{(N+1)}}\right)
         \tau_N(\hat a)\\
    &=\operatorname{Tr}\bigl(e^{-K_{(N+1)}}\bigr)
         \tau_N(\hat a)
     =\tau_N(\hat a).
\end{align}
In the last step we used $e^{-K_{(N+1)}}=\rho_{(N+1)}$ and
$\operatorname{Tr}\rho_{(N+1)}=1$.
Iteration proves the claim for any $M>N$.
\end{proof}

This is already suggestive. The modular energy added at each step
shifts $x$, while the normalization of the new density matrix makes
the exponential weight insensitive to that shift. The following
proposition shows that, among weights of the same form at every level, this choice is rigid.

\begin{proposition}[Uniqueness of the compatible weight]
\label{prop:unique-compatible-trace}
Suppose the Araki--Woods algebra $\mathcal A_\ell$ defined by the
sequence $\{\rho_j\}$ is a Type $\mathrm{III}_1$ factor.
Let $f:\R\to(0,\infty)$ be measurable and locally integrable.
If the family $\{\tau_N^f\}$ in \eqref{eq:finite-trace-general}
satisfies \eqref{eq:trace-compatibility} for every $N$, then
\begin{align}
    f(x)=Ce^x
    \qquad\text{for almost every }x,
    \label{eq:unique-trace-weight}
\end{align}
for some $C>0$. Conversely, every such weight gives a compatible
family.
\end{proposition}

\begin{proof}
Fix $N$. For a normalized vector $\ket\psi$ of the first $N$ left
qubits and a bounded measurable set $B\subset\R$, take
$\hat a=\ket\psi\bra\psi\otimes\Pi_B$, with the right-qubit identity
implicit. Applying the embedding from $N$ to $N+k$ and using
\eqref{eq:trace-compatibility}, we obtain
\begin{align}
    \int_B f(x)\,dx
    =\sum_{J=1}^{2^k}\int_B f(x-E_J^{(N,k)})\,dx,
\end{align}
where $E_J^{(N,k)}$ are the eigenvalues, counted with multiplicity, of
\begin{align}
    K_{\mathrm{tail}}^{(N,k)}
    :=\sum_{j=N+1}^{N+k}K_{(j)}.
\end{align}
Since $B$ is arbitrary and $f$ is locally integrable, this implies
\begin{align}
    f(x)=\sum_{J=1}^{2^k}f(x-E_J^{(N,k)})
    \quad\text{almost everywhere}.
    \label{eq:f-consistency}
\end{align}
Set $g(x):=e^{-x}f(x)$. Equation \eqref{eq:f-consistency}
becomes
\begin{align}
    g(x)=\sum_{J=1}^{2^k}e^{-E_J^{(N,k)}}
                       g(x-E_J^{(N,k)}).
    \label{eq:g-consistency}
\end{align}
The coefficients are probabilities, since
\begin{align}
    \sum_{J=1}^{2^k}e^{-E_J^{(N,k)}}
    =\operatorname{Tr}\bigl(e^{-K_{\mathrm{tail}}^{(N,k)}}\bigr)
    =\prod_{j=N+1}^{N+k}\operatorname{Tr}\rho_j=1.
\end{align}
Hence we can define a probability measure
\begin{align}
d\mu_{N,k}(y)
=\sum_{J=1}^{2^k} e^{-E_J^{(N,k)}}
\delta\bigl(y-E_J^{(N,k)}\bigr)\,dy.
\end{align}
Using the notation
\begin{align}
(\mu*g)(x):=\int_{\mathbb R}g(x-y)\,d\mu(y),
\end{align}
we can write \eqref{eq:g-consistency} as
$g=\mu_{N,k}*g$ for every $k$.

We need one fact about these tail energies: the additive subgroup
\begin{align}
    \Gamma_N:=
    \left\langle
        E_J^{(N,k)}
        \;\middle|\;
        k\geq1,\ 1\leq J\leq 2^k
    \right\rangle_{\mathbb Z},
\end{align}
that they generate is dense in $\R$. 
(Here $\langle\cdots\rangle_{\mathbb Z}$ denotes the set of all finite integer linear combinations of the listed energies.)
To see this, suppose otherwise.
Every proper closed additive subgroup of $\R$ has a nonzero
annihilating frequency $t$, so we could choose $t\ne0$ with
\begin{align}
    e^{itE_J^{(N,k)}}=1
    \qquad\text{for all }k,J.
\end{align}
Comparing energies that differ only in the $j$th qubit gives
$e^{2it\lambda_j}=1$ for every $j>N$.
Hence the modular automorphism at time $t$ is the identity on all
left-qubit algebras beyond $N$, and on the first $N$ qubits it is
implemented by the unitary $\bigotimes_{j=1}^N\rho_j^{it}$.
It would therefore be inner on the entire Araki--Woods factor.
But the modular automorphism group of a Type $\mathrm{III}_1$
factor has no nonzero inner time \cite{takesakiTheoryOperatorAlgebras2003}. This contradiction proves that
$\overline{\Gamma_N}=\R$.

Now consider the probability measure
\begin{align}
    \mu_N:=\sum_{k=1}^\infty 2^{-k}\mu_{N,k}.
\end{align}
Equation \eqref{eq:g-consistency} gives $g=\mu_N*g$.
The subgroup generated by $\operatorname{supp}\mu_N$ is dense in
$\R$, by the preceding paragraph.

Since $g$ is nonnegative and locally integrable, $g(x)\,dx$
defines a positive Radon measure satisfying the convolution
equation $g=\mu_N*g$. The positive Choquet--Deny theorem
\cite{Deny1960}, together with the density of the subgroup
generated by $\operatorname{supp}\mu_N$, implies that $g$ is
a positive mixture of exponentials $e^{sx}$ satisfying
\begin{align}
    \int_{\R}e^{-sy}\,d\mu_N(y)=1.
    \label{eq:deny-condition}
\end{align}
Because $K_{(j)}=-\log\rho_j$ has strictly positive eigenvalues,
$\mu_N((0,\infty))=1$. The integral in
\eqref{eq:deny-condition} is strictly less than one for $s>0$,
strictly greater than one (or infinite) for $s<0$, and equals one
for $s=0$. Therefore the only possible exponential is the constant
function. We conclude that
\begin{align}
    g(x)=C\quad\text{almost everywhere},
    \qquad
    f(x)=Ce^x\quad\text{almost everywhere}.
\end{align}
The converse is Proposition \ref{prop:N-indep_tr}.
\end{proof}

\paragraph{The trace in the limit.}
We can now see directly why $N$-independence is the right condition.
The inductive-limit algebra contains operators $[\hat a_N]$,
where $\hat a_N$ and $\gamma_{NM}(\hat a_N)$ represent the same
operator for every $M>N$. We would like to define a trace on these
equivalence classes by
\begin{align}
    \tau([\hat a_N])
    :=\tau_N(\hat a_N),
    \qquad \hat a_N\in(\mathcal A_N)_+.
    \label{eq:trace-on-representatives}
\end{align}
Proposition \ref{prop:N-indep_tr} says exactly that this assignment
is independent of the representative: replacing $\hat a_N$ by its
image at any later level does not change the answer.

The finite representatives form a $*$-algebra $\bigcup_{N\geq1}[\mathcal A_N]$, with
\begin{align}
    \mathcal A=\left(\bigcup_{N\geq1}[\mathcal A_N]\right)^{\prime\prime},
\end{align}
so \eqref{eq:trace-on-representatives} defines a trace on the positive
part of a weak-operator dense subalgebra of $\mathcal A$. The natural
next step is to extend it to the entire limiting algebra. There is
one subtlety: because a semifinite trace can take infinite values,
weak-operator density alone does not guarantee a normal extension by
continuity. In our construction, however, we can prove the extension
exists by identifying \eqref{eq:trace-on-representatives} with the
restriction of the canonical trace on the crossed-product.

Let $\ket{\Phi_N}:=\bigotimes_{j=1}^N\ket{\phi_j}$, and introduce
the unnormalized maximally entangled vector
$\ket{M_N}:=\sum_{\{n\}}\ket{\{n\}}_\ell\ket{\{n\}}_r$.
By the normalization of $K_N$,
\begin{align}
    \ket{\Phi_N}=e^{-K_N/2}\ket{M_N}.
\end{align}
We also use the formal zero-momentum vector
$\ket{0}_p=\int_{\R}dx\,\ket{x}$.
As usual, expressions involving this generalized vector are
understood through the corresponding integrals, initially for
positive operators with suitable compact support.

\begin{proposition}[A finite-level form of the crossed-product trace]
\label{prop:trace_equiv}
For every positive $\hat a\in\mathcal A_N$, the finite trace
\eqref{eq:finite-trace-exponential} admits the expression
\begin{align}
    \tau_N(\hat a)
    &=\bra{\Phi_N}\bra{0}_p
      e^{\hat q_N/2}\hat a\,e^{\hat q_N/2}
      \ket{0}_p\ket{\Phi_N},
    \qquad \hat q_N=\hat x+K_N.
    \label{eq:trace_equiv}
\end{align}
The equality is one of positive weights, so either side may be
infinite.
\end{proposition}
\begin{proof}
Since $\hat x$ and $K_N$ commute, we have formally
\begin{align}
    e^{\hat q_N/2}
      \bigl(\ket{\Phi_N}\otimes\ket{0}_p\bigr)
    &=e^{\hat x/2}
      \bigl(e^{K_N/2}\ket{\Phi_N}\bigr)
         \otimes\ket{0}_p\\
    &=\ket{M_N}\otimes e^{\hat x/2}\ket{0}_p.
\end{align}
Every $\hat a\in\mathcal A_N$ acts fiberwise in $x$, and
$\bra{M_N}a(x)\ket{M_N}
  =\operatorname{Tr}_{\mathcal Q_{\ell,N}}a(x)$.
Substituting this identity into the right-hand side of
\eqref{eq:trace_equiv} gives
\begin{align}
    \int_{\R}dx\,e^x\,
       \operatorname{Tr}_{\mathcal Q_{\ell,N}}a(x)
    =\tau_N(\hat a),
\end{align}
as required. The calculation can be read first for bounded
$x$-support and then extended to positive operators by monotone
convergence.
\end{proof}

Under the unitary $F$ of Theorem \ref{thm:continuum-H}, the
reference vector $\ket{\Phi_N}\otimes\ket{0}_p$ is mapped to
$\ket\Omega\otimes\ket{0}_p$, since the zero-momentum vector is
invariant under translations. Also $F\hat q_NF^{-1}=\hat q$ on
finite representatives. Consequently, Proposition
\ref{prop:trace_equiv} becomes exactly the usual crossed-product
trace formula \cite{Witten:2021unn}.

\begin{theorem}[The trace selected by the inductive limit]
\label{thm:continuum-trace}
The assignment \eqref{eq:trace-on-representatives} is well-defined on
$\big(\bigcup_{N\ge1}[\mathcal A_N]\big)_+$ and is the restriction of a faithful
normal semifinite trace $\tau$ on the limiting algebra $\mathcal A$.
Under the identification $F\mathcal AF^{-1}=\mathcal A_\rtimes$,
this trace is the canonical crossed-product trace $\tau_\rtimes$:
\begin{align}
    \tau([\hat a_N])
    =\tau_\rtimes\bigl(F[\hat a_N]F^{-1}\bigr)
    =\tau_N(\hat a_N),
    \qquad \hat a_N\in(\mathcal A_N)_+.
    \label{eq:tau_trace}
\end{align}
It is unique up to an overall positive constant. Formally, in the
representation used here, the crossed-product trace is
\begin{align}
    \tau_\rtimes(\hat b)
    &=\bra{\Omega}\bra{0}_p
       e^{\hat q/2}\hat b\,e^{\hat q/2}
       \ket{0}_p\ket{\Omega},
    \qquad \hat b\in(\mathcal A_\rtimes)_+.
    \label{eq:cp_tr}
\end{align}
\end{theorem}
\begin{proof}
First, if $[\hat a_N]=[\hat b_M]$, the two representatives agree
after embedding into some common level $L\geq N,M$. Proposition
\ref{prop:N-indep_tr} then gives
\begin{align}
    \tau_N(\hat a_N)
    =\tau_L(\gamma_{NL}(\hat a_N))
    =\tau_L(\gamma_{ML}(\hat b_M))
    =\tau_M(\hat b_M).
\end{align}
Thus \eqref{eq:trace-on-representatives} is well-defined. It is
additive, positively homogeneous, and tracial on finite representatives
because each $\tau_N$ has these properties and the embeddings are
$*$-homomorphisms.

Next, the expression \eqref{eq:cp_tr} is the standard faithful normal
semifinite trace on the crossed-product associated to the reference
state $\ket\Omega$. Transport it to $\mathcal A$ using the
unitary $F$, defining
\begin{align}
    \tau(\hat a)
    :=\tau_\rtimes(F\hat a F^{-1}),
    \qquad \hat a\in\mathcal A_+.
\end{align}
For an element represented at level $N$, Proposition
\ref{prop:trace_equiv} and the identification under $F$ show that
$\tau([\hat a_N])=\tau_N(\hat a_N)$. Hence $\tau$ is a faithful
normal semifinite extension of the initial assignment on finite
representatives, proving
\eqref{eq:tau_trace}. Finally, since $\mathcal A_\rtimes$ is a
Type $\mathrm{II}_\infty$ factor, its faithful normal semifinite
trace is unique up to an overall positive constant.
\end{proof}

We therefore have a precise sense in which one of the infinitely
many finite-level traces is picked out. At each $N$ we are free
to weight the central coordinate $x$ by a positive function $f(x)$.
The embeddings require that this weight transform consistently
when new modular energy is added. In a Type $\mathrm{III}_1$
Araki--Woods system, the only locally integrable weight of the
same form at every level that survives this test is $Ce^x$.
Its common value on finite representatives is exactly the
restriction of the unique trace on the limiting Type
$\mathrm{II}_\infty$ factor. Neither the finite matrix trace nor
$e^{\hat x}$ needs to have an independent limit; it is their
combination with the well-defined limit.

\paragraph{Interpretation of the exponential weight.}
The weight $e^{x}$ has a natural interpretation in terms of the error-correcting codes that motivated \eqref{eq:finite_alg}. In Harlow's setting \cite{Harlow:2016vwg}, the boundary Hilbert space of the subregion contains $\bigoplus_\alpha(\mathcal H_{A_1^\alpha}\otimes\mathcal H_{A_2^\alpha})$, where $\mathcal H_{A_1^\alpha}$ carries the logical degrees of freedom of the subregion and $\mathcal H_{A_2^\alpha}$ is entangled with the complementary region in a fixed state $\chi_\alpha$. A logical operator $\bigoplus_\alpha O_\alpha$ in the subregion algebra is represented on the boundary as $\bigoplus_\alpha(O_\alpha\otimes\mathbf 1_{A_2^\alpha})$, so the ordinary boundary trace restricts to the code algebra as
\begin{align}
    \operatorname{Tr}_{A}\Big(\bigoplus_\alpha O_\alpha\otimes\mathbf 1_{A_2^\alpha}\Big)
    =\sum_\alpha d_{A_2^\alpha}\operatorname{Tr}O_\alpha \, ,
\end{align}
where $d_{A_2^\alpha}=\dim\mathcal H_{A_2^\alpha}$. The area operator is $\mathcal L_A=\bigoplus_\alpha S(\chi_{A_2^\alpha})\,\mathbf 1$. When the $\chi_\alpha$ have flat entanglement spectra, as in fixed-area states \cite{Dong:2018seb,Akers:2018fow}, $S(\chi_{A_2^\alpha})=\log d_{A_2^\alpha}$, and the restricted boundary trace is exactly of the form \eqref{eq:finite-trace-general}, with weight $e^{\mathcal L_A}$, the exponential of the area operator. Under the identification $\hat x\leftrightarrow A/4G-\braket{S}$ of Section~\ref{sec:physical-picture}, this weight is $e^{\braket{S}}e^{x}$, a constant multiple of $e^x$. 
This suggests that the trace selected by compatibility with the embeddings is the one an ambient boundary Hilbert space would induce on the code subspace.

\subsection{Density matrices and a cutoff-independent generalized entropy}
\label{sec:continuum-entropy}

The compatible traces give density matrices, and hence entropies, at every level. We now show that these are also compatible with the embeddings, and that the resulting entropy takes the form of a generalized entropy whose two terms depend on the cutoff while their sum does not.

Let $\ket{\psi_N}\in\mathcal H_N$ be a unit vector, written as
\begin{align}
    \ket{\psi_N}=\sum_{\{n\},\{n'\}}\int dx\,\psi(\{n\},\{n'\};x)\,\ket{\{n\},\{n'\}}\otimes\ket{x} \, .
\end{align}
Its restriction to $\mathcal A_N$ is described by the family of positive operators on the left qubits
\begin{align}
    \sigma_N(x)&=\sum_{\{n\},\{m\},\{n'\}}
      \psi(\{n\},\{n'\};x)\,\overline{\psi(\{m\},\{n'\};x)}\,
      \ket{\{n\}}\bra{\{m\}} \, ,
    \\
    \braket{\psi_N|\hat a|\psi_N}&=\int dx\,\operatorname{Tr}_{\mathcal Q_{\ell,N}}\bigl[\sigma_N(x)a(x)\bigr] \, ,
\end{align}
and its density matrix with respect to $\tau_N$ is therefore $\varrho_N(x)=e^{-x}\sigma_N(x)$, in the sense that $\tau_N(\varrho_N\hat a)=\braket{\psi_N|\hat a|\psi_N}$ for $\hat a\in\mathcal A_N$.

\begin{proposition}[Compatibility of density matrices]
\label{prop:density-compatible}
The density matrix of $\iota_N\ket{\psi_N}$ on $\mathcal A_{N+1}$ with respect to $\tau_{N+1}$ is $\gamma_N(\varrho_N)$. Consequently, the entropy
\begin{align}
    S_N(\psi_N):=-\tau_N(\varrho_N\log\varrho_N)
    &=\braket{\hat x}_{\psi_N}-\int dx\,\operatorname{Tr}_{\mathcal Q_{\ell,N}}\bigl[\sigma_N(x)\log\sigma_N(x)\bigr],
    \label{eq:finite-gen-entropy}
\end{align}
satisfies $S_{N+1}(\iota_N\psi_N)=S_N(\psi_N)$, whenever these quantities are finite.
\end{proposition}
\begin{proof}
By \eqref{eq:continuum-embed-x}, after a change of variables,
\begin{align}
    \iota_N\ket{\psi_N}=\sum_{b=0}^1\sqrt{p_{N+1,b}}\sum_{\{n\},\{n'\}}\int dx\,
    \psi\bigl(\{n\},\{n'\};x+\kappa_b^{(N+1)}\bigr)\,\ket{\{n\}b,\{n'\}b}\otimes\ket{x} \, .
\end{align}
Because the new right qubit carries the same label $b$ as the new left qubit, terms with different $b$ do not interfere in the reduced state, and
\begin{align}
    \sigma_{N+1}(x)=\sum_{b=0}^1p_{N+1,b}\,\sigma_N\bigl(x+\kappa_b^{(N+1)}\bigr)\otimes\ket{b}\bra{b} \, .
\end{align}
Using $p_{N+1,b}=e^{-\kappa_b^{(N+1)}}$, the density matrix at level $N+1$ is
\begin{align}
    e^{-x}\sigma_{N+1}(x)
    =\sum_{b=0}^1\varrho_N\bigl(x+\kappa_b^{(N+1)}\bigr)\otimes\ket{b}\bra{b}
    =\varrho_N\bigl(x+K_{(N+1)}\bigr) \, ,
\end{align}
which is $\gamma_N(\varrho_N)$, since $\gamma_N$ replaces $\hat x$ by $\hat x+K_{(N+1)}$. The formula \eqref{eq:finite-gen-entropy} follows from $\log\varrho_N(x)=\log\sigma_N(x)-x$, and its $N$-independence follows from $\tau_{N+1}\circ\gamma_N=\tau_N$ and the fact that $\gamma_N$ is a $*$-homomorphism.
\end{proof}

By iteration, the density matrix of $\iota_{NM}\ket{\psi_N}$ at every level $M\geq N$ is $\gamma_{NM}(\varrho_N)$. In the limit, $\hat b\mapsto\tau([\varrho_N]\hat b)$ and $\hat b\mapsto\braket{[\psi_N]|\hat b|[\psi_N]}$ are normal functionals on $\mathcal A$ that agree on the weakly dense subalgebra $\bigcup_{N\ge1}[\mathcal A_N]$, so $[\varrho_N]$ is the density matrix of $[\psi_N]$ with respect to the Type $\mathrm{II}_\infty$ trace, and $S_N(\psi_N)$ is its Type $\mathrm{II}_\infty$ entropy.

Equation \eqref{eq:finite-gen-entropy} has the form of a generalized entropy: the expectation value of the area-like operator plus the entropy of the classical-quantum state of the left qubits and the area register. Under the identification $\hat x\leftrightarrow A/4G-\braket{S}$ of Section~\ref{sec:physical-picture}, it reads $\braket{A/4G}+S_{\mathrm{bulk}}-\braket{S}$, up to the state-independent constant $\braket{S}$. Each of the two terms depends on the cutoff, but their sum does not.

A simple example makes this explicit. Given a normalized $g\in L^2(\R)$, consider the states $\ket{\Psi_g}_N:=\sum_{\{n\}}\sqrt{p_{\{n\}}}\int dq\,g(q)\ket{\{n\},\{n\};q}_N$, where $p_{\{n\}}=e^{-\kappa_{\{n\}}}$. By \eqref{eq:continuum-embed-q}, $\iota_N\ket{\Psi_g}_N=\ket{\Psi_g}_{N+1}$, and $F$ maps this vector to $\ket\Omega\otimes\ket g$. Its density matrix is
\begin{align}
    \varrho_N=e^{-\hat q_N}\,|g(\hat q_N)|^2 \, ,
\end{align}
which is manifestly compatible with the embeddings and maps under $F$ to the familiar crossed-product density matrix $e^{-\hat q}|g(\hat q)|^2$ \cite{Witten:2021unn,Chandrasekaran:2022eqq}. In this state the left qubits are in $\rho_1\otimes\cdots\otimes\varrho_N$, independent of $q$, so
\begin{align}
    S_N(\Psi_g)
    =\underbrace{\braket{\hat x}_N}_{\braket{\hat q}-S_{\mathrm{bulk}}^{(N)}}
     +\underbrace{S_{\mathrm{bulk}}^{(N)}+H[g]}_{\text{entropy of }\sigma_N}
    =\braket{\hat q}+H[g] \, ,
\end{align}
where $S_{\mathrm{bulk}}^{(N)}=\sum_{j=1}^NS(\rho_j)$ and $H[g]=-\int dq\,|g(q)|^2\log|g(q)|^2$. As $N\to N+1$, the bulk entropy increases by $S(\rho_{(N+1)})$ while $\braket{\hat x}$ decreases by the same amount, in agreement with \eqref{eq:x-entropy-shift}. This is a toy-model realization of the statement that the generalized entropy is independent of the UV cutoff, even though its area and bulk-entropy contributions separately are not \cite{SusskindUglum:1994,Faulkner:2013ana,Chandrasekaran:2022eqq}.

\subsection{Summary}

In this section, we have constructed the Type $\mathrm{II}_\infty$ crossed-product algebra as the inductive limit of a sequence of algebras with non-trivial centers. The key ingredient was the choice of embedding maps, which not only introduce new entangled qubit pairs but also shift the central operator $\hat{x}$ by an amount determined by the modular energy of the new qubits. As a result, an operator that is central at one level need not remain central at the next, and the limiting algebra becomes a factor. Meanwhile, the combination $\hat{q}_N=\hat{x}+K_N$ is preserved by the embeddings and becomes the well-defined operator $\hat{q}$ in the limit. Physically, this provides a model in which the separation between an area-like contribution and matter modular energy depends on the UV cutoff, while their sum does not. We also found that, although the finite algebras admit infinitely many traces, the requirement of compatibility with the embeddings selects the exponential weight $e^x$, which gives precisely the unique trace on the limiting crossed-product factor. With respect to these traces, density matrices are compatible with the embeddings, and the resulting entropy is a generalized entropy whose area-like and bulk contributions depend on the cutoff while their sum does not.

Let us comment on two other standard presentations of the crossed-product, and how they relate to the one we've used in \eqref{eq:cp_alg} \cite{Witten:2021unn,takesakiDualityCrossedProducts1973}. In \eqref{eq:cp_alg}, the algebra is generated by modularly dressed matter operators $e^{-iL\hat p}a e^{iL\hat p}$ and $e^{it\hat q}$, where $L$ is the full modular Hamiltonian and $[\hat q,\hat p]=i$. Let $U=e^{-iL\hat p}$. Since $U^\dagger\hat qU=\hat q+L$, conjugating by $U^\dagger$ gives the equivalent ``adjoining'' presentation
\begin{align}
    U^\dagger\mathcal A_\rtimes U
    =\left\{a,\ e^{it(\hat q+L)}\ \middle|\ a\in\mathcal A_\ell,\ t\in\mathbb R\right\}''\, .
\end{align}
This is a different representation of \eqref{eq:cp_alg}.
There is also a fixed-point description inside the larger algebra $\mathcal A_\ell\bar\otimes B(L^2(\mathbb R))$:
\begin{align}
    \mathcal A_\rtimes
    =\left\{B\in\mathcal A_\ell\bar\otimes B(L^2(\mathbb R))\ \middle|\
    [B,e^{is(\hat q-L)}]=0\ \text{for all }s\in\mathbb R\right\}\, .
\end{align}
This is a different presentation of the same representation as \eqref{eq:cp_alg}.
These presentations describe the same crossed-product, though our embeddings naturally select the dressed-generator presentation \eqref{eq:cp_alg}.

Several extensions of this construction would be straightforward. For example, we could obtain a Type $\mathrm{II}_1$ factor by restricting at each level to the spectral projection $p_N=\chi_I(\hat{q}_N)$, where $I\subset\R$ is a bounded interval. Since $\hat{q}_N$ is preserved by the embeddings, so is $p_N$, and the compressed algebras $p_N\mathcal A_Np_N$ form an inductive system whose limit is a finite-trace subalgebra of $\mathcal A_\rtimes$. This subalgebra is a Type $\mathrm{II}_1$ factor, with a unique normalized trace \cite{Sorce:2023fdx}. We could also replace the qubit pairs by more general finite-dimensional entangled systems without changing the basic mechanism. These extensions are not our focus here. Instead, in the next section we return to our original goal: constructing the same Type $\mathrm{II}_\infty$ crossed-product algebra using algebras that are themselves finite-dimensional at every level.

\section{Inductive limit of finite algebras}\label{sec:fully_finite}
We now turn to our main result: obtaining $\mathcal{A}_\rtimes$ as the inductive limit of a sequence $\mathcal{A}_N$, where each $\mathcal{A}_N$ is of the form \eqref{eq:finite_alg} and acts on a finite dimensional Hilbert space.
Section \ref{sec:continuum_area} falls short of this because each $\mathcal{A}_N$ acts on a $\mathcal{H}_N = \mathcal{Q}_N \otimes L^2(\mathbb{R})$.

\begin{figure}[tbp]
    \centering
    \begin{tikzpicture}[>=Stealth,scale=0.88,transform shape,font=\small]
        \node[draw,rounded corners=4pt,fill=blue!6,minimum width=4.4cm,minimum height=1.35cm,align=center] (cstart) at (0,1.5)
            {Section 3: continuous register\\$\mathcal H_N=\mathcal Q_N\otimes L^2(\R)_x$};
        \node[draw,rounded corners=4pt,fill=blue!3,minimum width=4.2cm,minimum height=1.35cm,align=center] (cend) at (7.8,1.5)
            {$\mathcal H_\Omega\otimes L^2(\R)_q$\\exact change of coordinates};
        \draw[->,thick] (cstart.east)--node[above,font=\footnotesize] {$F_N:\ q=x+K_N$}(cend.west);
        \node[draw,rounded corners=4pt,fill=red!5,minimum width=4.4cm,minimum height=1.35cm,align=center] (dstart) at (0,-1.25)
            {Section 4: finite register\\$\widehat{\mathcal H}_N=\mathcal Q_N\otimes\mathcal V_N$};
        \node[draw,rounded corners=4pt,fill=red!3,minimum width=4.2cm,minimum height=1.35cm,align=center] (dend) at (7.8,-1.25)
            {$\mathcal H_\Omega\otimes L^2(\R)_q$\\recovered in the limit};
        \draw[->,thick] (dstart.east)--node[above,font=\footnotesize] {$F_N:\ q=a+\epsilon_{\{n\}}$}(dend.west);
        \node[font=\footnotesize,align=center,text=red!65!black] at (4.0,-2.36)
            {At finite $N$, the allowed $q$-values still depend on $\{n\}$.};
    \end{tikzpicture}
    \caption{The parallel roles of the good coordinate in the continuum and fully finite constructions.
    In Section 3, the $q$-coordinate exactly untwists each finite-level Hilbert space.
    In Section 4, it labels shifted finite grids; the maps $F_N$ identify their limit with
    $\mathcal H_\Omega\otimes L^2(\R)_q$.}
    \label{fig:continuum-discrete-comparison}
\end{figure}
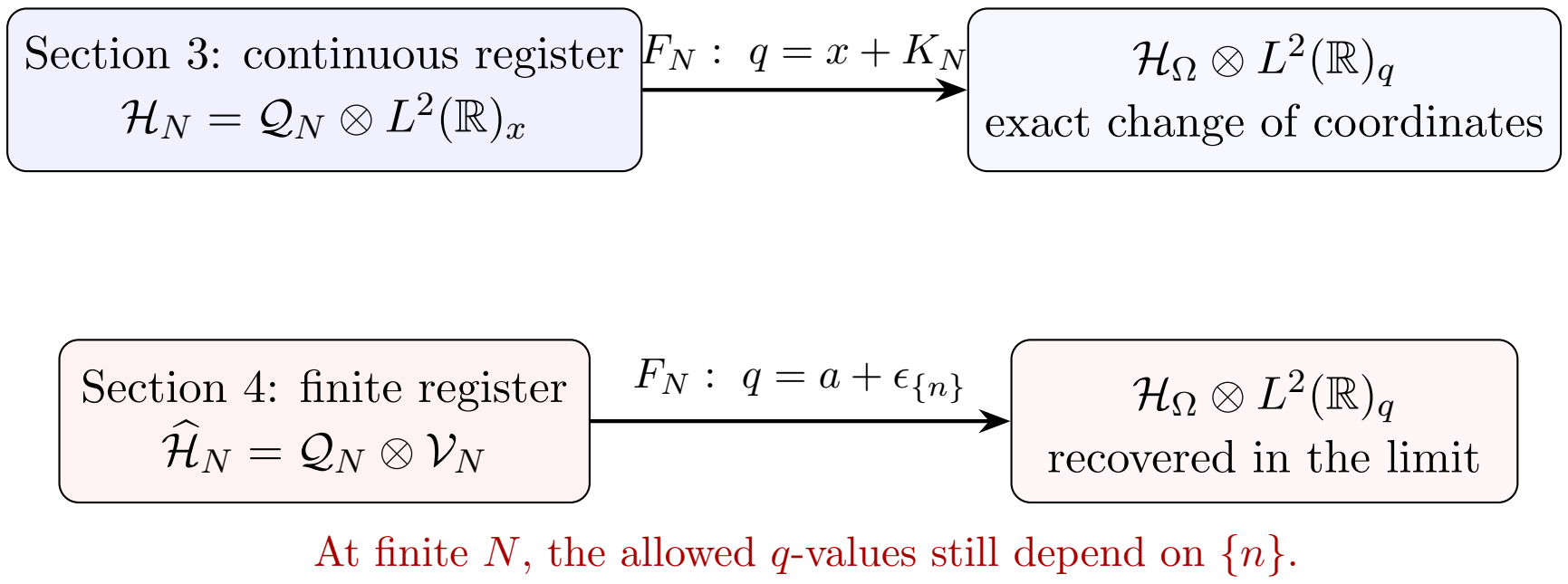

To accomplish this, we essentially repeat the construction of Section \ref{sec:continuum_area} but discretize $L^2(\mathbb{R})$ such that as $N \to \infty$ we recover $L^2(\mathbb{R})$.
That said, there are technical subtleties with doing this right, and the majority of the work in this section is in handling them. Figure~\ref{fig:continuum-discrete-comparison} summarizes the parallel roles of the $q$-coordinate in the two constructions.

\subsection{Finite-dimensional Approximation of $L^2(\R)$} \label{sec-grid-VN}

In this subsection we discretize the real-line $\mathbb{R}$. 
Consider the grid $\mathcal{G}_{N}$ consisting of $2^{2N+1}$ points in the domain $[-2^{N}, 2^{N})$ with lattice spacing $h_{N} = 1/2^{N}$. That is, the grid $\G_N$ contains points
\begin{align}
    \G_N \, = \, \{ j h_{N} | j = -2^{2N} , \cdots , 2^{2N} - 1 \},  \quad\quad\quad h_N = 1/2^N \, .
\end{align}
Note that $\G_{N+1}$ consists of 4 times as many points as the grid $\G_{N}$. In particular, as we increase $N$, the grids become finer and wider. Thus, as $N\to\infty$, the grid becomes dense in $\mathbb{R}$.

Consider the Hilbert space $\V_N = L^2(\G_N)$:
\begin{align}
    \V_N \, = \, \text{span}\Big\{ \ket{a}_N \, |\, a \in \G_N \Big\} \, ,
\end{align}
where the basis vectors are orthonormal
\begin{align}
    \mbox{}_{N}\braket{a'|a}_N \, = \, \delta_{a',a} \, .
\end{align}
This space is $2^{2N+1}$ dimensional. 

We associate the basis state $\ket{a}_N$ with the `wave function' 
\begin{align}
    \ket{a}_N \longleftrightarrow \, \chi_{[a, a+h_{N})}(x) \, := \, \frac{1}{\sqrt{h_N}} \times \, \begin{cases}
        1 & \text{for } a \le x < a+h_N \, ,\\
        0 & \text{otherwise. }  
         \end{cases} \, \label{eq-dual-wavefunction}
\end{align}
Therefore, we can equivalently think of the Hilbert space $\V_N$ as
\begin{align}
    \V_N \, = \, \text{span}\Big\{ \chi_{[a, a+h_N)}(x) \, | \, a \in \G_N \Big\} \, .
\end{align}
In other words, the Hilbert space $\V_N \subset L^2(\R)$ is the subspace of all the functions that are written as the linear combination of constant functions on intervals $[a, a+h_N)$ for all $a \in \G_N$. A function of this form is also constant on each finer interval $[a,a+h_{N+1})$, and its support $[-2^N,2^N)$ lies inside $[-2^{N+1},2^{N+1})$, so $\V_N\subset\V_{N+1}$ as subspaces of $L^2(\R)$. Since any function in $L^2(\R)$ can be approximated with arbitrary accuracy as a linear combination of piece-wise constant function, we deduce that any function in $L^2(\R)$ will be arbitrarily well approximated by one in $\V_N$ for sufficiently large $N$. This inspires the proposal that the limit of $\V_N$ is $L^2(\R)$. We make this precise in the following.

Consider an inclusion map $\iota^{(2)}_N: \V_N \to \V_{N+1}$ defined as
\begin{align}
    \iota_N^{(2)}\ket{a}_N:= \frac{1}{\sqrt{2}} \Big( \ket{a}_{N+1} \, + \, \ket{a+h_{N+1}}_{N+1} \Big) \, . \label{eq-def-iota-2}
\end{align}
This map is natural if we think of the basis states as piecewise constant functions as in \eqref{eq-dual-wavefunction}. By construction, $\iota^{(2)}_N$ maps a function in $\V_N$ to the same function in $\V_{N+1}$. With this inclusion map and the nested sequence of Hilbert spaces 
\begin{align}
    \V_1 \subset \V_2 \subset \cdots \V_N \subset \cdots \, ,
\end{align}
we define the inductive limit as
\begin{align}
    \V \, = \, \overline{\bigcup_{N\ge1} \V_N} \, , \label{eq-Vinf-def}
\end{align}
where the closure is taken in the $L^2$ norm. The following lemma establishes that $\V$ is $L^2(\R)$.
\begin{lemma} \label{lemma-VN-limit}
    The inductive limit space $\mathcal{V} = \overline{\bigcup_{N\ge1} \mathcal{V}_N}$, where the closure is taken in the $L^2$-norm, is isometrically isomorphic to $L^2(\mathbb{R})$.
\end{lemma}
\begin{proof}
    It is manifest that $\mathcal{V} \subseteq L^2(\mathbb{R})$, so it remains to show that $L^2(\mathbb{R}) \subseteq \mathcal{V}$. 
    Denote the set of step functions on arbitrary finite half-open intervals by $S=\{\mathbf{1}_{[x,y)}\in L^2(\R)\mid x,y\in\R,x<y\}$. 
    The span of $S$ is dense in $L^2(\R)$ and thus $\overline{\mathrm{span}(S)}=L^2(\R)$. We'll argue that $\mathrm{span}(S)\subset\V$ and because $\V$ is closed it follows $\V \supseteq L^2(\R)$. 
    To see $\mathrm{span}(S)\subset\V$, note that for large enough $N$ there exist $a_N(x), a_N(y) \in \mathcal{G}_N$ such that $x\in[a_N(x),a_N(x)+h_N)$ and $y\in[a_N(y)-h_N,a_N(y))$.
    Therefore in $\mathcal{V}_N$ there is the wavefunction $\mathbf{1}_{[a_N(x),a_N(y))} = \sum_{a_N(x)\leqslant a< a_N(y)}\sqrt{h_N}\chi_{[a,a+h_N)}$.
    This becomes an increasingly good approximation to $\mathbf{1}_{[x,y)}$ as we increase $N$, because
    \begin{align}
        \lVert\mathbf{1}_{[x,y)}-\mathbf{1}_{[a_N(x),a_N(y))}\rVert_2^2&=\int_\R\mathrm{d}z\,\mathbf{1}_{[a_N(x),x)\cup[y,a_N(y))}(z)\\&=(x-a_N(x))+(a_N(y)-y)< 2 h_N.\nonumber
    \end{align} 
    Because $\lim_{N\to\infty}h_N=0$ we get $\mathbf{1}_{[a_N(x),a_N(y))}\to\mathbf{1}_{[x,y)}$, which implies that $\mathbf{1}_{[x,y)} \in \mathcal{V}$ and therefore $S\subset\V$. It follows that $\mathrm{span}(S)\subset\V$ therefore $\V=L^2(\R)$.
\end{proof}

Next, we consider the algebra $B(\V_N)$, represented on $L^2(\mathbb{R})$ through the inclusion maps below. A generic operator in this algebra is a linear combination of $\mO_{N}(a,a') \, := \, \ket{a}_N\bra{a'}_N$ for $a,a' \in \G_N$. This operator maps the constant function $\chi_{[a',a'+h_N)}(x)$ to a translated constant function $\chi_{[a,a+h_N)}(x)$.

We now consider an inclusion map $\gamma^{(2)}_N  : B(\V_N) \to B(\V_{N+1})$ which is defined as
\begin{align}
    \gamma^{(2)}_N (\mO_N(a,a')):= \mO_{N+1}(a,a') \, + \, \mO_{N+1}(a+h_{N+1} , a'+h_{N+1}) \, . \label{eq-def-gamma-2} 
\end{align}
Note that this inclusion map is `compatible' with the inclusion map $\iota^{(2)}_N$ in \eqref{eq-def-iota-2} such that for any $\mathcal{O}_N \in B(\V_N)$ and $\ket{\psi}_N \in \V_N$, 
\begin{align}
    \gamma_N^{(2)}(\mathcal{O}_N) \iota_{N}^{(2)}(\ket{\psi}_N) \, = \, \iota_{N}^{(2)} \left(\mathcal{O}_N\ket{\psi}_N\right)\, .
\end{align}
Moreover, this inclusion map is natural from the viewpoint of $B(L^2(\R))$ since both $\mO_N(a,a')$ and $\gamma_N^{(2)}(\mO_N(a,a'))$ map functions $\chi_{[a',a'+h_N)}(x)$ to $\chi_{[a,a+h_N)}(x)$. However, we emphasize that this inclusion map is not unital since $\gamma_{N}^{(2)}(\mathbf{1}_N) \ne \mathbf{1}_{N+1}$. Nevertheless, we argue that this is a feature rather than a bug. In particular, the limiting representative $[\mathbf{1}_N]$ of the identity of $B(\V_N)$ is the projection operator $\Pi_{[-2^N,2^N)} \in B(L^2(\R))$, and these projections increase to the identity in SOT as $N\to\infty$. Here 
\begin{align}
    \Pi_{[a_1,a_2)} \, = \, \int_{a_1}^{a_2} dx \, \ket{x}\bra{x} \, \in B(L^2(\R)) \, .
\end{align}
In other words, 
\begin{align}
    \Pi_{[a_1,a_2)} f(x) = f(x)\chi_{[a_1,a_2)}(x) \, , 
\end{align}
for any $f(x) \in L^2(\R) $. Similarly, the operator $[\mO_N(a,a')]$ for $a,a' \in \G_N$ is 
\begin{align}
    [\mO_N(a,a')] \, = \, \int_{a'}^{a'+h_N} dx \ket{x + (a-a')}\bra{x} \, = \, e^{-i\hat P(a-a')} \cdot \Pi_{[a',a'+h_N)} \, ,\label{eq-basis-equivalence-A-VN}
\end{align}
where $\hat P = -i\partial_x$ is the momentum operator on $L^2(\R)$. We write $\hat X$ for the corresponding position operator.

With the inclusion map $\gamma_N^{(2)}$, the sequence of algebras 
\begin{align}
    B(\V_1) \subset \cdots \subset B(\V_N) \subset \cdots \, ,
\end{align}
forms an inductive system. 
We show in Lemma \ref{lemma:M=BL2R} that the inductive limit of this sequence is $B(L^2(\R))$.

Below, $\overline{\,\cdot\,}^{\,s}$ denotes closure in the strong operator topology.
Now we define an operator $\oA_N \in B(\V_N) $ as
\begin{align}
    \oA_N \, := \, \sum_{a \in \G_N} \, a \ket{a}_N \bra{a}_N \, .
\end{align}
Intuitively, we might imagine the sequence of operators $[\oA_1], [\oA_2] \, \cdots \in B(L^2(\R))$ limits to the position operator. 
The following lemma makes this rigorous:
\begin{lemma}\label{lemma:expitX}
    There exists a sequence $\{Q_N(t)\}_{N\ge1}\subset\bigcup_{N\ge1}[B(\mathcal{V}_N)]$ such that $Q_N(t)\to e^{it\hat{X}}\in B(L^2(\R))$ in SOT for all $t\in\R$. In particular, $e^{it\hat{X}}\in\overline{\bigcup_{N\ge1}[B(\mathcal{V}_N)]}^{\,s}$ for all $t\in\R$.
\end{lemma}

\begin{proof}
Consider the operator
\begin{equation}
    Q_N(t)=[e^{it\oA_N}]
    =\sum_{a\in \G_N}e^{iat}[\mO_N(a,a)]
    =\sum_{a\in \G_N}e^{iat}\Pi_{[a,a+h_N)}.
\end{equation}
Let $I_N=[-2^N,2^N)$, and for each $x\in I_N$
let $a_N(x)\in \mathcal{G}_N$ be the unique grid point
satisfying
\begin{equation}
    x\in[a_N(x),a_N(x)+h_N).
\end{equation}
Note that $|a_N(x)-x|<h_N$.
For any $\psi\in L^2(\mathbb R)$, we have
\begin{align}
    &\|(Q_N(t)-e^{it\hat X})\psi\|_2^2
    =
    \int_{I_N}
    |e^{ita_N(x)}-e^{itx}|^2|\psi(x)|^2\,dx
    +
    \int_{\mathbb R\setminus I_N}|\psi(x)|^2\,dx.
\end{align}
Using $|e^{iu}-e^{iv}|\leq|u-v|$, the first
integral is bounded by
$t^2h_N^2\|\psi\|_2^2$. Therefore
\begin{equation}
    \|(Q_N(t)-e^{it\hat X})\psi\|_2^2
    \leq
    t^2h_N^2\|\psi\|_2^2
    +
    \int_{\mathbb R\setminus I_N}|\psi(x)|^2\,dx.
\end{equation}
Both terms vanish as $N\to\infty$, since
$h_N\to0$ and $I_N$ increases to $\mathbb R$.
Hence
\begin{equation}
    Q_N(t)\xrightarrow{\mathrm{SOT}}e^{it\hat X}.
\end{equation}
Since every $Q_N(t)$ belongs to
$\bigcup_{N\ge1}[B(\V_N)]$, its SOT closure
contains $e^{it\hat X}$ for every $t\in\mathbb R$.
\end{proof}

We can similarly show that the conjugate operator appears in the inductive limit.

\begin{lemma}\label{lemma:expitP}
    There exists a sequence $\{P_N(t)\}_{N\ge1}\subset\bigcup_{N\ge1}[B(\mathcal{V}_N)]$ such that $P_N(t)\to e^{it\hat{P}}\in B(L^2(\R))$ in SOT for all $t\in\R$. In particular, $e^{it\hat{P}}\in\overline{\bigcup_{N\ge1}[B(\mathcal{V}_N)]}^{\,s}$ for all $t\in\R$.
\end{lemma}

\begin{proof}
Fix $t\in\mathbb R$. For sufficiently large $N$,
there exists $a_N(t)\in \mathcal{G}_N$ such that
\begin{equation}
    |a_N(t)-t|<h_N.
\end{equation}
Consider the operator
\begin{equation}
    P_N(t)=
    \sum_{\substack{a\in \mathcal{G}_N\\a+a_N(t)\in \mathcal{G}_N}}
    [\mO_N(a,a+a_N(t))].
\end{equation}
We can write
\begin{equation}
    P_N(t)=e^{ia_N(t)\hat P}\Pi_{I_N(t)},
\end{equation}
where
\begin{equation}
    I_N(t)=
    [-2^N+\max\{0,a_N(t)\},
     2^N+\min\{0,a_N(t)\}).
\end{equation}
Since $a_N(t)\to t$ while $2^N\to\infty$,
the intervals $I_N(t)$ eventually contain
every fixed $x\in\mathbb R$. Consequently,
for any $\psi\in L^2(\mathbb R)$,
\begin{equation}
    \lim_{N\to\infty}
    \|(\mathbf 1-\Pi_{I_N(t)})\psi\|_2=0.
\end{equation}
Now, for any $\psi\in L^2(\mathbb R)$,
the triangle inequality gives
\begin{align}
    \|(P_N(t)-e^{it\hat P})\psi\|_2
    \nonumber
    &=
    \|(e^{ia_N(t)\hat P}\Pi_{I_N(t)}
       -e^{it\hat P})\psi\|_2
    \nonumber\\
    &\leq
    \|e^{ia_N(t)\hat P}
      (\Pi_{I_N(t)}-\mathbf 1)\psi\|_2
    +
    \|(e^{ia_N(t)\hat P}-e^{it\hat P})\psi\|_2
    \nonumber\\
    &=
    \|(\Pi_{I_N(t)}-\mathbf 1)\psi\|_2
    +
    \|(e^{i(a_N(t)-t)\hat P}-\mathbf 1)\psi\|_2,
\end{align}
where the last equality follows from the
unitarity of $e^{ia_N(t)\hat P}$ and
$e^{it\hat P}$.
The first term vanishes as shown above.
The second term vanishes because
$a_N(t)-t\to0$ and the translation operators
$e^{is\hat P}$ are strongly continuous in $s$.
Explicitly, in momentum space,
\begin{equation}
    \|(e^{i(a_N(t)-t)\hat P}-\mathbf 1)\psi\|_2^2
    =
    \int_{\mathbb R}dp\,
    |e^{i(a_N(t)-t)p}-1|^2
    |\widetilde\psi(p)|^2,
\end{equation}
which tends to zero by the dominated
convergence theorem.
We conclude that
\begin{equation}
    P_N(t)\xrightarrow{\mathrm{SOT}}e^{it\hat P}.
\end{equation}
Since every $P_N(t)$ belongs to
$\bigcup_{N\ge1}[B(\V_N)]$, its SOT closure
contains $e^{it\hat P}$ for every
$t\in\mathbb R$.
\end{proof}

\begin{lemma}\label{lemma:M=BL2R}
    $\overline{\bigcup_{N\ge1}[B(\mathcal{V}_N)]}^{\,s}=B(L^2(\R))$.
\end{lemma}
\begin{proof}
Let
\begin{equation}
    M=\overline{\bigcup_{N\ge1}[B(\V_N)]}^{\,s}
    \subseteq B(L^2(\mathbb R)).
\end{equation}
Since the $[B(\V_N)]$ form an increasing sequence
of $*$-algebras whose identities converge
strongly to $\mathbf 1$, their strong closure
$M$ is a von Neumann algebra.
By Lemmas \ref{lemma:expitX} and \ref{lemma:expitP}, $M$ contains
$e^{ia\hat X}$ and $e^{ib\hat P}$ for all
$a,b\in\mathbb R$. These generate the Weyl
algebra in the Schr\"odinger representation,
which is irreducible. Consequently,
\begin{equation}
    M'\subseteq
    \{e^{ia\hat X},e^{ib\hat P}\mid a,b\in\mathbb R\}'
    =\mathbb C\mathbf 1.
\end{equation}
Since the reverse inclusion is automatic,
$M'=\mathbb C\mathbf 1$. By the bicommutant
theorem,
\begin{equation}
    M=M''=(\mathbb C\mathbf 1)'
     =B(L^2(\mathbb R)).
\end{equation}
\end{proof}

\subsection{Finite-dimensional Approximation of Type III$_1$ factor $\A$ } \label{sec-AW-system}

Here we specialize the Araki--Woods construction of Section~\ref{sec:Araki-Woods} to the choice of coefficients we will use. Let us consider a Hilbert space $\mathcal{Q}_{\ell,N}$ of $N$ qubits and a reference (purifying) Hilbert space $\mathcal{Q}_{r,N}$ of $N$ qubits. 
The combined qubit Hilbert space, as in Section~\ref{sec:Araki-Woods}, is
\begin{equation}
    \mathcal{Q}_N = \bigotimes_{j=1}^N (\mathcal{Q}_\ell^{(j)} \otimes \mathcal{Q}_r^{(j)}),
\end{equation}
where each $\mathcal{Q}_\ell^{(j)}$ and $\mathcal{Q}_r^{(j)}$ is the Hilbert space of a qubit.
Let us consider a state $\ket{\Omega}_{N} \in \mathcal{Q}_{\ell,N} \otimes \mathcal{Q}_{r,N}$ 
\begin{align}
    \ket{\Omega}_N \, =&\, \, \otimes_{j=1}^{N} \, \ket{\lambda_{j}}  \, ,\\
    \ket{\lambda_{j}} \, =&\, \sqrt{p_j}  \ket{0}_j \otimes \ket{0}_j \, + \, \sqrt{1-p_j} \ket{1}_j \otimes \ket{1}_j  \, , \label{eq-AW-factor}\\
    p_j \, =&\, \, \frac{e^{-\lambda_j}}{{2\cosh \lambda_j}} \, .\label{eq-AW-probs}
\end{align}

We denote the reduced state of $\ket{\Omega}_N$ on $\mathcal{Q}_{\ell,N}$ by the density matrix $\rho_N$ which can be written as $\rho_N = \frac{e^{-K_N}}{\text{tr}_{\mathcal{Q}_{\ell,N}} e^{-K_N}}$ where
\begin{align}
    K_N \, = \, \sum_{j=1}^{N} \, \lambda_j  Z_{(j)} = \sum_{j=1}^N K_{(j)},
\end{align}
and where $Z_{(j)}$ is the Pauli-$Z$ operator, and again we are using parenthesis notation $(j)$ on operators and factors to denote the $j$-th factor.
We use a slightly different additive convention from Section~\ref{sec:continuum_area}: there we defined the normalized modular Hamiltonians $K_{(j)}=-\log\rho_j=\lambda_j Z_{(j)}+\log(2\cosh\lambda_j)\,\mathbf{1}$. Here we omit the identity term and take $K_{(j)}=\lambda_j Z_{(j)}$. This does not affect modular flow, but the normalization was useful in Section~\ref{sec:continuum_area}, where it ensured $\tr e^{-K_{(j)}}=1$ in the trace calculation. The same additive convention applies to the sums $K_N$. 
The eigenvectors of $K_N$ are $\ket{n_{1}, \cdots n_{N}}$ for $n_{j} = \{0,1\}$, and the corresponding eigenvalues are $\epsilon_{n_1,\cdots n_{N}} = \sum_{j=1}^{N} (1-2n_j) \lambda_j \, $. That is,
\begin{align}
    K_N \ket{n_1,\cdots,n_{N}} \, = \, \epsilon_{n_1,\cdots,n_{N}} \ket{n_1,\cdots,n_{N}}~, \quad\quad\quad \epsilon_{n_1,\cdots,n_{N}} = \sum_{j=1}^{N} (1-2n_j) \lambda_j \, .
\end{align}
From now on, we use the notation $\{n\} = n_1,n_2,\cdots, n_N \, $.

Now consider the inclusion map $\iota^{(1)}_N: \mathcal{Q}_{\ell,N}\otimes \mathcal{Q}_{r,N} \to \mathcal{Q}_{\ell,N+1}\otimes \mathcal{Q}_{r,N+1} $ such that
\begin{align}
    \iota_N^{(1)}\ket{\Psi}_N :=\ket{\Psi}_N \otimes \ket{\lambda_{N+1}} \, .\label{eq-inclusion-AW-1}
\end{align}
With this inclusion map, the inductive-limit Hilbert space is
\begin{align}
    \h_\Omega \, = \, \overline{\bigcup_{N\ge1} [\mathcal{Q}_{\ell,N}\otimes\mathcal{Q}_{r,N}]} \, ,\label{eq-Hoemga-def}
\end{align}

Let us now consider the algebra $B(\mathcal{Q}_{\ell,N})$. We define an inclusion map $\gamma_N^{(1)} : B(\mathcal{Q}_{\ell,N}) \to B(\mathcal{Q}_{\ell,N+1})$ defined as
\begin{align}
    \gamma_N^{(1)}(O_N) = O_N \otimes \mathbf{1}_{(N+1)} \, , \label{eq-gammaN-1}
\end{align}
for all $O_N \in B(\mathcal{Q}_{\ell,N})$. The inductive limit algebra is ${\bigcup_{N\ge1} [B(\mathcal{Q}_{\ell,N})]} \subset B(\h_\Omega)$ and taking the double commutant of this algebra in $B(\h_\Omega)$ defines a von Neumann algebra $\A \subset B(\h_\Omega) \, $. That is,
\begin{align}
    \A \, = \, \left({\bigcup_{N\ge1} [B(\mathcal{Q}_{\ell,N})]}\right)'' \, . \label{eq-def-Alimit}
\end{align}

The algebra $\A$ is a Type III$_1$ factor for an appropriate choice of the coefficients $\{\lambda_j\}$. 
Perhaps the simplest way to achieve this is to take the coefficients $\lambda_j$ for odd $j$ to be a constant and for even $j$ to be a different constant such that the ratio of the odd index coefficient and the even index coefficient is an irrational number. However, for future convenience, we choose the coefficients $\lambda_j$ for odd $j$ in such a way that they converge to an irrational number $0<\lambda<1$. Similarly, we choose the coefficients for even $j$ such that they converge to $0<1-\lambda<1$. Moreover, since $0<\lambda<1$ is an irrational number, it can be written as an infinite sum 
\begin{align}
    \lambda \, = \, \sum_{j=1}^{\infty} \frac{a_j}{2^j}  \, ,
\end{align}
where $a_j \in \{0,1\}$ are the fractional binary representations of $\lambda$. (The irrationality of $\lambda$ also requires that the sequence $\{a_j\}$ is not eventually periodic, though this will not be important. Note also that $\lambda/(1-\lambda)$ is irrational whenever $\lambda$ is.) Therefore, we choose 
\begin{align}
    \lambda_{2k-1} \, =&\, \, \sum_{j=1}^{k} \frac{a_j}{2^j} \, ,\label{eq-lambda-choice1}\\
    \lambda_{2k} \, =&\, \, 1 - \sum_{j=1}^{k} \frac{a_j}{2^j} \, , \label{eq-lambda-choice2}
\end{align}
for $k = 1,\cdots, \lceil N/2\rceil $. For this choice, $|\lambda_{2k-1}-\lambda|+|\lambda_{2k}-(1-\lambda)|\le 2^{1-k}$, so the sequence is a summable perturbation of the alternating constant sequence $(\lambda,1-\lambda,\lambda,1-\lambda,\ldots)$. By the Araki--Woods classification, the latter defines a Type III$_1$ factor because $\lambda/(1-\lambda)$ is irrational; the summable perturbation gives the same represented algebra up to unitary equivalence \cite{arakiClassificationFactors1968}.

One of the nice features of our choice described above is that the modular energies are integer multiples of the grid spacing, and that the spectrum of $K_N$ is contained inside the grid $\G_N$.
\begin{lemma}\label{lemma-spec-KN}
    With the choice of $\{\lambda_j\}_{j=1}^{N}$ in Eqs.~\eqref{eq-lambda-choice1}-\eqref{eq-lambda-choice2}, the eigenvalues of $K_N$ are integer multiples of $h_N = 1/2^N$ and they satisfy
    \begin{align}
        - \left\lceil\frac{N}{2}\right\rceil \, \le \, \epsilon_{\{n\}} \, \le \, \left\lceil\frac{N}{2}\right\rceil,
    \end{align}
    which in particular implies $\text{spec}(K_N) \subseteq \G_N $.
\end{lemma}

\begin{proof}
Define
\begin{equation}
    s_k=\sum_{j=1}^k\frac{a_j}{2^j},
\end{equation}
so that we have
\begin{equation}
    \lambda_{2k-1}=s_k,\qquad
    \lambda_{2k}=1-s_k.
\end{equation}
In particular,
\begin{equation}
    \lambda_{2k-1}+\lambda_{2k}=1,
\end{equation}
and $0\leq s_k<1$.
Recall that the eigenvalues of $K_N$ are
\begin{equation}
    \epsilon_{\{n\}}
    =\sum_{j=1}^N(1-2n_j)\lambda_j,
    \qquad n_j\in\{0,1\}.
\end{equation}
Since each $\lambda_j\geq 0$, we have
\begin{equation}
    |\epsilon_{\{n\}}|
    \leq\sum_{j=1}^N\lambda_j.
\end{equation}
For even $N=2m$, the coefficients occur in
$m$ complete pairs, and therefore
\begin{equation}
    \sum_{j=1}^{2m}\lambda_j
    =\sum_{k=1}^m
      (\lambda_{2k-1}+\lambda_{2k})
    =m.
\end{equation}
For odd $N=2m-1$, there are $m-1$ complete
pairs and one additional coefficient, giving
\begin{equation}
    \sum_{j=1}^{2m-1}\lambda_j
    =(m-1)+s_m\leq m.
\end{equation}
Thus, for any $N$,
\begin{equation}
    |\epsilon_{\{n\}}|
    \leq\left\lceil\frac N2\right\rceil.
\end{equation}
It remains to show that the eigenvalues are
integer multiples of $h_N=2^{-N}$.
By construction, $s_k$ is an integer multiple
of $2^{-k}$, and hence so are both
$\lambda_{2k-1}=s_k$ and
$\lambda_{2k}=1-s_k$.
Since $k\leq\lceil N/2\rceil\leq N$
for every coefficient appearing in $K_N$,
all the $\lambda_j$ with $j\leq N$ are
integer multiples of $2^{-N}$.
Consequently,
\begin{equation}
    \epsilon_{\{n\}}\in h_N\mathbb Z.
\end{equation}
Finally, since
\begin{equation}
    \left\lceil\frac N2\right\rceil<2^N,
\end{equation}
for every $N\geq1$, all the eigenvalues
lie in $[-2^N,2^N)$.
Together with the fact that they are
integer multiples of $h_N$, this implies
\begin{equation}
    \operatorname{spec}(K_N)\subseteq \G_N,
\end{equation}
as desired.
\end{proof}

\subsection{Finite-dimensional Approximation of the Crossed-Product Algebra \texorpdfstring{$\widehat{\mathcal{A}}$}{A}}

We now consider an extended Hilbert space 
\begin{align}
    \hH_N \, = \, \bigoplus_{a \in \G_N} \, \left( \mathcal{Q}_{\ell,N}^{(a)} \otimes \mathcal{Q}_{r,N}^{(a)}\right) \, ,\label{eq-hHN}
\end{align}
where $\mathcal{Q}_{\ell,N}^{(a)}$ and $\mathcal{Q}_{r,N}^{(a)}$ for all $a \in \G_N$ are the same as in Section \ref{sec-AW-system}. In particular, the Hilbert spaces $\mathcal{Q}_{\ell,N}^{(a)}$ and $\mathcal{Q}_{r,N}^{(a)}$ are independent of $a$ and the superscript $(a)$ is just for parametrization. The dimension of the extended Hilbert space $\hH_N$ is therefore equal to $2^{2N+1} \cdot 2^{2N} = 2^{4N+1}$, where the first factor is coming from the possible values of $a \in \G_N$ and the second factor is coming from the dimensions of $\mathcal{Q}_{\ell,N}$ and $\mathcal{Q}_{r,N}$. 

Let us consider a subalgebra $\hA_N \subset B(\hH_N)$ which consists of the block-diagonal operators acting non-trivially only on $\mathcal{Q}_{\ell,N}$. That is, a general operator $\widehat{\mO}_N \in \hA_N$ is of the form
\begin{align}
    \widehat{\mO}_N \, = \, \bigoplus_{a \in \G_N} \, \left(\mO^{(a)}_N \otimes \mathbf{1}_N \right) \,, \quad\quad\quad\quad\quad \mO^{(a)}_N \in B(\mathcal{Q}_{\ell,N}^{(a)}) \, . \label{eq-general-hO}
\end{align}
Note that the algebra $\hA_N$ has a center, and hence, $\hA_N$ is not a factor.

So far we have two sequences, one of extended Hilbert spaces $\hH_N$ and one of algebras $\hA_N$.
There are many ways we might relate each step in the sequence to the next step. 
Our goal is to think carefully about these relations, and find the right sequence of inclusions
\begin{align}
    \hH_1 \subset \hH_2 \subset \cdots \subset \hH_N \subset \cdots \,, \\
    \hA_1 \subset \hA_2 \subset \cdots \subset \hA_N \subset \cdots \,, 
\end{align}
such that the inductive limits give $\hH = \h_\Omega \otimes L^2(\R)$ and $\hA = \A_\rtimes$ respectively. 
Concretely, our goal is to find the precise inclusion maps $\iota_N : \hH_N \to \hH_{N+1}$ and $\gamma_N : \hA_N \to \hA_{N+1}$ that lead to the desired inductive limits.  

Before we discuss the inclusion maps that lead to the desired limiting space and algebra, let us first note that the extended Hilbert space in \eqref{eq-hHN} can equivalently be written as
\begin{align}
    \hH_N \, = \, \mathcal{Q}_{\ell,N} \otimes \mathcal{Q}_{r,N} \, \otimes \V_N \, ,
\end{align}
where we recall from Section \ref{sec-grid-VN} that $\V_N = L^2(\G_N)$. Moreover, the operators of the form \eqref{eq-general-hO} can be written as
\begin{align}
    \widehat{\mO}_N \, = \, \sum_{a\in\G_N} \, \mO_N(a) \otimes  \mathbf{1}_N \otimes  \ket{a}_{N}\bra{a}_N \, .\label{eq-general-hO-2}
\end{align}
We will use these equivalent descriptions in the rest of this section.

\subsubsection{Inclusion maps}

Now we discuss the inclusion map that leads to the desired inductive limits of the Hilbert space and algebra.

Let us start with the map $\iota_N \, : \, \hH_N \to \hH_{N+1} $. We define this map by its action on $\ket{\Psi}_N \otimes \ket{a}_N$ where $\ket{\Psi}_N$ is a general state in $\mathcal{Q}_{\ell,N} \otimes \mathcal{Q}_{r,N}$ and $\ket{a}_N \in \V_N$:
\begin{align}
    \iota_N  (\ket{\Psi}_N \otimes \ket{a}_N) :=&\label{eq-inclusion-hHN-1}\\\sqrt{\frac{p_{N+1}}{2}}&\, \, \Big(\ket{\Psi} \otimes \ket{00} \Big)_{N+1} \otimes \Big[\ket{a - \lambda_{N+1}}_{N+1} + \ket{a + h_{N+1} - \lambda_{N+1}}_{N+1} \Big] \nonumber\\
    \, + \, \sqrt{\frac{1-p_{N+1}}{2}}&\, \, \Big(\ket{\Psi} \otimes \ket{11} \Big)_{N+1} \otimes \Big[\ket{a + \lambda_{N+1}}_{N+1} + \ket{a + h_{N+1} + \lambda_{N+1}}_{N+1} \Big] \, \nonumber,
\end{align}
where $p_{N+1}$ is defined in \eqref{eq-AW-probs}. 
To write this map in an illuminating way, we introduce a discrete translation/shift operator $T(\alpha)$ for $\alpha\in \G_N$ such that
\begin{align}
    T_N(\alpha) \ket{a}_{N} = \ket{a+\alpha}_{N} \, ,
\end{align}
where it is understood that we are assuming periodic identification to slide $(a+\alpha)$ back to the grid $\G_N$ if $(a+\alpha) \ge 2^{N}$ or $(a+\alpha) < -2^{N}$. For the shifts appearing in the inclusion maps below, the larger grid $\G_{N+1}$ is wide enough that no periodic identification is actually needed. In terms of this operator, \eqref{eq-inclusion-hHN-1} simplifies to
\begin{equation}
\begin{split}
    \iota_N &(\ket{\Psi}_N \otimes \ket{a}_N)=  \\
    &T_{N+1}\big(-K_{(N+1)}\big) \, \left[ \ket{\Psi}_N \otimes \ket{\lambda_{N+1}}_{(N+1)}  \otimes \left(\frac{1}{\sqrt{2}} \ket{a}_{N+1} + \frac{1}{\sqrt{2}}\ket{a + h_{N+1} }_{N+1}\right) \right],  
\end{split}
\end{equation}
or equivalently to
\begin{align}
    \iota_N (\ket{\Psi}_N \otimes \ket{a}_N) = T_{N+1}\big(-K_{(N+1)}\big) \, \left[ \iota_{N}^{(1)} \big(\ket{\Psi}_N\big)   \otimes \iota_N^{(2)}\big(\ket{a}_N\big) \right] \, ,
\end{align}
where $\iota_N^{(1)} : \mathcal{Q}_{\ell,N}\otimes\mathcal{Q}_{r,N} \to \mathcal{Q}_{\ell,N+1}\otimes\mathcal{Q}_{r,N+1} $ and $\iota_N^{(2)} : \V_N \to \V_{N+1}$ are defined in \eqref{eq-inclusion-AW-1} and \eqref{eq-def-iota-2} respectively.

Note that due to the $T_{N+1}(-K_{(N+1)})$ in the inclusion map $\iota_N$, an initially factorizable state $\ket{\Psi}_N \otimes \ket{a} \in \hH_N$ becomes entangled in $\hH_{N+1}$. In particular, consider the state $\ket{\widehat{\Omega}}_N \in \hH_N$ where
\begin{align}
    \ket{\widehat{\Omega}}_N \, =&\, \, \iota_{N-1}\circ \cdots \, \iota_1 \big( \ket{\widehat{\Omega}}_1 \big) \, ,\\
    \ket{\widehat{\Omega}}_1 \, =&\, \, T_1(-K_{(1)}) \ket{\lambda_1}\otimes\ket{0}_1 \in \hH_1 \, .
\end{align}
In this state, the entanglement between the $\V_N$ and $\mathcal{Q}_{\ell,N} \otimes \mathcal{Q}_{r,N}$ factors can grow as the cutoff is refined.

Next, we discuss the inclusion maps for algebras, $\gamma_N : \hA_N \to \hA_{N+1}$. Due to linearity, it is enough to define the action of $\gamma_N$ on $\mO_N \otimes \ket{a}\bra{a}_N$ where $\mO_N \in B(\mathcal{Q}_{\ell,N})$ and where we have dropped $\mathbf{1}_N \in B(\mathcal{Q}_{r,N})$ for the sake of brevity. The action of $\gamma_N$ is given by
\begin{align}
    \gamma_N\left( \mO_N \otimes \ket{a}\bra{a}_N\right):=&\big( \mO_N \otimes \ket{0}\bra{0}\big)_{N+1}  \otimes\ket{a-\lambda_{N+1}} \bra{a-\lambda_{N+1}}_{N+1} \label{eq-inclusion-hAN-1}\\
    +  &\big( \mO_N \otimes \ket{0}\bra{0}\big)_{N+1}  \otimes \ket{a-\lambda_{N+1} + h_{N+1}} \bra{a-\lambda_{N+1} + h_{N+1}}_{N+1} \nonumber\\
    +  &\big( \mO_N \otimes \ket{1}\bra{1}\big)_{N+1}  \otimes \ket{a+\lambda_{N+1}}\bra{a+\lambda_{N+1}}_{N+1} \nonumber\\
    +  &\big( \mO_N \otimes \ket{1}\bra{1}\big)_{N+1}  \otimes \ket{a+\lambda_{N+1} + h_{N+1}}\bra{a+\lambda_{N+1} + h_{N+1}}_{N+1}  \nonumber\, .
\end{align}
Again using the $T_{N+1}$ operator, we can write this equation as
\begin{align}
    \gamma_N \left(\mO_N \otimes \ket{a}\bra{a}_N\right):= T_{N+1}(-K_{(N+1)}) \Big( \gamma_N^{(1)}\big(\mO_N\big) \otimes \gamma_N^{(2)}\big(\ket{a}\bra{a}_N\big) \Big) T_{N+1}^\dagger(-K_{(N+1)}) \, ,
\end{align}
where $\gamma_N^{(1)} : B(\mathcal{Q}_{\ell,N}) \to B(\mathcal{Q}_{\ell,N+1})$ and $\gamma_N^{(2)} : B(\V_N) \to B(\V_{N+1})$ are defined in \eqref{eq-gammaN-1} and \eqref{eq-def-gamma-2} respectively.

In the following subsections, we will show that these inclusion maps lead to the desired limiting Hilbert space and algebra. Before we do this, we discuss a suitable choice of quantum numbers to represent the states in $\hH_N$.

\subsubsection{$\q_N$ operator: a suitable choice of quantum numbers}

A canonical choice of basis for $\hH_N$ is $\left\{ \ket{\{n\}}_{\mathcal{Q}_{\ell,N}} \otimes \ket{\{n'\}}_{\mathcal{Q}_{r,N}} \otimes \ket{\oA_N = a}_{\V_N} \right\}$ where $a\in\G_N$ are the eigenvalues of $\oA_N$, and $\{n\}$ denotes a bit string.
However, as we have seen in the previous subsection, the values of $a$ do not change independently under the inclusion maps. 
In fact, their change is conditioned on the state $\ket{n_{N+1}} \in \mathcal{Q}_\ell^{(N+1)}$. One consequence of this conditioned change in the value of $a$ was the entanglement between $[\V_N]$ and $[\mathcal{Q}_{\ell,N}\otimes\mathcal{Q}_{r,N}]$, which can become increasingly complicated under refinement. For this reason, we say that the eigenvalue of $\oA_N$ is not a `good quantum number' for describing our inductive limit.

A better label is suggested by combining the area coordinate with the modular energy. Since both $\epsilon_{\{n\}}$ and $a\in\G_N$ are integer multiples of $h_N$, their sum $a + \epsilon_{\{n\}}$ is also an integer multiple of $h_N$. However, the sum $a + \epsilon_{\{n\}}$ may not necessarily be an element of $\G_N$. We will allow this, and define
\begin{align}
    q \, = \, a + \epsilon_{\{n\}} \, .
\end{align}
We can think of $q$ as an eigenvalue of the operator
\begin{align}
    \q_N \, := \, \oA_N + K_N \, \in \, \hA_N \, . \label{eq-qtilde-def}
\end{align}
In particular,
\begin{align}
    \q_N\, \ket{\{n\}}_{\mathcal{Q}_{\ell,N}}\otimes\ket{\{n'\}}_{\mathcal{Q}_{r,N}}\otimes\ket{a}_{\V_N}
    \, = \, (a+\epsilon_{\{n\}})\, \ket{\{n\}}_{\mathcal{Q}_{\ell,N}}\otimes\ket{\{n'\}}_{\mathcal{Q}_{r,N}}\otimes\ket{a}_{\V_N} \, .
\end{align}
What's nice about $q$ is that its change under the embedding maps is independent of the newly added qubit: a shift in the area coordinate by $-\lambda_{N+1}Z_{(N+1)}$ cancels the addition of $+\lambda_{N+1}Z_{(N+1)}$ to the modular energy. The only remaining change is the grid refinement $q\mapsto q+\delta$, with $\delta\in\{0,h_{N+1}\}$, which vanishes in the limit.
For this reason, we say $q$ is a good quantum number for talking about our inductive limit.
We will now make this more precise.

Now note that for any choice of $(\{n\},\{n'\},a)$, the value of $q$ is uniquely determined. Similarly, given $(\{n\},\{n'\},q)$, we can uniquely determine $a=q-\epsilon_{\{n\}}$, provided that $q-\epsilon_{\{n\}}\in\G_N$. Thus we can label the same basis state by either $(\{n\},\{n'\},a)$ or $(\{n\},\{n'\},q)$. For brevity, we write
\begin{align}
    \ket{\{n\},\{n'\};q}_N \, := \,
    \ket{\{n\}}_{\mathcal{Q}_{\ell,N}}\otimes\ket{\{n'\}}_{\mathcal{Q}_{r,N}}\otimes
    \ket{a=q-\epsilon_{\{n\}}}_{\V_N} \, . \label{eq-qtilde-basis}
\end{align}
We emphasize that we are not applying a unitary transformation or changing the basis when going from one representation to another. Instead, we are merely using different labels (or quantum numbers) to write the same state. 
In fact, we should not think of $\hat{q}_N$ as an operator on its own factor. 
Indeed, the range of eigenvalues of $\hat{q}_N$ are $\{n\}$-dependent.
For fixed $\{n\}$ the possible values of $q$ lie in the \emph{shifted grid} $\G_N+\epsilon_{\{n\}}$. 

Next, we argue that even though both the eigenvalues of $\oA_N$ and $\q_N$ provide labels for the same basis states, the eigenvalues of $\q_N$ are good quantum numbers. To see this, we study the inclusion maps $\iota_N : \hH_N\to\hH_{N+1}$ in \eqref{eq-inclusion-hHN-1} and $\gamma_N : \hA_N\to\hA_{N+1}$ in \eqref{eq-inclusion-hAN-1} in this new representation.

Let us start with the inclusion maps $\iota_N : \hH_N \to \hH_{N+1}$. Rewriting \eqref{eq-inclusion-hHN-1} with the new labels gives
\begin{align}
    \iota_N\ket{\{n\},\{n'\};q}_N
    :=&\sum_{b=0}^{1}\sqrt{\frac{p_b^{(N+1)}}{2}}\Big(
    \ket{\{n\}b,\{n'\}b;q}_{N+1} +\ket{\{n\}b,\{n'\}b;q+h_{N+1}}_{N+1}\Big) \, ,
    \label{eq-inclusion-hHN-4}
\end{align}
where $p_0^{(N+1)}=p_{N+1}$, $p_1^{(N+1)}=1-p_{N+1}$, and $\{n\}b$ denotes the bit string obtained by appending $b$ to $\{n\}$. The reason for this simple expression is that, for each new-qubit branch, the new area and modular energy are
\begin{align}
    a_{N+1}=a-(1-2b)\lambda_{N+1}+\delta,
    \qquad
    \epsilon_{\{n\}b}=\epsilon_{\{n\}}+(1-2b)\lambda_{N+1},
\end{align}
where $\delta=0$ or $h_{N+1}$. Their sum is therefore
\begin{align}
    q_{\mathrm{new}}=a_{N+1}+\epsilon_{\{n\}b}=q+\delta \, . \label{eq-inclusion-hHN-3}
\end{align}
Thus, the inclusion map has a very simple form in the new representation: the qubit state is extended by $\ket{\lambda_{N+1}}$, while the $q$ label is refined into two adjacent half-intervals. Unlike the area coordinate $a$, the change in $q$ does not depend on the added qubit. 
Note again: strictly speaking, this is not a tensor-product factorization into an independent $q$ register at finite $N$, since the allowed values of $q$ depend on $\{n\}$. Nevertheless, the form of \eqref{eq-inclusion-hHN-4} makes it much easier to find the equivalence classes $[\ket{\Psi_N}]$, and hence, to identify the inductive limit Hilbert space $\hH=\overline{\bigcup_{N\ge1}[\hH_N]}$, as we will see in the following subsection. For this reason, we find that the eigenvalues of $\q_N$ are good quantum numbers.

Now we write the inclusion maps $\gamma_N:\hA_N\to\hA_{N+1}$ in \eqref{eq-inclusion-hAN-1} using $\q_N$ eigenvalues. We recall from \eqref{eq-general-hO-2} that an operator in $\hA_N$ is of the block-diagonal form where each block is labeled by the eigenvalues of the $\oA_N$ operator. This implies that any operator in $\hA_N$ commutes with $\q_N-K_N=\oA_N$, and hence a general operator in $\hA_N$ can be written as a linear combination of (ignoring $\mathbf{1}_N\in B(\mathcal{Q}_{r,N})$ for the sake of brevity)
\begin{align}
    E_N(\{n\},\{m\};q,q') \, := \,
    \ket{\{n\};q}_N\bra{\{m\};q'}_N \, , \label{eq-basis-operator}
\end{align}
where $\ket{\{n\};q}_N:=\ket{\{n\}}_{\mathcal{Q}_{\ell,N}}\otimes\ket{a=q-\epsilon_{\{n\}}}_{\V_N}$ and the allowed matrix units satisfy
\begin{align}
    q-\epsilon_{\{n\}} \, = \, q'-\epsilon_{\{m\}} \, = \, a\in\G_N \, . \label{eq-twisted-constraint}
\end{align}
This is simply the condition that the operator lies within one area block. In particular, for any $\{n\}$, $\{m\}$ and $a\in\G_N$, the choice $q=a+\epsilon_{\{n\}}$ and $q'=a+\epsilon_{\{m\}}$ satisfies this constraint \eqref{eq-twisted-constraint}. 
We emphasize that we do not require every pair of arbitrary $q,q'$ to satisfy it. It's just that all $E_N \in \hA_N$ do. 

By identifying the operator in \eqref{eq-basis-operator} with $\ket{\{n\}}\bra{\{m\}}\otimes\ket{a}\bra{a}$, we can rewrite the inclusion map in \eqref{eq-inclusion-hAN-1} as
\begin{align}
    \gamma_N\big(E_N(\{n\},\{m\};q,q')\big)
    \, = \, \sum_{b=0}^{1}\sum_{\delta\in\{0,h_{N+1}\}}
    E_{N+1}(\{n\}b,\{m\}b;q+\delta,q'+\delta) \, .
    \label{eq-inclusion-hAN-2}
\end{align}
Thus the inclusion map $\gamma_N$ also takes a particularly simple form in the new representation: the same new qubit label is added on the bra and ket, and both $q$ and $q'$ are shifted by the same amount $\delta$. In particular, the difference $q-q'=\epsilon_{\{n\}}-\epsilon_{\{m\}}$ is preserved, so the constraint in \eqref{eq-twisted-constraint} remains satisfied. We will use this simplification to identify the equivalence classes $[\mO_N]$ for various $\mO_N\in\hA_N$ and to show that the inductive limit algebra $\hA=\big(\bigcup_{N\ge1}[\hA_N]\big)''$ is the crossed-product algebra.

\subsubsection{Inductive limit Hilbert Space \texorpdfstring{$\widehat{\mathcal{H}}$}{H} and algebra \texorpdfstring{$\widehat{\mathcal{A}}$}{A}}

In this subsection, we study the inductive limits of the sequence $\hH_1 \subset \hH_2 \subset \cdots$ with the inclusion map $\iota_N$ in \eqref{eq-inclusion-hHN-4} and the sequence $\hA_1 \subset \hA_2 \subset \cdots$ with the inclusion map $\gamma_N$ in \eqref{eq-inclusion-hAN-2}.

We start with the inductive limit of the sequence $\hH_1 \subset \hH_2 \subset \cdots$ with the inclusion map $\iota_N$ in \eqref{eq-inclusion-hHN-4}. The inductive limit of this sequence is the Hilbert space $\hH$ which is defined as
\begin{align}
    \hH \, = \, \overline{\bigcup_{N\ge1} [\hH_N]} \, ,
\end{align}
where the completion is with respect to the norm. In the following, we show that this limit is $\hH = \h_\Omega \otimes L^2(\R)$, where $\h_\Omega$ is defined in \eqref{eq-Hoemga-def}. 

To make the inductive limit more concrete, we introduce a family of maps $F_N$ which represent the finite-dimensional states in the proposed limiting Hilbert space. The eigenvalue $q=a+\epsilon_{\{n\}}$ of $\q_N$ is a finite real number at each level $N$; it does not require us to define an infinite sum of modular energies. Using the normalized characteristic functions in \eqref{eq-dual-wavefunction}, we define
\begin{align}
    F_N\ket{\{n\},\{n'\};q}_N:= \big[\ket{\{n\}}_N\otimes\ket{\{n'\}}_N\big]_1
    \otimes \chi_{[q,\,q+h_N)} \, .
    \label{eq-FN-minimal}
\end{align}
Here $\chi_{[q,q+h_N)}$ is the normalized characteristic function on the interval $[q,q+h_N)$. For fixed $\{n\}$ and $\{n'\}$, different choices of $q$ correspond to different area labels and give orthogonal functions, while states with different qubit labels are also orthogonal. Thus $F_N$ is an isometric map from $\hH_N$ into $\h_\Omega\otimes L^2(\R)$.

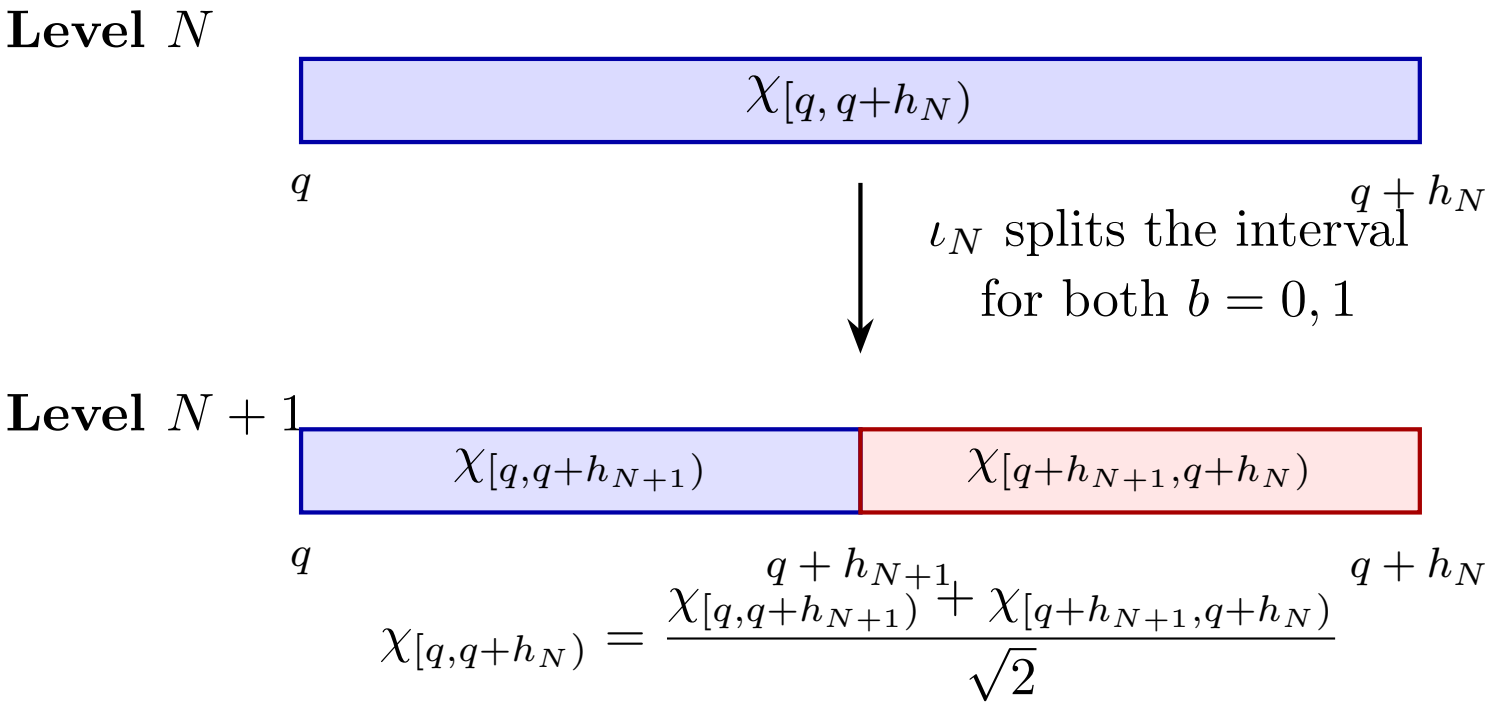
\begin{figure}[tbp]
    \centering
    \begin{tikzpicture}[x=1cm,y=1cm,>=Stealth,font=\small]
        \node[anchor=west,font=\footnotesize\bfseries] at (0.1,2.9) {Level $N$};
        \fill[blue!14] (2.2,2.15) rectangle (9.6,2.7);
        \draw[blue!65!black,thick] (2.2,2.15) rectangle (9.6,2.7);
        \node at (5.9,2.43) {$\chi_{[q,\,q+h_N)}$};
        \node[font=\scriptsize,anchor=north] at (2.2,2.08) {$q$};
        \node[font=\scriptsize,anchor=north] at (9.6,2.08) {$q+h_N$};
        \draw[->,thick] (5.9,1.88)--(5.9,0.75);
        \node[font=\footnotesize,align=center,anchor=west] at (6.2,1.32)
            {$\iota_N$ splits the interval\\for both $b=0,1$};
        \node[anchor=west,font=\footnotesize\bfseries] at (0.1,0.35) {Level $N+1$};
        \fill[blue!12] (2.2,-0.3) rectangle (5.9,0.25);
        \fill[red!10] (5.9,-0.3) rectangle (9.6,0.25);
        \draw[blue!65!black,thick] (2.2,-0.3) rectangle (5.9,0.25);
        \draw[red!65!black,thick] (5.9,-0.3) rectangle (9.6,0.25);
        \node[font=\footnotesize] at (4.05,-0.02) {$\chi_{[q,q+h_{N+1})}$};
        \node[font=\footnotesize] at (7.75,-0.02) {$\chi_{[q+h_{N+1},q+h_N)}$};
        \node[font=\scriptsize,anchor=north] at (2.2,-0.39) {$q$};
        \node[font=\scriptsize,anchor=north] at (5.9,-0.39) {$q+h_{N+1}$};
        \node[font=\scriptsize,anchor=north] at (9.6,-0.39) {$q+h_N$};
        \node[font=\footnotesize,align=center] at (5.9,-1.15)
            {$\displaystyle\chi_{[q,q+h_N)}=\frac{\chi_{[q,q+h_{N+1})}+\chi_{[q+h_{N+1},q+h_N)}}{\sqrt{2}}$};
    \end{tikzpicture}
    \caption{Interval refinement under $F_N$ in the fully discrete construction.
    For either new-qubit branch $b$, the refined $q$-labels are $q$ and $q+h_{N+1}$,
    independently of the modular-energy shift of that branch.
    The two normalized half-cell characteristic functions combine into the original interval;
    together with the Araki--Woods qubit embedding, this yields $F_{N+1}\iota_N=F_N$.
    This depicts one allowed $q$-cell, not a common $q$-grid at finite $N$.}
    \label{fig:finite-grid-refinement}
\end{figure}

The usefulness of this map is that it is compatible with the inclusion maps $\iota_N$. To see this, recall from \eqref{eq-inclusion-hHN-1} that the added qubit shifts the area label by the negative of its modular energy. These shifts cancel in $q$, so the two finer grid cells correspond to intervals whose left endpoints are $q$ and $q+h_{N+1}$. Since $h_{N+1}=h_N/2$, these two half-intervals combine into the original interval,
\begin{align}
    \chi_{[q,q+h_N)}
    =\frac{1}{\sqrt{2}}\left(
    \chi_{[q,q+h_{N+1})}
    +\chi_{[q+h_{N+1},q+h_N)}\right).
\end{align}
Figure~\ref{fig:finite-grid-refinement} shows the interval refinement for either new-qubit branch. The qubit factors simultaneously combine according to $\iota_N^{(1)}$. Consequently,
\begin{align}
    F_{N+1}\circ\iota_N=F_N. \label{eq-FN-compatible-minimal}
\end{align}
This is important for the following reason.
$F_N$ was a map $F_N: \hH_N \to \h_\Omega\otimes L^2(\R)$.
Now, because it's compatible with $\iota_N$, we can say the maps $F_N$ define a single map
\begin{align}
    F:\quad \bigcup_{N\ge1}[\hH_N] &\longrightarrow \h_\Omega\otimes L^2(\R) \, ,
    & F([\ket{\psi_N}]) &:= F_N\ket{\psi_N} \, . \label{eq-F-limit}
\end{align}
Since each $F_N$ is isometric, this map preserves inner products and extends uniquely to an isometric map $F:\hH\to\h_\Omega\otimes L^2(\R)$. In particular, $F$ is injective. 

What we'd like to show is that it is also surjective, so that the two Hilbert spaces can be identified. 
Note that because $\hH$ is complete, the image of $F$ is closed; therefore it is enough to show that this image is dense in $\h_\Omega\otimes L^2(\R)$.

\begin{theorem}
    The map $F$ defined above is a unitary isomorphism from $\hH$ to $\h_\Omega\otimes L^2(\R)$. Thus the inductive limit Hilbert space is $\hH = \h_\Omega \otimes L^2(\R)$. \label{theorem-ind-lim-H}
\end{theorem}
\begin{proof}
    As discussed above, it suffices to prove that $F$ is surjective.
    Since $F$ is isometric and $\hH$ is complete, its image is a closed subspace of $\h_\Omega\otimes L^2(\R)$. Thus, we need only show that this image is dense.

    One dense set in $\h_\Omega \otimes L^2(\R)$ is all finite linear combinations of states of the form $\ket{\Phi}\otimes\ket{f}$ where $\ket{\Phi}\in\h_\Omega$ and $f\in L^2(\R)$.
    In fact, a smaller dense set is given by finite linear combinations of states of this form, where $f$ is restricted to compactly supported grid step functions, and $\ket{\Phi}$ is restricted to vectors from $[\mathcal{Q}_{\ell,N}\otimes\mathcal{Q}_{r,N}]_1$ for $N$ finite but possibly arbitrarily large.

    This latter dense set is in the image of $F$.
    To see this, note that for sufficiently large $N$, each grid cell $[q,q+h_N)$ appearing in $f$ has a preimage under $F_N$ for every qubit configuration $\{n\}$, with area label $a=q-\epsilon_{\{n\}}$.
    Indeed, by Lemma \ref{lemma-spec-KN}, $|\epsilon_{\{n\}}|\leq\lceil N/2\rceil$, while the grid half-width is $2^N$.
    Since $f$ has compact support, $a\in\G_N$ for sufficiently large $N$.

    Hence the image of $F$ is dense, and therefore $F$ is surjective.
\end{proof}

Next, we discuss the inductive limit of the sequence $\hA_1 \subset \hA_2 \subset \cdots$ with the inclusion map $\gamma_N$ in \eqref{eq-inclusion-hAN-2}. Here we can use the same identification to understand the limiting operators. The maps $\gamma_N$ are compatible with the state inclusion maps, in the sense that
\begin{align}
    \gamma_N(\mO_N)\,\iota_N\ket{\psi_N}
    =\iota_N(\mO_N\ket{\psi_N}) \, , \qquad \mO_N\in\hA_N \, .
    \label{eq-algebra-state-compatibility}
\end{align}
This follows directly from the inclusion maps in \eqref{eq-inclusion-hHN-1} and \eqref{eq-inclusion-hAN-1}. As a result, an operator $\mO_N\in\hA_N$ defines an operator $[\mO_N]$ on the equivalence classes of states. More precisely, for $M\ge N$ we have
\begin{align}
    [\mO_N]\,[\ket{\psi_M}]
    =\big[\gamma_{M-1}\circ\cdots\circ\gamma_N(\mO_N)\,\ket{\psi_M}\big] \, .
    \label{eq-limit-operator-action}
\end{align}
Compatibility ensures that this action is well defined, and it extends to a bounded operator on $\hH$. Since Theorem \ref{theorem-ind-lim-H} identifies $\hH$ with $\h_\Omega\otimes L^2(\R)$ through the unitary map $F$, we can represent each limiting operator on this latter space by $F[\mO_N]F^{-1}$. For brevity, we continue to denote these representatives by $[\mO_N]$.

The inductive limit of the sequence of algebras is the von Neumann algebra $\hA$ which is defined, in this representation, as
\begin{align}
    \hA \, = \, \left(\bigcup_{N\ge1} [\hA_N]\right)'' \, .
\end{align}
Our next task is to identify which von Neumann algebra these represented operators generate. In the following, we show that $\hA = \A_\rtimes$, where $\A_\rtimes$ is the crossed-product algebra of the Type III$_1$ factor $\A$ defined in \eqref{eq-def-Alimit}. Unlike the Hilbert-space theorem, we now compare two algebras already acting on the same Hilbert space, so we prove the two inclusions directly.

To compare with the crossed-product, we first define the full modular Hamiltonian $L$ on $\h_\Omega$ using the finite-dimensional operators introduced above. Let $K'_N=\sum_{j=1}^N\lambda_j Z'_{(j)}$ act on the ``right'' qubits, and define
\begin{align}
    L_N \, = \, K_N\otimes\mathbf{1}_N-\mathbf{1}_N\otimes K'_N \, .
\end{align}
Recall that the state $\ket{\lambda_{N+1}}$ is a superposition of $\ket{00}$ and $\ket{11}$. Therefore $\lambda_{N+1}(Z_{(N+1)}-Z'_{(N+1)})$ annihilates this state. It follows that the unitaries $e^{itL_N}$ are compatible with the inclusion maps $\iota_N^{(1)}$, and define a unitary group on $\h_\Omega$ by
\begin{align}
    e^{itL}[\ket{\Psi_N}]_1 \, := \, [e^{itL_N}\ket{\Psi_N}]_1 \, . \label{eq-full-modular-flow-inductive}
\end{align}
This group is strongly continuous, so it has a self-adjoint generator, which we denote by $L$. Writing $\ket{\Omega}:=[\ket{\Omega}_N]_1$, this is the full modular Hamiltonian associated with $\A$ and the state $\ket{\Omega}$. In particular, for a matrix unit acting on the left qubits,
\begin{align}
    e^{itL}\big[\ket{\{n\}}\bra{\{m\}}_N\big]_1 e^{-itL}
    \, = \, e^{it(\epsilon_{\{n\}}-\epsilon_{\{m\}})}\big[\ket{\{n\}}\bra{\{m\}}_N\big]_1 \, .
    \label{eq-modular-flow-local-units}
\end{align}
Note that this construction does not require us to define an infinite sum of the $K_N$.

We now recall the definition of the crossed-product algebra
$\A_\rtimes$ acting on $\h_\Omega\otimes L^2(\R)$.
Let $\q$ and $\p$ be the position and momentum operators
on $L^2(\R)$, where $\p=-i\partial_q$.
Using the full modular Hamiltonian $L$ defined above,
the crossed-product algebra is
\begin{align}
    \A_\rtimes
    = \left(
        \left\{
        e^{-iL\p} a e^{iL\p}
        \,\middle|\, a\in\A
        \right\}
        \cup
        \left\{
        e^{it\q}
        \,\middle|\, t\in\R
        \right\}
      \right)'' \, ,
\end{align}
where $a\in\A$ acts on $\h_\Omega$, and we have suppressed
the identity operators on the other Hilbert space factors.
In other words, $\A_\rtimes$ is the von Neumann algebra
generated by the operators in $\A$, dressed by
modular-energy-dependent translations in the $q$ coordinate,
together with the operators $e^{it\q}$.

We now show that this algebra is precisely the inductive
limit algebra $\hA$.

\begin{theorem}
    Under the identification of Theorem \ref{theorem-ind-lim-H}, the von Neumann algebra $\hA$ is the same as the crossed-product of $\A$. That is, $\hA \, = \, \A_\rtimes \, .$ \label{theorem-ind-lim-A}
\end{theorem}
\begin{proof}
    As discussed above, the limiting algebra $\hA$ and the crossed-product $\A_\rtimes$ act on the same Hilbert space. We show that they are equal by proving both inclusions.

    {\bf Proving $\hA\subseteq\A_\rtimes$: } We recall from \eqref{eq-basis-operator} that any operator in $\hA_N$ is a linear combination of matrix units $E_N(\{n\},\{m\};q,q')$, for which $q-\epsilon_{\{n\}}=q'-\epsilon_{\{m\}}\in\G_N$. Under the identification $F$, the limiting representative of each such matrix unit is
    \begin{align}
        \big[E_N(\{n\},\{m\};q,q')\big]
        &=\big[\ket{\{n\}}\bra{\{m\}}_N\big]_1\otimes
          \int_0^{h_N}ds\,\ket{q+s}\bra{q'+s} \label{eq-basis-limit-minimal}\\
        &=\left(e^{-iL\p}\big[\ket{\{n\}}\bra{\{m\}}_N\big]_1
          e^{iL\p}\right)
          \left(\mathbf{1}\otimes\Pi_{[q',q'+h_N)}\right) \, .
    \end{align}
    Here we have used $q-q'=\epsilon_{\{n\}}-\epsilon_{\{m\}}$ and \eqref{eq-modular-flow-local-units}. Both factors in the second line belong to $\A_\rtimes$: the first is a dressed local operator, and the second is a bounded function of $\q$. Thus $[\hA_N]\subseteq\A_\rtimes$ for every $N$, and hence $\hA\subseteq\A_\rtimes$.

    {\bf Proving $\hA\supseteq\A_\rtimes$: } It suffices to show that $\hA$ contains the generators $e^{it\q}$ and $e^{-iL\p}a e^{iL\p}$ for all $t\in\R$ and $a\in\A$.

    We first note that the identity of $\hA_N$ is represented in the limiting Hilbert space by the projection
    \begin{align}
        J_N \, := \, \sum_{\{n\}}\big[\ket{\{n\}}\bra{\{n\}}_N\big]_1
           \otimes\Pi_{[-2^N+\epsilon_{\{n\}},\,2^N+\epsilon_{\{n\}})} \, .
           \label{eq-cutoff-JN-minimal}
    \end{align}
    By Lemma \ref{lemma-spec-KN}, $|\epsilon_{\{n\}}|\le\lceil N/2\rceil$, while the grid half-width grows as $2^N$. Thus $J_N$ acts as the identity on wavefunctions with compact $q$ support for sufficiently large $N$. Since these are dense and $\|J_N\|\le1$, we have $J_N\to\mathbf{1}$ in SOT.

Now $e^{it\q_N}\in\hA_N$, because
$\q_N=\oA_N+K_N$ is block diagonal in the area
eigenvalues. Under the identification $F$, its
limiting representative acts on each interval
$[q,q+h_N)$ by multiplication by the constant
$e^{itq}$. On the other hand, $e^{it\q}$ acts
on a wavefunction $f(y)\in L^2(\R)$ by
multiplication by $e^{ity}$. Since
$|y-q|<h_N$ on each interval, we have
\begin{align}
    |e^{itq}-e^{ity}|\le |t|h_N.
\end{align}
This bound holds uniformly over all intervals,
so the operator norm of the difference satisfies
\begin{align}
    \big\|[e^{it\q_N}]-e^{it\q}J_N\big\|
    \le |t|h_N \, .
\end{align}
Since $h_N\to0$ and $J_N\to\mathbf{1}$
strongly, we obtain
$[e^{it\q_N}]\to e^{it\q}$ in SOT.
Hence $e^{it\q}\in\hA$.

    Next, consider a local operator $a\in[B(\mathcal{Q}_{\ell,M})]_1\subset\A$, acting on the first $M$ left qubits. For $N\ge M$, let $a_N\in B(\mathcal{Q}_{\ell,N})$ be its extension by the identity to the remaining left qubits. Using \eqref{eq-basis-limit-minimal} and summing over the area eigenvalues, we find
    \begin{align}
        [a_N\otimes\mathbf{1}_{\V_N}]
        \, = \, e^{-iL\p}a e^{iL\p}\,J_N \, .
    \end{align}
    The left-hand side belongs to $\hA$, and the right-hand side converges strongly to $e^{-iL\p}a e^{iL\p}$. Thus these dressed local operators belong to $\hA$. Since the local algebras generate $\A$ as a von Neumann algebra, and $\hA$ is strongly closed, the same holds for every $a\in\A$.

    We have shown that both kinds of generators of $\A_\rtimes$ belong to $\hA$, so $\A_\rtimes\subseteq\hA$. Combining the two inclusions, we conclude that $\hA=\A_\rtimes$.
\end{proof}

\subsection{The trace on the fully finite algebras}\label{sec:fully-finite-trace}

As in Section~\ref{sec:continuum-trace}, each algebra $\hA_N$ admits many traces, obtained by assigning positive weights to its central sectors. We can now identify a distinguished family that is compatible with our embeddings. Recall that an operator in $\hA_N$ has the form $\widehat{\mO}_N=\bigoplus_{a\in\G_N}(\mO_N^{(a)}\otimes\mathbf{1}_N)$. Define
\begin{align}
    \widehat\tau_N(\widehat{\mO}_N)
    &:= \frac{e^{h_N}-1}{Z_N}
       \sum_{a\in\G_N}e^a\,
       \operatorname{Tr}_{\mathcal Q_{\ell,N}}\mO_N^{(a)},
       \qquad
       Z_N:=\operatorname{Tr}_{\mathcal Q_{\ell,N}}e^{-K_N}
       =\prod_{j=1}^N2\cosh\lambda_j,
       \label{eq:fully-finite-trace}
\end{align}
initially for positive operators. This is a faithful trace on each finite-dimensional algebra. The factor $e^{h_N}-1$ is the integral of the exponential weight over a grid interval, while $Z_N$ accounts for our convention in this section that $K_N$ omits the additive normalization of the modular Hamiltonian.

The family is exactly compatible with the inclusions. Indeed, applying \eqref{eq-inclusion-hAN-1} to an operator supported in the sector $a$ gives two refined intervals for each eigenvalue $(1-2b)\lambda_{N+1}$ of the newly added modular Hamiltonian. Consequently,
\begin{align}
    &\widehat\tau_{N+1}\!\left(\gamma_N\big(\mO_N\otimes\ket{a}\bra{a}_N\big)\right)
    \nonumber\\
    &\quad=\frac{e^{h_{N+1}}-1}{Z_{N+1}}\,e^a
       \sum_{b=0}^1e^{-(1-2b)\lambda_{N+1}}
       \left(1+e^{h_{N+1}}\right)
       \operatorname{Tr}_{\mathcal Q_{\ell,N}}\mO_N
    \nonumber\\
    &\quad=\frac{e^{h_N}-1}{Z_N}\,e^a
       \operatorname{Tr}_{\mathcal Q_{\ell,N}}\mO_N
     =\widehat\tau_N\big(\mO_N\otimes\ket{a}\bra{a}_N\big),
     \label{eq:fully-finite-trace-compatibility}
\end{align}
where we used $h_N=2h_{N+1}$ and $Z_{N+1}=Z_N(2\cosh\lambda_{N+1})$. By linearity, $\widehat\tau_{N+1}\circ\gamma_N=\widehat\tau_N$ on all of $\hA_N$.

Moreover, these are precisely the restrictions of the canonical crossed-product trace. To see this, consider the projection $P_{\{n\},a}=\ket{\{n\}}\bra{\{n\}}\otimes\mathbf{1}_N\otimes\ket{a}\bra{a}_N$. Under the limiting identification $F$, its representative is $[\ket{\{n\}}\bra{\{n\}}]_1\otimes\Pi_{[a+\epsilon_{\{n\}},\,a+\epsilon_{\{n\}}+h_N)}$. Using \eqref{eq:cp_tr} and the reference-state probability $e^{-\epsilon_{\{n\}}}/Z_N$, we find
\begin{align}
    \tau_\rtimes\big(F[P_{\{n\},a}]F^{-1}\big)
    &=\frac{e^{-\epsilon_{\{n\}}}}{Z_N}
      \int_{a+\epsilon_{\{n\}}}^{a+\epsilon_{\{n\}}+h_N}
          e^q\,dq
      =\frac{e^{h_N}-1}{Z_N}\,e^a
      =\widehat\tau_N(P_{\{n\},a}).
      \label{eq:fully-finite-trace-canonical}
\end{align}
Since these projections determine a trace on each matrix block, the agreement holds for all positive finite-level operators. Thus the compatible family \eqref{eq:fully-finite-trace} extends to the canonical trace on the Type $\mathrm{II}_\infty$ limiting algebra. Moreover, this is the only compatible family, up to normalization, whose induced trace extends to a faithful normal semifinite trace on the limit: any other such family would define a second, inequivalent trace on the Type $\mathrm{II}_\infty$ factor. The same calculation applies to the dyadic coefficients used in the generalization below.

\subsection{General Sequence of \texorpdfstring{$\lambda_j$}{λj}}

In the previous subsections, we considered the particular sequence of $\lambda_j$ in \eqref{eq-lambda-choice1}--\eqref{eq-lambda-choice2}. Our choice ensured that the modular energies were integer multiples of $h_N=2^{-N}$ and grew at most linearly with $N$. These properties were convenient for our construction, but we now argue that they are not necessary. In particular, our method applies to any sequence $\{\lambda_j\}$ defining a Type III$_1$ algebra of the Araki--Woods form considered above.

First, we can accommodate arbitrarily large modular energies simply by choosing wider grids. Instead of $\G_N=[-2^N,2^N)\cap h_N\mathbb{Z}$, let
\begin{align}
    \G_N=[-R_N,R_N)\cap h_N\mathbb{Z},
\end{align}
where $R_N$ is a multiple of $h_N$, and the half-widths $R_N$ are chosen sufficiently large that
\begin{align}
    R_{N+1}>R_N+|\tilde\lambda_{N+1}|+h_{N+1},
    \qquad R_N-\sum_{j=1}^N|\tilde\lambda_j|\longrightarrow\infty.
    \label{eq-general-grid-width}
\end{align}
Here $\tilde\lambda_j$ denotes the modified modular energy defined below. Such a choice is always possible. The first condition ensures that the shifts in the inclusion maps remain within the finer grid, while the second ensures that the finite-level cutoff projections still converge strongly to the identity. Thus, the proofs of the preceding subsection apply with $R_N$ replacing $2^N$.

The remaining issue is that the $\lambda_j$ need not be integer multiples of the lattice spacing. To fix this, we define a modified sequence
\begin{align}
    \tilde\lambda_j=2^{-j}\lfloor 2^j\lambda_j\rfloor \, .
\end{align}
For $j\le N$, every $\tilde\lambda_j$ is an integer multiple of $h_N$. Moreover,
\begin{align}
    |\lambda_j-\tilde\lambda_j|<2^{-j},
    \qquad \sum_{j=1}^\infty|\lambda_j-\tilde\lambda_j|<\infty.
    \label{eq-general-lambda-summable}
\end{align}
We can therefore apply the preceding construction to the sequence $\{\tilde\lambda_j\}$.

We will now show that the crossed-product algebra obtained for qubits with $\tilde\lambda_j$ is the same as the crossed-product algebra from qubits with $\lambda_j$, up to isomorphism. To distinguish the two constructions, let $\A^{(\lambda)}$ denote the Araki--Woods algebra constructed from the original sequence, with reference vector $\ket{\Omega^{(\lambda)}}=\bigotimes_{j\ge1}\ket{\lambda_j}$. Similarly, let $\A^{(\tilde\lambda)}$ and $\ket{\Omega^{(\tilde\lambda)}}=\bigotimes_{j\ge1}\ket{\tilde\lambda_j}$ denote the algebra and reference vector associated with the modified sequence. At this point, the two reference vectors are defined in their respective infinite tensor-product Hilbert spaces. Our first task is to identify these representations.

Let $p_j$ be the probabilities defined for $\lambda_j$ using \eqref{eq-AW-probs}, and let $\tilde p_j$ be the corresponding probabilities for $\tilde\lambda_j$. On the $j$-th left qubit, define
\begin{align}
    O_j=\sqrt{\frac{\tilde p_j}{p_j}}\ket{0}\bra{0}
       +\sqrt{\frac{1-\tilde p_j}{1-p_j}}\ket{1}\bra{1} \, .
\end{align}
The purpose of $O_j$ is to change the Schmidt coefficients of the $j$-th entangled qubit pair while acting only on the left qubit. Indeed,
\begin{align}
    (O_j\otimes\mathbf{1})\ket{\lambda_j}
    &=\sqrt{\tilde p_j}\ket{00}+\sqrt{1-\tilde p_j}\ket{11}
     =\ket{\tilde\lambda_j} \, .
\end{align}
Each $O_j$ is positive and invertible. We now want to show that the product of all these operators is also well-defined and invertible. This is where the summability in \eqref{eq-general-lambda-summable} becomes important.

To see this, write $p(\lambda)=e^{-\lambda}/(2\cosh\lambda)$. We have
\begin{align}
    \frac{d}{d\lambda}\log p(\lambda)
       &=-1-\tanh\lambda, &
    \frac{d}{d\lambda}\log(1-p(\lambda))
       &=1-\tanh\lambda \, .
\end{align}
Both derivatives have absolute value at most $2$, independently of $\lambda$. Therefore, if $\delta_j:=|\lambda_j-\tilde\lambda_j|$, the mean value theorem gives
\begin{align}
    \left|\log\sqrt{\frac{\tilde p_j}{p_j}}\right|
        \le\delta_j,\qquad
    \left|\log\sqrt{\frac{1-\tilde p_j}{1-p_j}}\right|
        \le\delta_j.
\end{align}
In other words, both eigenvalues of $O_j$ lie between $e^{-\delta_j}$ and $e^{\delta_j}$. The same is true of the eigenvalues of $O_j^{-1}$, so
\begin{align}
    \|O_j-\mathbf{1}\|,\ \|O_j^{-1}-\mathbf{1}\|
      \le e^{\delta_j}-1\le C\delta_j,
\end{align}
where $C$ is independent of $j$, since $\delta_j<2^{-j}$. Thus the operators $O_j$ approach the identity sufficiently quickly that the sum of these errors is finite.

More precisely, let $S=\sum_{j=1}^\infty\delta_j<\infty$ and consider the partial products $O_{(N)}=\prod_{j=1}^N O_j$. Since the factors act on different qubits, they commute, and the bounds above imply
\begin{align}
    e^{-S}\mathbf{1}\le O_{(N)}\le e^S\mathbf{1},\qquad
    \|O_{(M)}-O_{(N)}\|
    \le e^S\left(e^{\sum_{j=N+1}^M\delta_j}-1\right)
    \quad (M>N).
\end{align}
The right-hand side tends to zero as $N\to\infty$, so $O_{(N)}$ converges in operator norm to an operator $O$. Moreover, the uniform lower bound $O\ge e^{-S}\mathbf{1}$ shows that $O$ is invertible, with bounded inverse. Since every $O_{(N)}$ belongs to the left algebra $\A^{(\lambda)}$, so do $O$ and $O^{-1}$.

To understand the significance of this operator, note that
\begin{align}
    O_{(N)}\ket{\Omega^{(\lambda)}}
    =\left(\bigotimes_{j=1}^N\ket{\tilde\lambda_j}\right)
     \otimes\left(\bigotimes_{j>N}\ket{\lambda_j}\right) \, .
\end{align}
Since $O_{(N)}\to O$ in operator norm, the vectors on the right converge in the original Hilbert space to $O\ket{\Omega^{(\lambda)}}$. For any local left-qubit operator $a$, its expectation value in this limiting vector agrees with the expectation value computed from the modified product state $\ket{\Omega^{(\tilde\lambda)}}$: one need only take $N$ large enough to include the qubits on which $a$ acts. Thus we can identify the modified reference vector with
\begin{align}
    \ket{\Omega^{(\tilde\lambda)}}
    \ \longleftrightarrow\ O\ket{\Omega^{(\lambda)}} \, .
\end{align}
Furthermore, since $O$ is invertible and belongs to $\A^{(\lambda)}$, the vector $O\ket{\Omega^{(\lambda)}}$ is cyclic and separating for the same algebra. Indeed, $\A^{(\lambda)}O=\A^{(\lambda)}$ implies cyclicity, while $aO\ket{\Omega^{(\lambda)}}=0$ implies $aO=0$ and hence $a=0$, establishing separation. The agreement of the local expectation values then identifies the cyclic representations of the two product states. Under this unitary identification, $\A^{(\tilde\lambda)}$ and $\A^{(\lambda)}$ are the same represented von Neumann algebra. In particular, the dyadic approximation does not change the underlying factor up to isomorphism.

There is one final point. 
So far we have established that the Araki--Woods algebras are the same, but not their crossed-product.
For this, we need to show that their modular crossed-products are isomorphic.
This follows from the fact that modular crossed-products associated with different faithful normal states are isomorphic \cite{takesakiTheoryOperatorAlgebras2003}.
We can explain this in more detail as follows.

It is not a priori obvious that the modular actions will agree.
Indeed, on the first left qubit, the operator $\ket{0}\bra{1}$ transforms as $e^{2it\lambda_1}\ket{0}\bra{1}$ for the original modular action, but as $e^{2it\tilde\lambda_1}\ket{0}\bra{1}$ for the modified one. We therefore show that the two actions differ only by a unitary cocycle inside the algebra.

Consider the operator
\begin{align}
    D=\sum_{j=1}^\infty(\tilde\lambda_j-\lambda_j)Z_{(j)}
      \in\A^{(\lambda)} \, .
\end{align}
This sum converges in operator norm by \eqref{eq-general-lambda-summable}. For a local operator $a\in B(\mathcal{Q}_{\ell,N})$, let $\sigma_t(a)=e^{itK_N}ae^{-itK_N}$ and define $\tilde\sigma_t$ analogously using $\tilde K_N$. Since $D$ is the difference of these modular Hamiltonians on every local algebra, we obtain
\begin{align}
    \tilde\sigma_t(a)=u_t\,\sigma_t(a)\,u_t^\dagger,
    \qquad u_t:=e^{itD} \, .
\end{align}
Also, $D$ is invariant under $\sigma_t$, because it is a sum of $Z$ operators which commute with all the finite $K_N$. Thus $u_{s+t}=u_s\sigma_s(u_t)$, which is the cocycle relation. If $U_t$ implements $\sigma_t$ in the crossed-product, then $\tilde U_t=u_tU_t$ implements $\tilde\sigma_t$. Indeed, the cocycle relation gives
\begin{align}
    \tilde U_s\tilde U_t
       =u_s\sigma_s(u_t)U_{s+t}
       =u_{s+t}U_{s+t}
       =\tilde U_{s+t} \, .
\end{align}
Because $u_t\in\A^{(\lambda)}$, either family of implementing unitaries can be recovered from the other together with the algebra. Hence the two crossed-products are isomorphic. We conclude that our construction works for any sequence $\{\lambda_j\}$ of the type considered here, without requiring the special choice \eqref{eq-lambda-choice1}--\eqref{eq-lambda-choice2}.

\section{Discussion}\label{sec:discussion}

We have constructed a Type $\mathrm{II}_\infty$ crossed-product von Neumann factor as the inductive limit of finite-dimensional algebras with non-trivial centers, of the kind that arise in models of regulated gravity. Our construction builds on the Araki--Woods construction of a Type $\mathrm{III}_1$ factor, but introduces an area-like degree of freedom and embedding maps that shift this coordinate by the modular energy of newly added qubits. The mathematical lesson is that the algebras at each finite cutoff do not by themselves determine the continuum algebra: how their operators are identified across cutoffs is also crucial. In particular, an operator that is central at one level need not commute with the new operators at the next. Its image survives the limit without remaining central, allowing the non-trivial centers of the finite algebras to give way to a factor.

These embedding maps have a suggestive physical interpretation. As the cutoff is lowered and additional matter degrees of freedom are resolved, their modular energy is counted explicitly, separately from the area-like operator, while the regulated area-like contribution changes to compensate. The combination $q=x+K$ has a well-defined continuum limit, even though its two terms separately depend on the cutoff: it is exactly preserved in the continuous-area construction, while in the fully finite construction the residual changes due to grid refinement vanish as the grid spacing tends to zero. This also illustrates a useful way to approach the inductive limit: look for quantities that are exactly compatible under refinement, or whose finite-level representatives converge to the same limiting object. In our construction these include not only $q$, but also a compatible ($N$-independent) family of finite-level traces, which becomes the canonical Type $\mathrm{II}$ trace in the limit, and the density matrices defined with respect to these traces. Their entropy is a generalized entropy that does not depend on the cutoff, even though its area-like and bulk contributions separately do. The model thus provides a concrete connection between the area operators familiar from finite-dimensional holographic codes and the factor algebras of continuum semiclassical gravity.

An important open question is what determines the embedding maps in a microscopic theory. Here we have chosen them with the desired algebraic limit in mind, and found that they admit a natural physical interpretation. Ideally, however, the embeddings themselves would follow from some physical principle, such as local constraints, with the crossed-product algebra emerging as a consequence. 
This motivates several directions for future work.

One is to find a simpler, more uniform inductive system in which the finite-level Hilbert spaces are tensor powers of a fixed local Hilbert space, $\mathcal H_N=\mathfrak h^{\otimes N}$, with a natural embedding at each step. In our present construction, the qubit degrees of freedom and the discretized area-like register must be refined together, with carefully chosen maps relating them. It would be useful to know how the same crossed-product limit, and in particular the disappearance of the center and the emergence of the trace, can arise from a more elementary tensor-product structure. Such a formulation might also be more natural for tensor-network models.

A second direction is to realize the construction in a concrete lattice system with local constraints. For example, one could ask whether a constrained lattice model can have a half-space algebra whose continuum limit is the Type $\mathrm{II}$ crossed-product studied here. In gauge-theory-like systems, constraints can produce central operators associated with the boundary of a region \cite{Casini:2013rba,Donnelly:2014fua,DonnellyFreidel:2016}. It would be interesting to understand whether a suitable refinement of such a model could produce embedding maps of the kind studied here, and the corresponding transition from a non-trivial center to a factor, directly from the constraints or some other physical principle. This would move the construction beyond an algebraic toy model and toward a local realization of the operator algebras relevant to semiclassical gravity.

\section*{Acknowledgements}
The authors would like to thank Gracemarie Bueller, Oliver DeWolfe, Mert Okyay, Rudolph Rodriguez, and Jacob Sitison for useful discussion.
This work was supported by the Heising-Simons Foundation under Grant 2024-4848.

\section*{AI statement}
OpenAI's ChatGPT (GPT-6) was used in checking the proofs, and in many cases provided simpler proofs that the authors then human-verified and used instead of previous, less streamlined proofs, in particular the proof of Proposition \ref{prop:unique-compatible-trace}.
The authors also used GPT-6 and Anthropic's Claude Opus 5.5 for editing, cross-checking, and figure making. In addition, Claude Opus 5.5 suggested and drafted Section~\ref{sec:continuum-entropy} and GPT-6 drafted Appendix~\ref{app:vNA} and Appendix~\ref{app:notation}, each of which the authors then verified.

\appendix
\section{Review of von Neumann algebras}\label{app:vNA}

We briefly review the terminology used throughout this paper; for a more detailed introduction, see \cite{Sorce:2023fdx}. Let $\mathcal H$ be a Hilbert space and $B(\mathcal H)$ the algebra of bounded operators on it. For any set $S\subseteq B(\mathcal H)$, its \emph{commutant} is
\begin{equation}
    S':=\{b\in B(\mathcal H)\mid ba=ab\ \text{for every }a\in S\}.
\end{equation}
A \emph{von Neumann (vN) algebra} $\mathcal A\subseteq B(\mathcal H)$ is a unital $*$-subalgebra (closed under adjoints) that equals its \emph{double commutant}, $\mathcal A=\mathcal A''$. By the von Neumann double commutant theorem, this is equivalent to requiring $\mathcal A$ to be closed in the weak operator topology (WOT): if a net $a_\alpha\in\mathcal A$ converges to $a$ in the sense that $\langle\phi|a_\alpha|\psi\rangle\to\langle\phi|a|\psi\rangle$ for every $|\phi\rangle,|\psi\rangle\in\mathcal H$, then $a\in\mathcal A$. Consequently, for a set of operators closed under adjoints, the notation $S''$ means the smallest vN algebra containing $S$ and the identity. We also use the strong operator topology (SOT), for which $a_\alpha\to a$ means $\|(a_\alpha-a)|\psi\rangle\|\to0$ for every $|\psi\rangle$.

The \emph{center} of $\mathcal A$ is $\mathcal Z(\mathcal A):=\mathcal A\cap\mathcal A'$, and $\mathcal A$ is a \emph{factor} if $\mathcal Z(\mathcal A)=\mathbb C\mathbf1$. Finite-dimensional vN algebras have the direct-sum structure in \eqref{eq:finite_alg}; their centers distinguish the direct-sum sectors. A general vN algebra need not be a factor; under standard separability assumptions it can be decomposed into a direct integral of factors. A factor is called \emph{hyperfinite} if it is the weak closure of an increasing family of finite-dimensional subalgebras. The classification into Types $\mathrm I$, $\mathrm{II}$ and $\mathrm{III}$ is most simply stated for factors.

The classification can be phrased in terms of \emph{projections}. A projection $P\in\mathcal A$ satisfies $P=P^\dagger=P^2$. Two projections $P,Q\in\mathcal A$ are \emph{equivalent}, written $P\sim Q$, if there is a \emph{partial isometry} $v\in\mathcal A$ with $v^\dagger v=P$ and $vv^\dagger=Q$. Thus $P$ and $Q$ describe subspaces that can be mapped into one another by an operator in the algebra. A nonzero projection $P$ is \emph{minimal} if it has no nonzero proper subprojection in $\mathcal A$. A projection $P$ is \emph{finite} if it is not equivalent to any proper subprojection $Q<P$; otherwise it is \emph{infinite}. (In particular, the zero projection is finite.) These are algebraic notions: a finite projection need not project onto a finite-dimensional subspace of $\mathcal H$.

For factors, the three types can now be characterized as follows:
\begin{itemize}
    \item \textbf{Type $\mathrm I$:} There exist nonzero minimal projections. A Type $\mathrm I$ factor is isomorphic to $B(\mathcal K)$ for some Hilbert space $\mathcal K$; $\dim\mathcal K=n$ and $\dim\mathcal K=\infty$ give Types $\mathrm I_n$ and $\mathrm I_\infty$, respectively.
    \item \textbf{Type $\mathrm{II}$:} There are no nonzero minimal projections, but there are nonzero finite projections. In Type $\mathrm{II}_1$, the identity is finite; in Type $\mathrm{II}_\infty$, the identity is infinite.
    \item \textbf{Type $\mathrm{III}$:} There are no nonzero finite projections. Type $\mathrm{III}_1$, encountered in continuum quantum field theory, is a subtype distinguished by finer modular-theoretic properties that we will not need here.
\end{itemize}
In particular, ``finite-dimensional'' should not be confused with ``finite'' in the projection-theoretic sense: a Type $\mathrm{II}_1$ factor is infinite-dimensional but has a finite identity projection.

A related distinction concerns \emph{traces} and density matrices. A trace on $\mathcal A$ is an additive, positively homogeneous function $\tau:\mathcal A_+\to[0,\infty]$ satisfying $\tau(v^\dagger v)=\tau(vv^\dagger)$ for $v\in\mathcal A$. We are particularly interested in traces that are \emph{faithful} ($\tau(a)=0$ for $a\geq0$ only if $a=0$), \emph{normal} (preserve suprema of increasing nets of positive operators), and \emph{semifinite} (every nonzero positive operator dominates a nonzero positive operator of finite trace). Type $\mathrm I$ and Type $\mathrm{II}$ factors admit such traces, unique up to an overall positive constant. In Type $\mathrm{II}_1$ one has $\tau(\mathbf1)<\infty$, while in Type $\mathrm{II}_\infty$ one has $\tau(\mathbf1)=\infty$. Type $\mathrm{III}$ factors admit no faithful normal semifinite trace.

Given such a trace, a positive $\rho\in\mathcal A$ with $\tau(\rho)=1$ plays the role of a density matrix, assigning expectation values $\omega_\rho(a)=\tau(\rho a)$. More generally, normal states may have unbounded densities \emph{affiliated} with $\mathcal A$, meaning their spectral projections belong to $\mathcal A$. Type $\mathrm{II}$ factors have no \emph{normal pure states}, although they admit trace-based density matrices. Type $\mathrm{III}$ factors still have normal states, but no analogous density matrices defined using a faithful normal semifinite trace.

\section{Table of notation}\label{app:notation}

We collect the main notation used in the paper. Unless indicated otherwise, $N$ denotes a finite resolution (or ``level'') and $j$ labels a qubit pair. Superscripts $(1)$ and $(2)$ identify the Araki--Woods and grid embeddings, respectively; embeddings without these superscripts include the area-like degree of freedom from Section \ref{sec:continuum_area}. Some symbols, especially $\mathcal H_N$, $\mathcal A_N$, and $F_N$, are reused in different constructions, as indicated below.

{\small
\setlength{\tabcolsep}{5pt}
\renewcommand{\arraystretch}{1.12}
\setlength{\LTleft}{0pt}
\setlength{\LTright}{0pt}
\begin{longtable}{|>{\centering\arraybackslash}m{0.27\textwidth}|>{\raggedright\arraybackslash}m{0.62\textwidth}|}
\hline
\textbf{Symbol} & \textbf{Meaning} \\
\hline
\endfirsthead
\hline
\textbf{Symbol} & \textbf{Meaning (continued)} \\
\hline
\endhead
\multicolumn{2}{|l|}{\textbf{General inductive limits (Section~\ref{sec:indlimit})}} \\
\hline
$\mathcal H_N$, $\mathcal A_N$ & Hilbert space and represented von Neumann algebra at resolution $N$; their concrete definitions depend on the construction. \\
\hline
$\iota_N$, $\gamma_N$ & Isometric embedding of states and compatible $*$-homomorphism of operators from level $N$ to $N+1$. \\
\hline
$\iota_{NM}$, $\gamma_{NM}$ & Compositions of successive embedding maps from level $N$ to $M$. \\
\hline
$[\ket{\psi_N}]$, $[a_N]$ & Equivalence classes of finite-level states or operators under the relevant embeddings. \\
\hline
$\mathcal H$, $\mathcal A$ & Inductive-limit Hilbert space and represented vN algebra (respectively completed in norm and closed under double commutants). \\
\hline
$S'$, $S''$; $\mathcal Z(\mathcal A)$ & Commutant, double commutant, and center $\mathcal A\cap\mathcal A'$; see Appendix~\ref{app:vNA}. \\
\hline
$\bar\otimes$ & Spatial tensor product of von Neumann algebras, including weak-operator closure. \\
\hline
\multicolumn{2}{|l|}{\textbf{Araki--Woods qubit system (Section~\ref{sec:Araki-Woods})}} \\
\hline
$\mathcal Q_\ell^{(j)}$, $\mathcal Q_r^{(j)}$ & Left and right Hilbert spaces for the $j$th qubit pair; $\ell,r$ always distinguish the two sides. \\
\hline
$\mathcal Q_{\ell,N}$, $\mathcal Q_{r,N}$ & Tensor products of the first $N$ left or right qubits. \\
\hline
$\mathcal Q_N$ & Hilbert space of the first $N$ left--right qubit pairs, $\mathcal Q_{\ell,N}\otimes\mathcal Q_{r,N}$ (with factors reordered). \\
\hline
$\mathcal A_\ell^N$, $\mathcal A_\ell$ & Algebra acting on the first $N$ left qubits, and its Araki--Woods inductive-limit algebra. \\
\hline
$\ket{\phi_j}$, $\ket{\lambda_j}$ & Two notations for the entangled reference state of the $j$th qubit pair, used in Sections~\ref{sec:Araki-Woods}--\ref{sec:fully_finite}. \\
\hline
$\lambda_j$, $\rho_j$ & Entanglement parameter of pair $j$ and its reduced density matrix on the left qubit. \\
\hline
$\ket\Omega$, $\mathcal H_\Omega$ & Infinite-chain reference vector and the associated Araki--Woods Hilbert space. \\
\hline
$\iota_N^{(1)}$, $\gamma_N^{(1)}$ & Araki--Woods embeddings: append a reference pair to states and an identity to operators. \\
\hline
$[\ket{\psi_N}]_1$, $[a_N]_1$ & Equivalence classes defined using only the Araki--Woods embeddings $(1)$, rather than the area-dependent embeddings. \\
\hline
$K_{(j)}$, $K_N$ & One-sided (left) modular energies, $K_N=\sum_{j=1}^N K_{(j)}$; the additive normalization is included in Section~\ref{sec:continuum_area} and omitted in Section~\ref{sec:fully_finite}. \\
\hline
$L_N$, $L$ & Partial and full (two-sided) modular Hamiltonians; $L$ generates modular flow on $\mathcal H_\Omega$. \\
\hline
\multicolumn{2}{|l|}{\textbf{Continuous-area construction (Section~\ref{sec:continuum_area})}} \\
\hline
$\hat x$, $\hat p$ & Central area-like coordinate at fixed cutoff and its conjugate momentum on $L^2(\mathbb R)_x$, with $[\hat x,\hat p]=i$. \\
\hline
$\mathcal H_N$, $\mathcal A_N$ & Here $\mathcal H_N=\mathcal Q_N\otimes L^2(\mathbb R)_x$ and $\mathcal A_N=\mathcal A_\ell^N\bar\otimes L^\infty(\mathbb R)_x$. \\
\hline
$\hat q_N$, $\hat q$ & $\hat q_N=\hat x+K_N$, exactly compatible under the continuous-area embeddings; $\hat q$ is its limiting position operator. \\
\hline
$F_N$, $F$ & Isometric identification of a level-$N$ state with $\mathcal H_\Omega\otimes L^2(\mathbb R)_q$, and the resulting unitary identification in the limit. \\
\hline
$\jmath_N$ & Natural Araki--Woods inclusion $\mathcal Q_N\to\mathcal H_\Omega$ used in defining $F_N$. \\
\hline
$\mathcal A_\rtimes$ & Type $\mathrm{II}_\infty$ crossed-product algebra generated by the $L$-dressed matter operators and $e^{it\hat q}$. \\
\hline
$\tau_N^f$, $\tau_N$, $\tau_\rtimes$ & Finite-level trace with weight $f(x)$, its exponential-weight specialization $f(x)=e^x$, and the limiting canonical crossed-product trace. \\
\hline
$\varrho_N$, $S_N$ & Density matrix with respect to $\tau_N$ and the corresponding trace-based entropy (Section~\ref{sec:continuum-entropy}). \\
\hline
$\Gamma_N$ & Additive subgroup generated by tail modular-energy eigenvalues in the trace-uniqueness proof; unrelated to Newton's constant $G_N$. \\
\hline
\multicolumn{2}{|l|}{\textbf{Fully finite-dimensional construction (Section~\ref{sec:fully_finite})}} \\
\hline
$\mathcal G_N$, $h_N$, $R_N$ & Discrete area grid, its spacing ($h_N=2^{-N}$ in the main example), and its half-width $R_N$ in the generalized construction. \\
\hline
$\mathcal V_N$, $\ket a_N$ & Finite grid Hilbert space $L^2(\mathcal G_N)$ and its orthonormal basis, $a\in\mathcal G_N$. \\
\hline
$\chi_{[a,a+h_N)}$ & Normalized characteristic function identifying $\ket a_N$ with a step function on $L^2(\mathbb R)$. \\
\hline
$\iota_N^{(2)}$, $\gamma_N^{(2)}$ & Grid-refinement embeddings of states and of operators on $\mathcal V_N$, without the modular-energy shift. \\
\hline
$\hat X$, $\hat P$ & Canonical position and momentum operators on the limiting $L^2(\mathbb R)$ used in the grid approximation. \\
\hline
$T_N(\alpha)$ & Discrete translation of the $N$th grid register by $\alpha$ (with periodic identification when necessary). \\
\hline
$\hat x_N$ & Finite-dimensional area-like operator, diagonal in the grid basis $\ket a_N$. \\
\hline
$\widehat{\mathcal H}_N$, $\widehat{\mathcal A}_N$ & Fully finite Hilbert space $\mathcal Q_N\otimes\mathcal V_N$ and its block-diagonal left-subregion algebra. \\
\hline
$\{n\}$, $\{n'\}$ & Bit strings labeling left- and right-qubit computational basis states. \\
\hline
$\epsilon_{\{n\}}$ & Eigenvalue of $K_N$ on the left-qubit state $\ket{\{n\}}$ (Section~\ref{sec:fully_finite}). \\
\hline
$\hat q_N$, $q$ & $\hat q_N=\hat x_N+K_N$ and its eigenvalue $q=a+\epsilon_{\{n\}}$; under refinement $q$ changes only by the grid spacing, vanishing in the limit. \\
\hline
$E_N(\{n\},\{m\};q,q')$ & Matrix-unit notation using shifted $q$-labels, constrained to a common area-grid value. \\
\hline
$F_N$, $F$ & Step-function embedding of $\widehat{\mathcal H}_N$ into $\mathcal H_\Omega\otimes L^2(\mathbb R)_q$ and the unitary identification of the fully finite inductive limit. \\
\hline
$J_N$ & Projection onto the image of the level-$N$ identity in the limiting representation; $J_N\to\mathbf1$ strongly. \\
\hline
$\widehat\tau_N$, $Z_N$ & Compatible fully finite trace and the normalization $Z_N=\operatorname{Tr}_{\mathcal Q_{\ell,N}}e^{-K_N}$. \\
\hline
$\tilde\lambda_j$ & Dyadic approximation to a general modular-energy parameter $\lambda_j$ (Section~\ref{sec:fully_finite}). \\
\hline
\end{longtable}
}

\bibliographystyle{jhep}
\bibliography{joh-bib}

\end{document}